\documentclass[aps,prd,twocolumn,10pt,amsmath,amssymb,floatfix,superscriptaddress]{revtex4-2}
\usepackage{graphicx,dcolumn,slashed,xcolor}
\usepackage[colorlinks=true,linkcolor=blue!60!black,citecolor=blue!60!black,urlcolor=blue!60!black]{hyperref}
\allowdisplaybreaks
\newcommand{\eps}{\varepsilon}
\newcommand{\Za}{Z\alpha}
\newcommand{\lnz}{\ln(Z\alpha)^{-2}}
\newcommand{\la}{\langle}
\newcommand{\ra}{\rangle}
\newcommand{\ev}[1]{\langle #1\rangle}
\newcommand{\bra}[1]{\langle #1|}
\newcommand{\ket}[1]{|#1\rangle}
\newcommand{\vp}{\vec p}
\newcommand{\vq}{\vec q}
\newcommand{\vk}{\vec k}
\renewcommand{\vr}{\vec r}% \vr is predefined in REVTeX
\newcommand{\vsig}{\vec\sigma}
\newcommand{\dd}{\delta^d(r)}
\newcommand{\sla}[1]{\slashed{#1}}
\newcommand{\Tr}{\mathrm{Tr}}
\newcommand{\Fhyp}[4]{{}_2F_1\!\left(#1,#2;#3;#4\right)}

\begin{document}

\title{Nuclear recoil corrections of order $\alpha^7\,m^2/M$ to energy levels of hydrogenic systems}

\author{Andrzej Maro\'n}
\author{Krzysztof Pachucki}
\affiliation{Faculty of Physics, University of Warsaw, Pasteura 5, 02-093 Warsaw, Poland}

\date{\today}

\begin{abstract}
We report a complete calculation of the nuclear recoil corrections of orders $(Z\,\alpha)^7\,m^2/M$, $\alpha\,(Z\,\alpha)^6\,m^2/M$, 
and $\alpha^2\,(Z\,\alpha)^5\,m^2/M$ to the energy levels of hydrogenic systems.
These calculations lead to significantly improved theoretical predictions for hydrogen and muonium.
As a consequence, we determine a more accurate value of the Rydberg constant, $c\,R_\infty = 3\,289\,841\,960\,244.6(1.2)$~kHz,
which is $1.5\,\sigma$ lower and $3$ times more accurate than the CODATA 2022 value.
We also reduce the theoretical uncertainty of the muonium $1S$--$2S$ transition frequency to about $0.4$~kHz,
which corresponds to a relative uncertainty of $1.6\times10^{-13}$ of this frequency and of $3.4\times10^{-11}$ of the muon-to-electron mass ratio.
This result, in comparison with the planned measurements of the muonium $1S$--$2S$ transition and of the ground-state hyperfine splitting, will provide one 
of the most sensitive tests of bound-state QED and the most accurate determination of the muon mass.
\end{abstract}

\maketitle
\section{Introduction}\label{sec:1}
Measurements of transition frequencies in atomic hydrogen, 
particularly the splitting between the $2S_{1/2}$ and $2P_{1/2}$ levels,
provided the basis for building quantum electrodynamics (QED).
The self-interaction of the electron leads to a tiny shift of atomic energy levels, 
called the Lamb shift, which nowadays can be accurately measured
and compared to theoretical predictions. Owing to the development of QED, precision spectroscopy of simple atomic systems
such as the $1S$--$2S$ \cite{1S2S}, $2S$--$nS$ \cite{2SnS}, and $2S$--$6P$ \cite{2S6P} transitions in hydrogen is presently 
used for the determination of fundamental physical constants, 
such as the Rydberg constant $R_\infty$ and the proton charge radius $r_p$. Interestingly, the original determination of $r_p$
from hydrogen spectroscopy disagreed by $5\sigma$ with the much more accurate determination
from the Lamb shift in $\mu$H \cite{pohl}, and 
subsequent measurements, culminating in that of the $2S$--$6P$ transition frequency \cite{2S6P}, 
brought the electronic and muonic determinations into agreement.
A similar agreement has been achieved for the deuteron charge radius \cite{RMP} 
and the $^3$He--$^4$He charge-radius difference \cite{sechfs}.
This demonstrates that accurate determinations of fundamental physical constants can 
provide high-precision tests of underlying theories, once they can be measured by different methods.
 Another interesting example is the determination of the electron mass from the vibrational spectra of the HD$^+$ molecule \cite{CODATA22},
which is in agreement with a slightly less accurate determination from the $g$ factor of hydrogen-like carbon \cite{emas}.
Yet another example is the fine-structure constant $\alpha$, which has been determined from the comparison 
of extensive calculations with the measured free-electron $g$ factor, and independently through atom-recoil measurements \cite{CODATA22}. 
This provides us with what appears to be the best test of QED, 
as well as the value of the fine-structure constant commonly used in science and technology.

To be able to search for discrepancies, which may signal new physics,
we should precisely measure and calculate the same quantity using accurate values of the fundamental constants.
Simple two-body atomic systems such as  hydrogen, hydrogen-like ions, muonium, and muonic atoms 
have a tremendous advantage over ordinary multi-electron atoms because they can be calculated 
with exceptional precision. The achievable theoretical accuracy is presently
limited by finite-nuclear-mass effects, higher-order QED effects, and to some extent by the nuclear structure.
The outstanding precision of the theoretical description of simple atomic systems is
the main reason why they are used for the determination of fundamental
physical constants in the adjustment procedure performed every four years by the CODATA group \cite{CODATA22}. 
In particular, the hydrogen $1S$--$2S$ transition frequency is measured with an accuracy of $10$~Hz~\cite{parthey11}; together with the muonic hydrogen Lamb shift~\cite{antognini13}
it determines $R_\infty$ independently of the proton charge radius. The muonium $1S$--$2S$ frequency, measured by the Mu-MASS
collaboration~\cite{mumass}, will determine the muon-to-electron mass ratio. In both cases the theoretical uncertainty,
after the recent calculation of the two-loop binding correction $B_{60}$ \cite{ACMP:26} and of the three-loop binding correction $C_{50}$ \cite{Liu:26},
 is dominated by the radiative recoil correction of order $\alpha\,(Z\alpha)^6\,m^2/M$.

Among the various QED effects, nuclear recoil (finite nuclear mass) effects in atomic systems 
are the most difficult to calculate, even for simple systems such as hydrogen-like ions. 
Although  the  reduced mass accounts for the finite nuclear mass  at the level of  the Schr\"odinger equation, this is not the case for the Dirac equation.
In fact, one has to resort to full quantum electrodynamics to account for relativistic nuclear recoil effects.
There exist many formulations of two-body bound-state theory in the literature, mostly based on the Bethe--Salpeter approach \cite{BYG}.
In all of these formulations, the kernel of the integro-differential equation can only be constructed perturbatively in powers of the fine-structure constant $\alpha$. 
An alternative formulation, introduced by Caswell and Lepage \cite{CL}, is nonrelativistic QED (NRQED), in which one perturbatively constructs an effective Lagrangian
by matching it to full QED. This formulation has been very fruitful and, when combined with dimensional regularization,
has led to many important results for simple atomic systems, such as the recent one for positronium and muonium in Ref.~\cite{adkins_2023}.
Another development in bound-state QED was initiated by V. Shabaev \cite{shabaev_85,shabaev_86}, who in 1985 derived an exact formula, 
nonperturbative in $Z\alpha$, for the correction of first order in the electron-to-nucleus mass ratio to atomic energy levels. 
A few years later, this formula was independently derived by one of us (K.P.) in Ref.~\cite{pure_rec}; since then it has been used in calculations 
of the Lamb shift in hydrogen-like ions and has played a crucial role in precision tests of QED. 
Very recently, this formula was extended by K.P. and V.~Yerokhin to finite-size nuclei \cite{rec_prl},
to the hyperfine splitting \cite{hfs_formula}, and to higher powers of the mass ratio $m/M$ \cite{hpqed} through the formulation of
heavy-particle QED (HPQED). The HPQED formalism gives exact formulas for the expansion of the energy and of the hyperfine splitting
in powers of the ratio $m/M$ of the masses of the orbiting point particle and of the nucleus.

In this work we combine the HPQED and NRQED approaches to obtain all nuclear recoil corrections of order $\alpha^7\,m^2/M$.
The results for the pure recoil correction are in agreement with the previous numerical calculations~\cite{ys15,ys16}.
The results for the one-loop radiative recoil correction are new, and for the two-loop correction we obtain the complete result for the first time. 
Together with the corrections $B_{60}$ and $C_{50}$ mentioned above, which complete the $\alpha^8\,m$ contribution to hydrogenic levels,
they lead to a significantly improved value of $R_\infty$ and to improved theoretical predictions for the muonium $1S$--$2S$ transition.

This work is organized as follows. In Sec.~\ref{sec:2} we present the general formulas for the recoil corrections and the division of the calculation into regions of the photon momenta.
The results are collected, applied to hydrogen and muonium, and discussed in Sec.~\ref{sec:3}.
The derivation is presented in the subsequent sections: the pure recoil correction is calculated in Sec.~\ref{sec:4}, the self-energy radiative recoil correction in Sec.~\ref{sec:5}, the vacuum-polarization correction in Sec.~\ref{sec:6}, and the two-loop correction in Sec.~\ref{sec:7}.

\section{General formulas and method of calculation}\label{sec:2}
We use natural units $\hbar=c=1$, and $e^2=4\pi\alpha$.
The recoil correction of first order in $m/M$, exact in $Z\alpha$, is~\cite{shabaev_85,shab98,hpqed}
given by an expectation value with the Dirac wave function $\psi_D$
\begin{align}
E_{\rm rec}&=\big\la\Sigma_{\rm rec}(E_D)\big\ra
\label{eq:1}
\end{align}
of the operator
\begin{align} 
\Sigma_{\rm rec}(E)&=\frac iM\int_s\frac{d\omega}{2\pi}\,D_T^j(\omega)\,S_F(E+\omega)\,D_T^j(\omega),
\label{eq:2}
\end{align}
where
\begin{align}
S_F(E)=&\ (\not\!p-\gamma^0V-m)^{-1}
\label{eq:3}
\end{align} is the Dirac--Coulomb propagator, and
\begin{align}
D_T^j(\omega,\vec r)&=-4\pi Z\alpha\,\gamma^i\,G_T^{ij}(\omega,\vec r),\nonumber\\
G_T^{ij}(\omega,\vec k)&=\frac1{\omega^2-k^2}\Big(\delta^{ij}-\frac{k^ik^j}{\omega^2}\Big),
\label{eq:4}
\end{align}
is the photon propagator in the temporal gauge. 

The subscript $s$ denotes the integration around the pole at $\omega=0$ symmetric in $\pm\omega$.
The symmetric integration is the average of the integrals with $\omega+i0$ and $\omega-i0$ at all poles at $\omega=0$, including the higher-order poles of $G_T$; it is described in detail
in Sec.~\ref{sec:7A}. Expanded in $Z\alpha$, Eq.~(\ref{eq:2}) gives at order $(Z\alpha)^7$ the correction $E^{(7)}_{\rm rec}$ of Eq.~(\ref{eq:11}).

The radiative corrections are obtained by inserting the radiative photon in all possible ways. With the one-loop self-energy operator
\begin{equation}
\Sigma_{\rm se}(E)=e^2\!\int\!\frac{d^4k}{(2\pi)^4\,i}\frac1{k^2}\,\gamma^\mu e^{-i\vec k\cdot\vec r}S_F(E+\omega)\gamma_\mu e^{i\vec k\cdot\vec r},
\label{eq:5}
\end{equation}
the self-energy radiative recoil correction is
\begin{widetext}
\begin{align}
E^{(7)}_{\rm serec}&=\big\la\Sigma_{\rm serec}\big\ra+2\,\big\la\Sigma_{\rm se}\,S_F'\,\Sigma_{\rm rec}\big\ra
+\big\la\Sigma_{\rm se}'\big\ra\big\la\Sigma_{\rm rec}\big\ra+\big\la\Sigma_{\rm rec}'\big\ra\big\la\Sigma_{\rm se}\big\ra,
\label{eq:6}
\end{align}
where $S_F'$ is the reduced propagator, the prime on $\Sigma$ denotes the derivative with respect to the energy, and
\begin{align}
\Sigma_{\rm serec}(E)=\frac iM\int_s\frac{d\omega'}{2\pi}\,e^2\!\int\!\frac{d^4k}{(2\pi)^4i}\frac1{k^2}\Big[&
\gamma^\mu e^{-i\vec k\cdot\vec r}S_F(E_\omega)D_T^jS_F(E_{\omega\omega'})D_T^jS_F(E_\omega)\gamma_\mu e^{i\vec k\cdot\vec r}\nonumber\\
+&D_T^jS_F(E_{\omega'})\gamma^\mu e^{-i\vec k\cdot\vec r}S_F(E_{\omega\omega'})\gamma_\mu e^{i\vec k\cdot\vec r}S_F(E_{\omega'})D_T^j\nonumber\\
+&\gamma^\mu e^{-i\vec k\cdot\vec r}S_F(E_\omega)D_T^jS_F(E_{\omega\omega'})\gamma_\mu e^{i\vec k\cdot\vec r}S_F(E_{\omega'})D_T^j\nonumber\\
+&D_T^jS_F(E_{\omega'})\gamma^\mu e^{-i\vec k\cdot\vec r}S_F(E_{\omega\omega'})D_T^jS_F(E_\omega)\gamma_\mu e^{i\vec k\cdot\vec r}\Big],
\label{eq:7}
\end{align}
\end{widetext}
with $E_\omega=E+\omega$, $E_{\omega'}=E+\omega'$, $E_{\omega\omega'}=E+\omega+\omega'$, and $D_T^j\equiv D_T^j(\omega')$.
These formulas can in principle be evaluated numerically, and in fact the pure recoil correction in Eq.~(\ref{eq:1}) has already been calculated in this way~\cite{ys15,ys16}.
However, a direct numerical calculation of the one- and two-loop radiative recoil corrections is presently not feasible.
Therefore, in this work, all these formulas are evaluated by an expansion in the fine-structure constant $\alpha$.
All these corrections, namely the pure recoil and the one- and two-loop radiative recoil corrections, 
are obtained for an arbitrary state in terms of expectation values of operators and of the so-called Bethe logarithms; 
the two-loop correction of this order is present only for $S$ states.
Calculations are performed with dimensionally regularized NRQED and HPQED in $d=3-2\,\eps$ dimensions,
by splitting each correction into parts according to the size of the photon momenta. The pure recoil correction is
\begin{equation}
E^{(7)}_{\rm rec}=E_L+E_M+E_H
\label{eq:8}
\end{equation}
according to the size of the photon momentum $k$. In the low-energy part $E_L$, $k\sim m(\Za)^2$. In the middle-energy part $E_M$, $k\sim m\Za$, the electron  propagator is expanded in $(H_0-E)/k$, where $H_0$ is the nonrelativistic Hamiltonian. In the high-energy part $E_H$, $k\sim m$, and the electron is free, apart from the Coulomb exchanges. Dimensional regularization is used in all three regions. The contribution of the pole of the integrand at $\omega=0$ is exactly~\cite{hpqed}
\begin{equation}
E_{\rm pole}=\frac{m^2-E_D^2}{2M}.
\label{eq:9}
\end{equation}
It is a function of $E_D$ only and contains only even powers of $\Za$, so it does not contribute at $(\Za)^7$. The orders in which a region contributes follow from its expansion parameters. For the ultrasoft photon they are $kr\sim\Za$ (multipole expansion), $k/p\sim\Za$ (spin current) and $p^2/m^2\sim(\Za)^2$; terms odd in $\vk$ vanish after the angular average, so the corrections come in steps of $(\Za)^2$: $(\Za)^5,(\Za)^7,\dots$ The middle region expands in $k/m$, $p/m$ and $(H_0-E)/k$, so that every power of $\Za$ occurs. In the high-energy region each Coulomb exchange gives $\Za$ and each external momentum $p/m\sim\Za$.

The radiative recoil corrections are split in a similar way. For the self-energy, Sec.~\ref{sec:5}, the radiative photon has the momentum $k\sim m(Z\alpha)^2$ in the low-energy part and the exchanged photons are instantaneous, all photons have $k\sim mZ\alpha$ in the middle-energy part, and in the high-energy part the radiative photon has $k\sim m$ with soft exchanged photons. In addition, there are two hard parts: the hard part of the nonrecoil self-energy with the reduced-mass scaling of the wave function at the origin, and the part in which the radiative and both exchanged photons have momenta of the order of $m$. The vacuum polarization correction, Sec.~\ref{sec:6}, consists of the middle-energy part and of the two corresponding hard parts, and the two-loop correction, Sec.~\ref{sec:7}, comes only from the region in which all momenta are of the order of $m$.
Each part is calculated separately, and the $1/\eps$ terms cancel in the sum, which gives the final result at $d=3$.

\section{Results and discussion}\label{sec:3}
The most important result achieved here is a significant improvement in the accuracy of theoretical predictions for hydrogenic energy levels.
The previously unknown nuclear recoil corrections dominated the theoretical uncertainty, and all of them are calculated here.
The pure recoil correction of first order in $m/M$ is known analytically at orders $(Z\alpha)^5$~\cite{salpeter} and $(Z\alpha)^6$~\cite{pure_rec,golosov},
and numerically to all orders in $Z\alpha$~\cite{shab98,ys15,ys16}. The radiative recoil correction is known at order $\alpha\,(Z\alpha)^5$~\cite{pach95,eg95,cm01,egs01}.
In the next order, only the double logarithms~\cite{pachkarsh99,melyel99}, subsets of two-loop diagrams~\cite{es22a,es22b,es23}, and the self-energy correction for $l>0$~\cite{pp_twobody}
have been obtained. In this work we calculate the following corrections, which go beyond nonrecoil QED.
With the notation
\begin{equation}
L=\ln(Z\alpha)^{-2},
\label{eq:10}
\end{equation}
these are the coefficients $D_{72}$, $D_{71}$, and $D_{70}$ of the pure recoil correction, defined by
\begin{equation}
E^{(7)}_{\rm rec}=\frac{(Z\alpha)^7}{\pi\,n^3}\,\frac{m^2}{M}\,\big[D_{72}\,L^2+D_{71}\,L+D_{70}\big].
\label{eq:11}
\end{equation}
The results for $nS$ states are presented below; those for states with $l>0$ are presented in the sections that follow.
The logarithmic coefficients of the pure recoil correction are
\begin{align}
D_{72}(nS)&=-\frac{11}{60},\nonumber\\
D_{71}(nS)&=\frac{823}{900}+\frac{43}{15}\ln2+\frac{11}{15}\,(H_n-\ln n)\nonumber\\
&\quad+\frac2{15n}-\frac{151}{180n^2},
\label{eq:12}
\end{align}
where $H_n$ is the harmonic number, and the constant $D_{70}(nS)$ is given by Eq.~(\ref{eq:144}) and in Table~\ref{tab:1}.
Our $D_{72}$ agrees with the previous calculations of Refs.~\cite{pachkarsh99,melyel99}. The results for $D_{71}$ and $D_{70}$ are new, and all three coefficients agree with
the direct numerical calculation of the pure recoil correction by Yerokhin and Shabaev~\cite{ys15,ys16} for a few low-lying states. 

The coefficients $A_{62}^\mathrm{rec}$, $A_{61}^\mathrm{rec}$, and $A_{60}^\mathrm{rec}$ of the one-loop radiative recoil correction are defined by
\begin{align}
E^{(7)}_{\rm 1L}&=\frac{\alpha\,(Z\alpha)^6}{\pi\,n^3}\bigg\{
\frac{\mu^3}{m^2}\Big[A_{62}\,L^2+A_{61}\,L+A_{60}\Big]\nonumber\\
&\quad+\frac{m^2}{M}\Big[A_{62}^\mathrm{rec}\,L^2+A_{61}^\mathrm{rec}\,L+A_{60}^\mathrm{rec}\Big]\bigg\}.
\label{eq:13}
\end{align}
The results of our calculation are
\begin{align}
A_{62}^\mathrm{rec}(nS)&=\frac23,\nonumber\\
A_{61}^\mathrm{rec}(nS)&=\frac{59}{60}-\frac83\ln2-\frac83\,(H_n-\ln n)\nonumber\\
&\quad+\frac4{3n}+\frac{34}{45n^2}.
\label{eq:14}
\end{align}
The one-loop radiative recoil coefficient
\begin{align} 
A_{60}^\mathrm{rec}(nS)&=A_{60\mathrm{se}}^\mathrm{rec}+A_{60\mathrm{vp}}^\mathrm{rec}
\label{eq:15}
\end{align}
is the sum of the electron self-energy and vacuum-polarization contributions,
with $A_{60\mathrm{se}}^\mathrm{rec}$ of Eq.~(\ref{eq:234}) and $A_{60\mathrm{vp}}^\mathrm{rec}$ 
of Eq.~(\ref{eq:266}); see Table~\ref{tab:1} for the numerical values for low-lying $S$ states. 
The vacuum polarization does not contribute to the logarithmic coefficients.
The coefficient $A_{62}^\mathrm{rec}$ agrees with the previous calculations of Refs.~\cite{pachkarsh99,melyel99},
while the results for $A_{61}^\mathrm{rec}$ and $A_{60}^\mathrm{rec}$ are new and represent an essential 
improvement of the theoretical predictions for hydrogenic energy levels.

The two-loop radiative recoil correction $B_{50}^\mathrm{rec}$ is defined by
\begin{align}
E^{(7)}_{\rm 2L}&=\frac{\alpha^2(Z\alpha)^5}{\pi^3\,n^3}\,\bigg\{ \frac{\mu^3}{m^2}\,B_{50}+\frac{m^2}{M}\,B_{50}^\mathrm{rec}\bigg\}\,.
\label{eq:16}
\end{align}
The coefficient $B_{50}^\mathrm{rec}$ does not depend on $n$,
\begin{equation}
B_{50}^\mathrm{rec}(nS)=81.583\,518\,08(1),
\label{eq:17}
\end{equation}
and is obtained in Sec.~\ref{sec:7}. Our results agree with the previous calculations of Refs.~\cite{es22a,es22b,es23,adkins}
for the individual contributions, and include in addition the last unknown contribution, which comes from the light-by-light diagrams;
the result is thus the complete two-loop recoil correction of order $\alpha^2\,(Z\,\alpha)^5\,m^2/M$. 

The constants $D_{70}$ and $A_{60\mathrm{se}}^\mathrm{rec}$ include the Bethe logarithms, which are calculated only numerically. 
The numerical values of $D_{70}$, $A_{60\mathrm{se}}^\mathrm{rec}$, and $A_{60\mathrm{vp}}^\mathrm{rec}$ for $n\le6$ are presented in Table~\ref{tab:1}.
\begin{table}[!ht]
\caption{The constant coefficients $D_{70}$ of the pure recoil correction, and $A_{60\mathrm{se}}^\mathrm{rec}$ and $A_{60\mathrm{vp}}^\mathrm{rec}$ of the one-loop radiative recoil correction, $A_{60}^\mathrm{rec}=A_{60\mathrm{se}}^\mathrm{rec}+A_{60\mathrm{vp}}^\mathrm{rec}$, for $nS$ states. 
The uncertainties of $D_{70}$ and $A_{60\mathrm{se}}^\mathrm{rec}$ come from the Bethe logarithms and do not exceed a few units of the last digit; $A_{60\mathrm{vp}}^\mathrm{rec}$ is known analytically, Eq.~(\ref{eq:266}).}
\label{tab:1}
\begin{ruledtabular}
\setlength{\tabcolsep}{3pt}
\begin{tabular}{lD{.}{.}{2.10}D{.}{.}{1.10}D{.}{.}{1.10}}
state & \multicolumn{1}{c}{$D_{70}$} & \multicolumn{1}{c}{$A_{60\mathrm{se}}^\mathrm{rec}$} & \multicolumn{1}{c}{$A_{60\mathrm{vp}}^\mathrm{rec}$}\\ \hline
$1S$ & -1.454\,232\,80 & 8.023\,887\,19 & 1.504\,761\,207\\
$2S$ & -0.454\,191\,45 & 9.788\,401\,72 & 1.719\,046\,921\\
$3S$ & -0.527\,531\,11 & 9.952\,072\,20 & 1.758\,729\,461\\
$4S$ & -0.678\,559\,31 & 9.957\,814\,44 & 1.772\,618\,350\\
$5S$ & -0.807\,785\,30 & 9.937\,312\,51 & 1.779\,046\,921\\
$6S$ & -0.910\,006\,31 & 9.913\,746\,40 & 1.782\,538\,985\\
\end{tabular}
\end{ruledtabular}
\end{table}
For states with $l>0$ the pure recoil coefficients are given in Table~\ref{tab:2}, the self-energy coefficients in Table~\ref{tab:3}, the vacuum-polarization coefficients of $nP_j$ states in Eq.~(\ref{eq:268}), while the vacuum-polarization correction for $l\ge2$ and the two-loop correction for $l>0$ vanish, Eq.~(\ref{eq:270}).

\emph{Uncertainties.} $B_{50}^\mathrm{rec}$ is known to $10^{-8}$, and $A_{60\mathrm{vp}}^\mathrm{rec}$ is known analytically, Eq.~(\ref{eq:258}). Those of $D_{70}$ and $A_{60\mathrm{se}}^\mathrm{rec}$ come from the Bethe logarithms and are negligible: they are below $10^{-8}$ for the $nS$ states and below $10^{-9}$ for the states with $l>0$, Appendix~\ref{sec:D}. The dominant uncertainty,
apart from that of the nuclear root-mean-square charge radius and of the nuclear structure,
is due to the unknown radiative recoil correction of order $\alpha(Z\alpha)^7m^2/M$, which we estimate as $3\%\times Z$ of the order $\alpha(Z\alpha)^6m^2/M$, following the ratio of the pure recoil corrections of orders $(Z\alpha)^7$ and $(Z\alpha)^6$; for the hydrogen $1S$ state it amounts to $53$~Hz.
The two-loop terms of order $\alpha^2(Z\alpha)^6m^2/M$ are estimated as $\pi Z\alpha\ln^2(Z\alpha)^{-2}$ times the unit of the two-loop
correction, and the terms of second order in $m/M$ as $m/M$ times the constant term of $E^{(7)}_{\rm serec}$ for the $1S$ state, $A_{60\mathrm{se}}^\mathrm{rec}-3A_{60}$. Together, for the hydrogen $1S$ level this gives $53$~Hz, for deuterium $26$~Hz, for $^4$He$^+$ $1.3$~kHz,
and for muonium $0.48$~kHz. The one-loop radiative recoil correction to the hydrogen ground state, with the self-energy and vacuum-polarization parts in the convention of Ref.~\cite{CODATA22}, in which the logarithms of the nonrecoil terms are $\ln[(m/\mu)(Z\alpha)^{-2}]$,
is $1.753\,31$~kHz, compared to the estimate $1.5(1.0)$~kHz of Ref.~\cite{karsh19}.

\emph{Rydberg constant $R_\infty$.}
As a consequence, the uncertainty of $R_\infty$ is determined exclusively by that of the root-mean-square charge radius of the proton, which in turn
is limited by the poorly known proton polarizability effects in muonic hydrogen and by the accuracy of the Lamb shift measurement in $\mu$H.
To understand the sources of this uncertainty in detail, we consider the weighted difference
\begin{align}
&\frac43E({\rm H},1S\text{--}2S)-\frac{28}3\Big(\frac{\mu_e}{\mu_\mu}\Big)^3E(\mu{\rm H},2S\text{--}2P)\nonumber\\
&\quad=\frac{\mu_e}m\,hcR_\infty+\delta_{\rm theo},
\label{eq:18}
\end{align}
in which not only the leading finite-size effects cancel, but also the hadronic vacuum polarization and many other local effects.
The measurement of $E(\mu{\rm H},2S\text{--}2P)$ has an uncertainty of $2.3\,\mu$eV, which corresponds to $808$~Hz for $c\,R_\infty$ in Eq.~(\ref{eq:18}). 
The theoretical uncertainty of $E(\mu{\rm H},2S\text{--}2P)$ comes mainly from the proton structure beyond the root-mean-square charge radius, $2.5\,\mu$eV,
and corresponds to $878$~Hz. These two uncertainties are independent, and added in quadrature they give $1193$~Hz, which corresponds to the relative uncertainty of $3.6\times10^{-13}$ of $R_\infty$. The remaining QED uncertainties of $E(\mu{\rm H},2S\text{--}2P)$ have been reduced in the recent works of Refs.~\cite{maron:26,patkos:26}. With these results the proton charge radius is
\begin{align}
r_p =&\ 0.840\,76(39)\;\mathrm{fm},
\label{eq:19}
\end{align}
and the new value of $R_\infty$ is
\begin{align}
c\,R_\infty =&\ 3\,289\,841\,960\,244.6(1.2)\;\mathrm{kHz},
\label{eq:20}
\end{align}
whose uncertainty includes, in addition to the $1193$~Hz obtained above, the remaining QED uncertainties, which also enter the above value of $r_p$.
This value is $1.5\,\sigma$ lower and $3$ times more accurate than the CODATA 2022 value~\cite{CODATA22}. We used
\begin{align}
B_{60}(1S) =&\ -116.77(10)\ \mbox{\cite{ACMP:26}},\nonumber\\
B_{60}(2S)-B_{60}(1S) =&\ 15.1(4)\ \mbox{\cite{nrqed}},\nonumber\\
C_{50} =&\ -2.790\,295\,999\,476\,5(1)\ \mbox{\cite{Liu:26}},
\label{eq:21}
\end{align}
and the second-order hyperfine correction $E_\mathrm{hfs2}$ to hydrogenic energy levels~\cite{sechfs},
\begin{align}
E_\mathrm{hfs2}(n,l) \approx&\ m\,\frac{(Z\,\alpha)^6}{n^3}\,\delta_{l0}\,\biggl(\frac{g_N\,m}{2\,M}\biggr)^2\,I\,(I+1)\,\frac{10}{3}
\nonumber \\ &\times
[0.540\,008+\ln(m\,Z\,\alpha\,r_C)],
\label{eq:22}
\end{align}
where $I$ is the nuclear spin, $r_C$ is the root-mean-square charge radius of the nucleus, and $g_N$ is the nuclear $g$ factor,
which is related to the nuclear magnetic moment by $\mu_N = (Z\,e\,g_N\,I)/(2\,M)$.
Equation~(\ref{eq:22}) was derived for a static nucleus~\cite{sechfs}. For hydrogen we have recalculated this correction with the algorithm of Ref.~\cite{maron:26},
in which the three-photon exchange is evaluated with the physical mass, the anomalous magnetic moment, and the dipole form factors of the proton.
In the limit of a static nucleus this calculation agrees with Ref.~\cite{sechfs}. The part of the correction which is present also for $g_N=2$ belongs to the recoil correction
of a point Dirac nucleus~\cite{adkins_2023}, and it is not included here, which in Eq.~(\ref{eq:22}) corresponds to the replacement of $g_N^2$ by $g_N^2-4$.
We obtain $E_\mathrm{hfs2}=-969$~Hz for the $1S$ and $-121.1$~Hz for the $2S$ state of hydrogen, and these values are used in Eq.~(\ref{eq:20}).
The recoil of the proton at photon momenta of the order of $M$ changes the static result by only $2\%$, which corresponds to $0.02$~kHz in $c\,R_\infty$.

\emph{Muonium $1S$--$2S$.} 
The primary motivation for the measurement of the muonium $1S$--$2S$ transition is the determination of the electron-to-muon mass ratio, which is presently known
from the measurement of the muonium hyperfine splitting in a magnetic field. Its value is known
with a relative precision of $2.2\times10^{-8}$. The goal of the Mu-MASS collaboration~\cite{mu-mass} is to measure this transition with an accuracy below 10~kHz. 
Our calculation of the radiative recoil correction reduces the theoretical uncertainty of the transition frequency from $5.8$~kHz~\cite{mumass} to $0.4$~kHz, which is $7/8$ of the uncertainty of the $1S$ level given above and corresponds to a relative uncertainty of $1.6\times10^{-13}$. Since the frequency depends on the mass ratio through the reduced mass, the theoretical uncertainty of $m_\mu/m_e$ is larger by the factor $1+m_\mu/m_e\approx208$, and it is reduced from $4.9\times10^{-10}$ to $3.4\times10^{-11}$, well below the $8.5\times10^{-10}$ expected from the measurement.

\emph{Summary.} 
We have obtained the complete nuclear recoil correction of first order in $m/M$ and of order $\alpha^7$ to the energy levels of hydrogenic systems with a point nucleus.
The pure recoil, the self-energy, the vacuum-polarization, and the two-loop corrections are derived for an arbitrary state in terms of expectation values of operators.
The results are in closed form, apart from the Bethe logarithms $\mathcal L_{\rm rec}$ and $\mathcal L_{\rm se}^{\rm rec}$, which are calculated numerically for the $S$, $P$ and $D$ states with $n\le6$, and the hard constants $c_{\rm se}$ and $B_{50}^\mathrm{rec}$, which contribute only for $S$ states.
These results not only significantly improve the theoretical predictions for hydrogenic energy levels, but also form the basis for future calculations of finite-nuclear-mass effects in few-electron atomic systems, in particular of isotope shifts, from which accurate nuclear charge radii can be determined and fundamental interactions tested.

We now pass to the detailed derivation of these results.

\section{Analytic calculation of the pure recoil correction of order $(Z\alpha)^7$}\label{sec:4}
The expansion of the recoil correction of Eq.~(\ref{eq:1}) in $\Za$ is
\begin{align}
E_{\rm rec}&=\frac{m^2}M\Bigl\{\frac{(\Za)^2}{2n^2}+\frac{(\Za)^4}{\pi n^3}D_{40}\nonumber\\
&\quad+\frac{(\Za)^5}{\pi n^3}\Bigl[D_{51}\lnz+D_{50}\Bigr]+\frac{(\Za)^6}{\pi n^3}D_{60}\nonumber\\
&\quad+\frac{(\Za)^7}{\pi n^3}\Bigl[D_{72}\ln^2(\Za)^{-2}+D_{71}\lnz\nonumber\\
&\quad+D_{70}\Bigr]+\dots\Bigr\},
\label{eq:23}
\end{align}
where the terms through $(\Za)^6$ are known analytically~\cite{salpeter,pure_rec,golosov,egs01}. In this section we derive the complete $(\Za)^7$ term for arbitrary states $nl_j$. The lower orders of Eq.~(\ref{eq:23}) follow from the same expressions and serve as checks; we quote the leading terms only where they are needed to explain the structure of the $(\Za)^7$ corrections.

\subsection{Starting expression in $d$ dimensions}\label{sec:4A}

We start from Eq.~(\ref{eq:2}), written with the Dirac Hamiltonian $H_D$ and extended to $d$ dimensions as
\begin{equation}
E_{\rm rec}=C_\eps\,\frac iM\int_s\frac{d\omega}{2\pi}\Bigl\langle\psi_D\Bigl|D_T^j\,G(E_D+\omega)\,D_T^j\Bigr|\psi_D\Bigr\rangle,
\label{eq:24}
\end{equation}
where
\begin{align}
G(E)&=\frac1{E-H_D},\nonumber\\
H_D&=\vec\alpha\!\cdot\!\vp+\beta m+V,\nonumber\\
D_T^j&=-\frac{4\pi\Za}{C_\eps}\,\alpha^i\,G_T^{ij}(\omega,\vr),\nonumber\\
G_T^{ij}(\omega,\vr)&=\int_k e^{i\vk\cdot\vr}\,G_T^{ij}(\omega,\vk),
\label{eq:25}
\end{align}
with $G_T^{ij}(\omega,\vk)$ of Eq.~(\ref{eq:4}), and with $V$ and $C_\eps$ of Eq.~(\ref{eq:28}).
Here and below $\int_k\equiv\int d^dk/(2\pi)^d$ denotes the momentum integral in $d=3-2\eps$ dimensions, and the same notation is used for the other momenta, $\int_q$, $\int_{k_1}$, $\int_{p}$, etc. The extension of the original formula to $d$ dimensions is performed in natural units, in which the electron mass $m$ and the coupling $\Za$ keep their physical meaning, and not in atomic or any other rescaled units. With the photon momenta $\vk_1$ (absorbed) and $\vk_2$ (emitted),
\begin{align}
E_{\rm rec}&=\frac{i\,(4\pi\Za)^2}{M\,C_\eps}\int_s\frac{d\omega}{2\pi}\int_{k_1}\!\int_{k_2}\frac1{(\omega^2-k_1^2)(\omega^2-k_2^2)}\nonumber\\
&\quad\times\Bigl(\delta^{il}-\frac{k_2^ik_2^l}{\omega^2}\Bigr)\Bigl(\delta^{jl}-\frac{k_1^jk_1^l}{\omega^2}\Bigr)\nonumber\\
&\quad\times\bra{\psi_D}\alpha^ie^{-i\vk_2\cdot\vr}\,G(E_D+\omega)\nonumber\\
&\quad\times\alpha^je^{i\vk_1\cdot\vr}\ket{\psi_D}.
\label{eq:26}
\end{align}
In the individual regions the photon momenta are relabelled as convenient (e.g.\ $\vq=\vk_1+\vk_2$ or $\vk_2=\vk_1+\vq$); the product of the two projectors is even in them. We set $m=1$ where convenient.
The solid angle in $d$ dimensions is
\begin{equation}
\Omega_d=\frac{2\pi^{d/2}}{\Gamma(\frac d2)}.
\label{eq:27}
\end{equation}
The Coulomb potential in $d$ dimensions is
\begin{align}
V(r)&=-\frac{4\pi\Za}{C_\eps}\int_q\frac{e^{i\vq\cdot\vr}}{q^2}=-\Za\,g\,r^{2-d}\nonumber\\
&\equiv-\Za\Bigl(\frac1r\Bigr)_\eps,\nonumber\\
g&=\frac{\Gamma(\frac12-\eps)\,\pi^{\eps-\frac12}}{C_\eps}=1+2\gamma_E\eps+\dots,\nonumber\\
C_\eps&=(4\pi)^\eps\,\Gamma(1+\eps).
\label{eq:28}
\end{align}
The extension of Eq.~(\ref{eq:2}) to $d$ dimensions is defined by two rules.

(i) Every photon exchanged between the electron and the nucleus carries the factor $1/C_\eps$, i.e.\ $\Za$ is replaced by $\Za/C_\eps$ in the Coulomb potential, Eq.~(\ref{eq:28}), and in each $D_T^j$, Eq.~(\ref{eq:25}). This is a redefinition of the coupling constant in $d$ dimensions.

(ii) The recoil correction is multiplied by $C_\eps$, Eq.~(\ref{eq:24}). This factor multiplies the sum of all parts, which is finite.

Neither rule changes the result at $d=3$. Together they give the factor $(4\pi\Za)^2/C_\eps$ of Eq.~(\ref{eq:26}) and the following factors in the individual parts. In the middle- and high-energy parts the loop integral of the photon pair $D_T^jG\,D_T^j$ is divided by $C_\eps$, and every Coulomb exchange carries $1/C_\eps$ through $V$. In the low-energy part one of the two $D_T^j$ reduces to the nuclear vertex $p^j$ through the commutator of $p^j$ with $V$, without any factor, and the factor $1/C_\eps$ of the other one is cancelled by rule (ii); the loop of the ultrasoft photon thus keeps its natural measure, while the instantaneous Breit field of Eq.~(\ref{eq:35}) carries $1/C_\eps$ by rule (i). With these rules the poles of every region are free of $\gamma_E$ and $\ln\pi$, and all results are given without further factors of $C_\eps$.

\emph{Atomic units in $d$ dimensions.} The nonrelativistic wave function $\psi$ and energy $E$ are those of the Schr\"odinger Hamiltonian in $d$ dimensions, with $m=1$,
\begin{align}
H_0&=\frac{p^2}2+V,\nonumber\\
H_0\,\psi&=E\,\psi.
\label{eq:29}
\end{align}

In the natural units used here the coefficient of $r^{2-d}$ in the Coulomb potential, Eq.~(\ref{eq:28}), has the dimension $({\rm mass})^{2\eps}$, so that the atomic momentum is proportional to
\begin{equation}
p_A=(\Za)^{\frac1{1+2\eps}}
\label{eq:30}
\end{equation}
and not to $\Za$. The expectation values scale with powers of $p_A$, e.g.\ $\ev{\dd}\propto p_A^d$ and $E\propto p_A^2$, and so do the loop integrals of the low- and middle-energy parts. Throughout this work atomic units denote $m=\Za=1$, i.e.\ $p_A=1$, also in $d$ dimensions, where $V=-g\,r^{2-d}$. In the remainder of this section the results of the regions are written as $\frac{m^2}M(\Za)^7$ times expectation values in atomic units. When the expectation values in natural units are expressed by those in atomic units, each region acquires, in addition to $(\Za)^7$, the factor
\begin{align}
\Bigl(\frac{p_A}{\Za}\Bigr)^{\!\tau}&=(\Za)^{-\frac{2\tau\eps}{1+2\eps}},\nonumber\\
\tau&=\begin{cases}8&\text{low},\\7&\text{middle},\\4&E_{H1},\\6&E_{H2},\ E_{H3},\end{cases}
\label{eq:31}
\end{align}
with an integer $\tau$ which depends on the region and is the same for all states. This holds also for a contribution in which all loop momenta are of the order of $m$, because it is proportional to $\ev{\dd}$, for which $\tau=4$. At $d=3$ this factor is equal to one, but multiplied by the poles in $\eps$ it gives the logarithms of $\Za$,
\begin{align}
\Bigl(\frac{p_A}{\Za}\Bigr)^{\!\tau}&=1+\tau\,\eps\,\lnz\nonumber\\
&\quad+\eps^2\,\Bigl[\frac{\tau^2}2\ln^2(\Za)^{-2}-2\,\tau\,\lnz\Bigr]+O(\eps^3).
\label{eq:32}
\end{align} The coefficient of $\lnz$ accompanying the pole of a given operator therefore does not depend on the state.

\subsection{Low-energy part}\label{sec:4B}

For $k\sim m(\Za)^2$ we use nonrelativistic QED. All photons with $k\gtrsim m\Za$ are contained in potentials, 
and the low-energy photon couples to the electron and to the nucleus through local operators. 
With
\begin{align}
\vec \rho &= \vec r-\vec R,\nonumber\\
\vec\pi&=\vp+e\vec A(\vec r),\nonumber\\
\vec\Pi &= \vec P-Z\,e\,\vec A(\vec R),
\label{eq:33}
\end{align}
the Hamiltonian of the system consisting of the electron and the point spinless nucleus, to the order needed here, is
\begin{widetext}
\begin{align}
H =&\ \frac{\vec\pi^2}{2\,m} - e\,A^0(\vec r)
+\frac{e}{4\,m}\,\sigma^{ij}F^{ij}(\vec r)
+\frac{e}{8\,m^2}\,\sigma^{ij}\bigl[E^i(\vec r)\,\pi^j-\pi^i\,E^j(\vec r)\bigr]
-\frac{(\vsig\cdot\vec\pi)^4}{8\,m^3}
+\frac{e}{8\,m^2}\,\nabla\cdot\vec E(\vec r)
+\frac{e^2}{8\,m^3}\,\vec E^{\,2}(\vec r)
\nonumber \\ &\
+ \frac{\vec\Pi^2}{2\,M} + Z\,e\,A^0(\vec R)
+V +\frac{1}{8\,m}\,\nabla^2 V 
+\frac{1}{4\,m}\,\sigma^{ij}\,(\partial_iV)\biggl[\frac{\pi^j}{m} - 2\,\frac{\Pi^j}{M}\biggr]
+ \frac{Z\,\alpha}{2\,m\,M}\,\pi^i
\biggl(\frac{\delta^{ij}}{\rho}+\frac{\rho^i\,\rho^j}{\rho^3}\biggr)_\eps\,\Pi^j \,,
\label{eq:34}
\end{align}
\end{widetext}
where $A^0$, $\vec E$ and $F^{ij}=\partial_iA^j-\partial_jA^i$ are operators of the external electromagnetic field, which is understood as the low-energy quantum electromagnetic field, $(\vsig\cdot\vec\pi)^2=\vec\pi^2+\frac e2\,\sigma^{ij}F^{ij}$, the term with $\vec E^{\,2}$ contributes only for a field which varies in time with a frequency of order $m\Za$, Sec.~\ref{sec:4C},
$V$ is the Coulomb potential of Eq.~(\ref{eq:28}) at $\vec\rho$. The subscript $\eps$ denotes the $d$-dimensional form of a function given by its expression at $d=3$, defined by its Fourier representation with the factor $1/C_\eps$ of Sec.~\ref{sec:4A}, as for $(1/r)_\eps$ in Eq.~(\ref{eq:28}); for the transverse photon exchange of the Breit interaction
\begin{equation}
\frac12\biggl(\frac{\delta^{ij}}r+\frac{r^ir^j}{r^3}\biggr)_\eps=\frac{4\pi}{C_\eps}\int_q\frac{e^{i\vq\cdot\vr}}{q^2}\Bigl(\delta^{ij}-\frac{q^iq^j}{q^2}\Bigr).
\label{eq:35}
\end{equation}
Since we calculate the $m/M$ correction and the proton vertex contains the factor $1/M$, 
one can neglect $1/M$ everywhere else and set $\vec R\rightarrow 0$, so that $\vec\rho=\vr$, and $\vec P = -\vec p$.
The vector product is defined only in three dimensions, and in $d$ dimensions all spin-dependent operators are written with the antisymmetric tensor
\begin{align}
\sigma^{ij}&=\frac1{2i}\,[\sigma^i,\sigma^j]\,,\nonumber\\
\sigma^i\sigma^j&=\delta^{ij}+i\,\sigma^{ij},
\label{eq:36}
\end{align}
with $\{\sigma^i,\sigma^j\}=2\,\delta^{ij}$. At $d=3$, $\sigma^{ij}=\epsilon^{ijk}\sigma^k$, and $\sigma^{ij}a^ib^j=\vsig\cdot(\vec a\times\vec b)$. This is the form in which the spin enters the Foldy--Wouthuysen reduction of the Dirac Hamiltonian in $d$ dimensions, through the antisymmetric products $\alpha^i\alpha^j-\alpha^j\alpha^i$. Products of $\sigma^{ij}$ are reduced with Eq.~(\ref{eq:36}) in $d$ dimensions, and the same convention is used in all energy regions. Without the quantum electromagnetic field the relativistic correction is
\begin{align}
H^{(4)}&=H_k+H_d+H_{\rm so},\nonumber\\
H_k&=-\frac{p^4}8,\nonumber\\
H_d&=\frac{\nabla^2V}8,\nonumber\\
H_{\rm so}&=\frac14\,\sigma^{ij}(\partial_iV)\,p^j,
\label{eq:37}
\end{align}
where $H_k$ is the relativistic correction to the kinetic energy, $H_d$ the Darwin term, and $H_{\rm so}$ the spin--orbit interaction, which vanishes for $S$ states. The corresponding correction to the wave function is
\begin{align}
\delta\psi&=G'\,H^{(4)}\,\psi,\nonumber\\
G'&=\Bigl(\frac1{E-H_0}\Bigr)',\nonumber\\
\delta\phi&=\delta\psi-\frac{p^2}8\psi,
\label{eq:38}
\end{align}
where $\psi_{\rm FW}=\psi+\delta\psi$ is the FW wave function, and $\delta\phi$ is the combination which enters the middle-energy part, Sec.~\ref{sec:4C}.
The low-energy photon (in the Coulomb gauge) couples to the currents of both particles. 
For the electron, neglecting $1/M$ terms, the part of $H$ linear in $\vec A(\vec r)$ is $e\vec A\!\cdot\!\vec j$ with
\begin{align}
j^i(\vk)&=\tfrac12\{p^i,e^{i\vk\cdot\vr}\}+\delta j^i+\tfrac{ik}4\,\sigma^{ji}p^j\nonumber\\
&\quad+\tfrac i2\,\sigma^{ji}k^j\,e^{i\vk\cdot\vr},\nonumber\\
\delta j^i&=i\,[H^{(4)},r^i]=-\tfrac12p^2p^i+\tfrac14\,\sigma^{ji}\,\partial_jV,
\label{eq:39}
\end{align}
where $\delta j$ is the relativistic correction to the electron current. The third term of $j^i$, $\tfrac{ik}4\,\sigma^{ji}p^j$, comes from the spin--orbit term of Eq.~(\ref{eq:34}), the one with $\sigma^{ij}\bigl[E^i\pi^j-\pi^iE^j\bigr]$, in which $\vec E$ is the electric field $-\partial_t\vec A$ of the photon and the time derivative gives the photon energy $k$. The fourth term, $\tfrac i2\,\sigma^{ji}k^j\,e^{i\vk\cdot\vr}$, comes from the coupling of the spin to the magnetic field of the photon, the term with $\sigma^{ij}F^{ij}$ of Eq.~(\ref{eq:34}).
This current agrees with the original calculation of the nonrecoil $\alpha\,(Z\,\alpha)^6$ correction in Ref.~\cite{nrqed}.
Expanding in $\vk\!\cdot\!\vr$,
\begin{align}
j^i(\vk)&=p^i+\delta j^i+\tfrac{ik}4\,\sigma^{ji}p^j\nonumber\\
&\quad-\tfrac12\,\sigma^{ji}k^j\,\vk\!\cdot\!\vr\nonumber\\
&\quad+\tfrac12\{p^i,i\vk\!\cdot\!\vr-\tfrac12(\vk\!\cdot\!\vr)^2\}+\dots,
\label{eq:40}
\end{align}
where the leading term $\tfrac i2\,\sigma^{ji}k^j$ of the fourth term of Eq.~(\ref{eq:39}) is omitted, because it is odd in $\vk$ and does not contribute after the integration over the directions of $\vk$.
The current of Eq.~(\ref{eq:40}) has three spin-dependent terms: the spin part $\tfrac14\,\sigma^{ji}\,\partial_jV$ of $\delta j^i$, and the third and the fourth term, which are the couplings to the electric and to the magnetic field of the photon. The last two cancel. In the average over the directions of $\vk$ with the transverse projector of the photon, its part $k^ik^j/k^2$ gives the factor $\frac{d-1}d$ in the third term and vanishes in the fourth one, because $\sigma^{ai}k^ak^i=0$, and $k^ak^b\to k^2\,\delta^{ab}/d$, so that
\begin{align}
&\Bigl(\delta^{ij}-\frac{k^ik^j}{k^2}\Bigr)\Bigl[\tfrac{ik}4\,\sigma^{ai}p^a-\tfrac12\,\sigma^{ai}k^a\,\vk\!\cdot\!\vr\Bigr]\nonumber\\
&\qquad\to\frac{d-1}d\,\frac{ik}4\,\sigma^{aj}p^a-\frac{k^2}{2d}\,\sigma^{aj}r^a.
\label{eq:41}
\end{align}
The current acts on $\psi$ and is followed by the propagator
\begin{equation}
G=\frac1{E-H_0-k}.
\label{eq:42}
\end{equation}
With $p^a\psi=i\,(H_0-E)\,r^a\psi$ and $G\,(H_0-E)=-1-k\,G$,
\begin{equation}
G\,\sigma^{aj}p^a\,\psi=-ik\,G\,\sigma^{aj}r^a\,\psi-i\,\sigma^{aj}r^a\,\psi,
\label{eq:43}
\end{equation}
where the last term leads to a scaleless $k$-integral, which vanishes in dimensional regularization, and the two terms of Eq.~(\ref{eq:41}) add to
\begin{equation}
\frac{d-3}{4d}\,k^2\,G\,\sigma^{aj}r^a\,\psi,
\label{eq:44}
\end{equation}
which vanishes at $d=3$. Its contribution to $E_L$ behaves at large $k$ as $k^{-4}\la\sigma^{aj}\,\partial_aV\,\partial_jV\ra=0$, so that there is no pole in $\eps$ which could compensate the factor $d-3$. The spin therefore enters the electron current only through $\delta j^i$, and
\begin{align}
j^i(\vk)&=p^i+\delta j^i\nonumber\\
&\quad+\tfrac12\{p^i,i\vk\!\cdot\!\vr-\tfrac12(\vk\!\cdot\!\vr)^2\}+\dots,
\label{eq:45}
\end{align}
with $\delta j^i$ of Eq.~(\ref{eq:39}).
The coupling of the low-energy photon to the nucleus follows from the same $H$. 
With $\vec P=-\vp$  the term linear in $\vec A(\vec 0)$ is $Ze\,\vec A\cdot\vec j_N/M$,
\begin{align}
j_N^j&=p^j+\delta j_N^j,\nonumber\\
\delta j_N^j&=-\frac\Za4\Bigl\{p^a,\Bigl(\frac{\delta^{aj}}r+\frac{r^ar^j}{r^3}\Bigr)_\eps\Bigr\}+\frac12\,\sigma^{aj}\,\partial_aV\,.
\label{eq:46}
\end{align}
The first term comes from the Breit interaction in Eq.~(\ref{eq:34}), where the transversality of Eq.~(\ref{eq:35}) allows the symmetrization, and the second one from the spin--orbit term with $\vec\Pi$. The latter has the same form as the spin part of $\delta j$ in Eq.~(\ref{eq:39}), with the factor $-2$ of Eq.~(\ref{eq:34}) and the opposite charge of the nucleus giving $\tfrac12$ instead of $\tfrac14$. It is the magnetic coupling of the electron spin to the nucleus, since in $d$ dimensions
\begin{align}
\sigma^{ab}q^b\Bigl(\delta^{aj}-\frac{q^aq^j}{q^2}\Bigr)&=\sigma^{jb}q^b,\nonumber\\
\frac\Za2\,\sigma^{ab}\partial_b\Bigl(\frac{\delta^{aj}}r+\frac{r^ar^j}{r^3}\Bigr)_\eps&=\sigma^{aj}\,\partial_aV.
\label{eq:47}
\end{align}
The recoil correction is the second-order shift due to the exchange of the low-energy photon between the electron and the nucleus,
\begin{align}
E_L&=\frac{4\pi\Za}M\int\frac{d^dk}{(2\pi)^d\,2k}\Bigl(\delta^{ij}-\frac{k^ik^j}{k^2}\Bigr)\nonumber\\
&\quad\times2\,{\rm Re}\Bigl\langle\psi'\Bigl|j_N^j\,\frac1{E'-k-H}\,j^i(\vk)\Bigr|\psi'\Bigr\rangle,
\label{eq:48}
\end{align}
where from now on
\begin{align}
H&=H_0+H^{(4)},\nonumber\\
H\psi'&=E'\psi'.
\label{eq:49}
\end{align}
The leading term is the dipole contribution $2E_{L0}$, analogous to the Bethe logarithm,
\begin{equation}
\begin{split}E_{L0}&=\frac{4\pi\Za}M\int\frac{d^dk}{(2\pi)^d\,2k}\Bigl(\delta^{ij}-\frac{k^ik^j}{k^2}\Bigr)\\&\quad\times\bigl\langle p^i\,G\,p^j\bigr\rangle,\end{split}
\label{eq:50}
\end{equation}
which is of order $(\Za)^5$ and is the low-energy part of the Salpeter correction. Its corrections of relative order $(\Za)^2$ are the perturbations by the three terms of $H^{(4)}$, the retardation, and the corrections to the currents,
\begin{align}
E_L&=2\,(E_{Lk}+E_{Ld}+E_{L\rm so})+E_{Lq}\nonumber\\
&\quad+E_{Lj}+E_{LT}+3E_{L\sigma},
\label{eq:51}
\end{align}
where
\begin{align}
E_{Lk}&=\delta_kE_{L0},\nonumber\\
E_{Ld}&=\delta_dE_{L0},\nonumber\\
E_{L\rm so}&=\delta_{\rm so}E_{L0},\nonumber\\
E_{Lq}&=-\frac{4\pi\Za}M\int\frac{d^dk}{(2\pi)^d\,2k}\Bigl(\delta^{ij}-\frac{k^ik^j}{k^2}\Bigr)\nonumber\\
&\quad\times\la p^i(\vk\!\cdot\!\vr)^2G\,p^j\ra,\nonumber\\
E_{Lj}&=-\frac{4\pi\Za}M\,\frac{d-1}d\int\frac{d^dk}{(2\pi)^d\,2k}\,\la p^2p^i\,G\,p^i\ra,\nonumber\\
E_{LT}&=-\frac{4\pi\Za}M\,\frac{d-1}d\int\frac{d^dk}{(2\pi)^d\,2k}\nonumber\\
&\quad\times\Za\,\Big\la\Big(\frac{\delta^{ia}}r+\frac{r^ir^a}{r^3}\Big)_\eps p^a\,G\,p^i\Big\ra,\nonumber\\
E_{L\sigma}&=\frac{4\pi\Za}M\,\frac{d-1}{2d}\int\frac{d^dk}{(2\pi)^d\,2k}\,\la\sigma^{ji}(\partial_jV)\,G\,p^i\ra,
\label{eq:52}
\end{align}
and $\delta_k$, $\delta_d$, and $\delta_{\rm so}$ denote the first-order perturbation $\delta_Q$ of the resolvent, of the energy and of the wave function by $Q=H_k$, $H_d$, and $H_{\rm so}$,
\begin{align}
\delta_Q\ev{p^iG\,p^j}&=\ev{p^i\,G\,(Q-\ev Q)\,G\,p^j}\nonumber\\
&\quad+2\,\Bigl\langle Q\,\frac1{(E-H_0)'}\,p^i\,G\,p^j\Bigr\rangle .
\label{eq:53}
\end{align}
The factor $2$ of the first three terms comes from $2\,{\rm Re}$ in Eq.~(\ref{eq:48}). The part $E_{Lq}$ is the quadrupole term of Eq.~(\ref{eq:45}), $E_{Lj}$ comes from the term $-\frac12p^2p^i$ of $\delta j$, $E_{LT}$ from the first term of $\delta j_N$, and $3E_{L\sigma}$ from the spin parts of $\delta j$ and $\delta j_N$. This decomposition is the same as for the low-energy part of the one-loop self-energy~\cite{nrqed}, and the same parts enter the self-energy radiative recoil correction, Sec.~\ref{sec:5A}. The terms linear in $\vk$ vanish after the angular average. We consider an arbitrary state, and use $G$ of Eq.~(\ref{eq:42}) and the notation $\ev{\vp\,Q\,\vp}\equiv\ev{p^i\,Q\,p^i}$.

After the angular average each of these parts has the form
\begin{align}
E_{Li}&=\frac{\Za}{\pi M}\int_0^\infty dk\,k^{d-2}\,f_i(k),\nonumber\\
n_d&=\frac\pi\Za\,\frac{4\pi\Za\,\Omega_d}{2(2\pi)^d}=(4\pi)^\eps\,\frac{\Gamma(\frac32)}{\Gamma(\frac32-\eps)}\ \xrightarrow{d=3}\ 1,
\label{eq:54}
\end{align}
where the factor $n_d$ of the angular integration in $d$ dimensions is included in $f_i$. In the coefficients $a_i$ below it appears together with the factor $1/C_\eps$ of the Coulomb potential, Eq.~(\ref{eq:28}), and of $\ev{r^{-4}}_\eps$, Eq.~(\ref{eq:73}), in the combination
\begin{equation}
\frac{n_d}{C_\eps}=\frac{\Gamma(\frac32)}{\Gamma(\frac32-\eps)\,\Gamma(1+\eps)}=1+\eps\,(2-2\ln2)+O(\eps^2).
\label{eq:55}
\end{equation}
The integral diverges at large $k$, and in $d$ dimensions the divergence becomes a pole in $\eps$. As in the calculation of the self-energy~\cite{nrqed}, the part of $f_i$ which is responsible for the divergence is obtained analytically in $d$ dimensions, and the remainder is integrated numerically at $d=3$ and defines a Bethe logarithm. We split
\begin{align}
E_{Li}&=\frac{Z\,\alpha}{\pi\,M}\,\int_0^\Lambda dk\,k\,f_i(k) + \frac{Z\,\alpha}{\pi\,M}\,\int_\Lambda^\infty dk\,k^{d-2}\,f_i(k)
\label{eq:56}
\\ =&\ E^{(1)}_{Li} + E^{(2)}_{Li}. \nonumber
\end{align}
The first part, $E^{(1)}_{Li}$, is calculated with $d=3$ and the second one, $E^{(2)}_{Li}$, in arbitrary $d$. Since $\Lambda$ is arbitrary,
after the expansion in $\eps$ we take the limit $\Lambda\rightarrow\infty$, so that
\begin{align}
E^{(1)}_{Li} =&\ \lim_{\Lambda\rightarrow\infty} \frac{Z\,\alpha}{\pi\,M}\,\int_0^\Lambda dk\,k\,f_i(k)\,,
\label{eq:57}
\end{align}
with the convention that all positive powers of $\Lambda$, including $\sqrt\Lambda$, are dropped and $\ln\Lambda\rightarrow 0$;
similarly
\begin{align}
E^{(2)}_{Li} =&\ \lim_{\Lambda\rightarrow\infty}\frac{Z\,\alpha}{\pi\,M}\,\int_\Lambda^\infty dk\,k^{d-2}\,f_i(k)\,,
\label{eq:58}
\end{align}
where the integral is first expanded in $\eps$ up to $\eps^0$, with the poles in $\eps$ kept, and then the same rule is applied to the powers and logarithms of $\Lambda$. The rule $\ln\Lambda\to0$ is consistent in $E^{(2)}_{Li}$ because the terms $\ln\Lambda/\eps$ cancel there, see Eq.~(\ref{eq:65}) below. In both $E^{(1)}_{Li}$ and $E^{(2)}_{Li}$ the photon energy $k$ and the cutoff $\Lambda$ are in atomic units, $m(\Za)^2$, i.e.\ at $m=\Za=1$, and the expansion coefficients $c_{j,i}$, $a_i$ and $b_i$ below are rescaled to these units. The same unit in both parts is required for the logarithms of $\Lambda$ to cancel; the dependence on $\Za$ is restored afterwards with Eq.~(\ref{eq:32}).
At $d=3$, $f_i(k)$ has the large-$k$ expansion
\begin{align}
f_i =&\ c_{1,i}\,k+c_{2,i}+\frac{c_{3,i}}{k}+\frac{c_{4,i}}{(2k)^{3/2}}+\frac{c_{5,i}\ln k+c_{6,i}}{k^2}+\dots.
\label{eq:59}
\end{align}
For $E^{(2)}_{Li}$, the only relevant terms of the expansion in $d$ dimensions are
\begin{align}
f_i =&\ \frac{a_i(\eps)}{k^2} + \frac{b_i(\eps)}{k^{2+2\eps}}.
\label{eq:60}
\end{align}
There are two contributions to these expansion coefficients at large $k$.

\emph{Expansion in $(H_0-E)/k$.} For $k\gg(\Za)^2$ and the electron momenta $p\sim\Za$ the resolvent is expanded,
\begin{equation}
G=-\sum_{n\ge0}\frac{(E-H_0)^n}{k^{n+1}},
\label{eq:61}
\end{equation}
and $f_i$ becomes a series in $1/k$ whose coefficients are expectation values of local operators. At $d=3$ it gives the coefficients $c_{1,i}$, $c_{2,i}$, $c_{3,i}$ of Eq.~(\ref{eq:59}), and in $d$ dimensions the coefficient $a_i(\eps)$ of Eq.~(\ref{eq:60}). The operators in $a_i$ are singular at $d=3$, and their expectation values are evaluated with the $d$-dimensional wave function. The terms $c_{1,i}k$, $c_{2,i}$ and $c_{3,i}/k$ are not needed in $d$ dimensions: their integrals over $k>\Lambda$ have no poles in $\eps$ and cancel the corresponding powers of $\Lambda$ in $E^{(1)}_{Li}$.

\emph{Large electron momenta.} For $S$ states there is a second contribution, from the electron momenta $p\sim\sqrt{2k}$, where the kinetic energy of the electron is of the order of the photon energy and the expansion in $(H_0-E)/k$ is not valid. In this region only the behavior of $\psi$ and $\delta\psi$ at small $r$ matters, which is fixed by $\psi(0)$ and $g$, and the resolvent is the free one, $-2/(p^2+2k-2E)$, with at most one Coulomb exchange. All integrals are expressed by $\Gamma$ functions. In $d$ dimensions this region gives the term $b_i(\eps)/k^{2+2\eps}$ of Eq.~(\ref{eq:60}); the additional factor $k^{-2\eps}$ arises because the coefficient of $r^{2-d}$ in $V$ has the dimension of $k^\eps$. At $d=3$ the same region gives in addition the half-integer term $c_{4,i}/(2k)^{3/2}$ of Eq.~(\ref{eq:59}), up to terms of order $k^{-5/2}$, which are integrable. Both $b_i$ and $c_{4,i}$ are proportional to $\psi(0)^2$ with state-independent coefficients.

\emph{Poles.} With Eq.~(\ref{eq:60})
\begin{align}
E^{(2)}_{Li}&=\frac{\Za}{\pi M}\int_\Lambda^\infty dk\Bigl[a_i\,k^{-1-2\eps}+b_i\,k^{-1-4\eps}\Bigr]+\dots\nonumber\\
&=\frac{\Za}{\pi M}\Bigl[\frac{a_i}{2\eps}\,\Lambda^{-2\eps}+\frac{b_i}{4\eps}\,\Lambda^{-4\eps}\Bigr]+\dots,
\label{eq:62}
\end{align}
where the dots denote the integrals of the power terms, which cancel the powers of $\Lambda$ in $E^{(1)}_{Li}$.
The coefficients $a_i$ and $b_i$, given below in Eqs.~(\ref{eq:71})--(\ref{eq:78}), depend on $d$ through the $d$-dimensional expectation values and through rational functions of $d$, and each of them has at most a simple pole in $\eps$ at $d=3$. These poles are opposite,
\begin{align}
a_i&=\frac{A_i}\eps+O(1),\nonumber\\
b_i&=-\frac{A_i}\eps+O(1),
\label{eq:63}
\end{align}
so that the sum of the two terms of Eq.~(\ref{eq:60}) has a finite limit at $d=3$, which is the logarithmic term of Eq.~(\ref{eq:59}) with
\begin{align}
c_{5,i}&=2A_i,\nonumber\\
c_{6,i}&=\lim_{\eps\to0}\bigl(a_i+b_i\bigr).
\label{eq:64}
\end{align}
In Eq.~(\ref{eq:62}) the two poles give the double pole $\Za\,A_i/(4\pi\eps^2M)$, and the expansion of $\Lambda^{-2\eps}$ and $\Lambda^{-4\eps}$ gives 
\begin{align}
E^{(2)}_{Li}&=\frac{\Za}{\pi M}\Bigl[\frac{a_i}{2\eps}+\frac{b_i}{4\eps}\Bigr]\nonumber\\
&\quad-\frac{\Za}{\pi M}\biggl(\frac{c_{5,i}}2\ln^2\Lambda+c_{6,i}\ln\Lambda\biggr) +\ldots\,,
\label{eq:65}
\end{align}
where the dots denote the positive powers of $\Lambda$. The logarithms cancel those of $\Lambda$ in $E^{(1)}_{Li}$, so after the expansion in large $\Lambda$ we can set $\Lambda = 1$ in the logarithmic terms. 

\emph{Bethe logarithms.} We define the relativistic recoil Bethe logarithms as the finite part of $E^{(1)}_{Li}$, in accordance with Ref.~\cite{nrqed},
\begin{align}
\beta_i&=\lim_{\Lambda\to\infty}\Bigl[\int_0^\Lambda dk\,k\,f_i(k)-\frac{c_{1,i}}3\Lambda^3-\frac{c_{2,i}}2\Lambda^2-c_{3,i}\Lambda\nonumber\\
&\quad-c_{4,i}\sqrt{\frac\Lambda2}-\frac{c_{5,i}}2\ln^2\Lambda-c_{6,i}\ln\Lambda\Bigr],
\label{eq:66}
\end{align}
with $k$ and $\Lambda$ in units of $m(\Za)^2$, and $f_i$ and the coefficients $c_{j,i}$ rescaled accordingly and multiplied by $n^3$ for all states. The subtracted terms are those of the large-$k$ expansion (\ref{eq:59}) integrated up to $\Lambda$; they cancel against $E^{(2)}_{Li}$, Eq.~(\ref{eq:62}), and for $\Lambda\to\infty$
\begin{equation}
E_{Li}=\frac{m^2}M\,(\Za)^7\,\Bigl(\frac{p_A}{\Za}\Bigr)^{\!8}\,\Bigl\{\frac1\pi\Bigl[\frac{a_i}{2\eps}+\frac{b_i}{4\eps}\Bigr]+\frac{\beta_i}{\pi n^3}\Bigr\},
\label{eq:67}
\end{equation}
where $a_i$ and $b_i$ are taken in atomic units, and the factor $(p_A/\Za)^8$ is that of Eq.~(\ref{eq:31}) for the low-energy part. Because $n_d$ enters the coefficients only through $n_d/C_\eps$, Eq.~(\ref{eq:55}), the constants $\gamma_E$ and $\ln\pi$ do not appear in $a_i$ and $b_i$. This factor is expanded in $\eps$ with Eq.~(\ref{eq:32}), with $\tau=8$ for all states. The results below are written in atomic units and multiply $\frac{m^2}M(\Za)^7$.
Explicitly, the Bethe logarithms of the parts of Eq.~(\ref{eq:52}) are, in atomic units,
\begin{align}
\frac{\beta_k}{n^3}&=\frac23\,\mathrm{FP}\!\int_0^\Lambda\!dk\,k\,\delta_k\la p^iGp^i\ra,\nonumber\\
\frac{\beta_d}{n^3}&=\frac23\,\mathrm{FP}\!\int_0^\Lambda\!dk\,k\,\delta_d\la p^iGp^i\ra,\nonumber\\
\frac{\beta_{\rm so}}{n^3}&=\frac23\,\mathrm{FP}\!\int_0^\Lambda\!dk\,k\,\delta_{\rm so}\la p^iGp^i\ra,\nonumber\\
\frac{\beta_q}{n^3}&=-\mathrm{FP}\!\int_0^\Lambda\!dk\,k\int\!\frac{d\Omega}{\Omega_d}\Big(\delta^{ij}-\frac{k^ik^j}{k^2}\Big)\nonumber\\
&\quad\times\la p^i(\vec k\cdot\vec r)^2Gp^j\ra,\nonumber\\
\frac{\beta_j}{n^3}&=-\frac23\,\mathrm{FP}\!\int_0^\Lambda\!dk\,k\,\la p^2p^iGp^i\ra,\nonumber\\
\frac{\beta_T}{n^3}&=-\frac23\,\mathrm{FP}\!\int_0^\Lambda\!dk\,k\,\Big\la\Big[\frac{\delta^{ia}}r+\frac{r^ir^a}{r^3}\Big]p^aGp^i\Big\ra,\nonumber\\
\frac{\beta_\sigma}{n^3}&=\frac13\,\mathrm{FP}\!\int_0^\Lambda\!dk\,k\,\la\sigma^{ji}(\partial_jV)\,G\,p^i\ra,
\label{eq:68}
\end{align}
where FP denotes the finite part of Eq.~(\ref{eq:66}), without the terms $\Lambda^n$, $\Lambda^{1/2}$, $\ln\Lambda$ and $\ln^2\Lambda$, and the integral with $d\Omega/\Omega_d$ is the average over the direction of $\vec k$, with $\Omega_d=4\pi$ at $d=3$. For $S$ states $\beta_{\rm so}=\beta_\sigma=0$. For $l>0$, $\beta_{\rm so}$ and $\beta_\sigma$ are proportional to the spin--orbit eigenvalue
\begin{align}
s_L\equiv\ev{\vsig\!\cdot\!\vec L}&=j(j+1)-l(l+1)-\frac34\nonumber\\
&=\begin{cases}l,&j=l+\frac12,\\-l-1,&j=l-\frac12,\end{cases}
\label{eq:69}
\end{align}
and the remaining Bethe logarithms do not depend on $j$. Their numerical calculation is described in Appendix~\ref{sec:D}, and the values are given in Tables~\ref{tab:5} and \ref{tab:6}.

\emph{Perturbation by $H^{(4)}$.} The coefficients $a_k$, $a_d$, and $a_{\rm so}$ come from the term $-(E-H_0)/k^2$ of $G$, which gives in $\ev{p^iG\,p^i}$ the term $-\ev{p^i(E-H_0)p^i}=\frac12\ev{\nabla^2V}$. Its perturbation by $Q$ consists of $2\ev{\psi|\nabla^2V|\delta_Q\psi}$ and of the double commutator $\frac12[p^i,[Q,p^i]]$ for the Darwin and the spin--orbit terms. With $\nabla^2V$ proportional to $\dd$, Eq.~(\ref{eq:28}), the perturbation of the wave function by $H_k$ is expressed for $S$ states by $\delta\phi$ of Eq.~(\ref{eq:38}) with Eq.~(\ref{eq:A15}),
\begin{align}
\Big\la H_k\,\frac1{(E-H_0)'}\,\dd\Big\ra&=\ev{\psi|\dd|\delta\phi}+\frac E4\ev{\dd}\nonumber\\
&-\frac\pi{2C_\eps}\Big\la\dd\,\frac1{(E-H_0)'}\,\dd\Big\ra ,
\label{eq:70}
\end{align}
and for all states, with $n_d/C_\eps$ of Eq.~(\ref{eq:55}),
\begin{align}
a_k&=4\pi\,\frac{n_d}{C_\eps}\,\frac{d-1}d\,\Big[\ev{\psi|\dd|\delta\phi}+\frac E4\ev{\dd}\nonumber\\
&\quad-\frac\pi{2C_\eps}\Big\la\dd\,\frac1{(E-H_0)'}\,\dd\Big\ra\Big],\nonumber\\
a_d&=4\pi\,\frac{n_d}{C_\eps}\,\frac{d-1}d\,\Big[-\frac E4\ev{\dd}+\frac18\ev{\vp\,\dd\,\vp}\nonumber\\
&\quad+\frac\pi{2C_\eps}\Big\la\dd\,\frac1{(E-H_0)'}\,\dd\Big\ra\Big],\nonumber\\
a_{\rm so}&=\frac\pi2\,\frac{n_d}{C_\eps}\,\frac{d-1}d\,i\ev{\sigma^{ij}\,p^i\,\dd\,p^j}.
\label{eq:71}
\end{align}
In the sum $a_k+a_d$ the terms with $E$ and with the second-order matrix element cancel. The large electron momenta give for $S$ states
\begin{align}
b_k&=4\pi\ev{\dd}\Bigl[-\frac1{6\eps}-\frac{41}{18}+\frac83\ln2+\eps\Bigl(-\frac{230}{27}\nonumber\\
&\quad+\frac{172}9\ln2-\frac{40}3\ln^22+\frac{\pi^2}9\Bigr)+O(\eps^2)\Bigr],\nonumber\\
b_d&=4\pi\ev{\dd}\Bigl[\frac1{12\eps}+\frac{29}{36}-\ln2+\eps\Bigl(\frac{91}{27}\nonumber\\
&\quad-7\ln2+\frac{14}3\ln^22-\frac{\pi^2}{36}\Bigr)+O(\eps^2)\Bigr],
\label{eq:72}
\end{align}
and $b_{\rm so}=0$; for $l\ge1$ also $b_k=b_d=0$. The terms shown are those needed in Eq.~(\ref{eq:67}). The operator $\sigma^{ij}p^i\dd p^j$ is anti-Hermitian, so that its expectation value is imaginary; $-i\,\sigma^{ij}p^i\dd p^j=-\sigma^{ij}\bigl(\partial_i\dd\bigr)p^j$ is the contact analogue of the spin--orbit operator $\sigma^{ij}(\partial_iV)p^j$.

\emph{Retardation.} The quadrupole term of Eq.~(\ref{eq:45}) gives $E_{Lq}$ of Eq.~(\ref{eq:52}), which does not depend on the spin. The coefficient $a_q$ of Eq.~(\ref{eq:60}) is proportional to the expectation value of $(\nabla V)^2$, apart from local terms for $S$ states. We denote
\begin{equation}
\ev{r^{-4}}_\eps\equiv C_\eps\ev{(\nabla V)^2},
\label{eq:73}
\end{equation}
which at $d=3$ is $\ev{r^{-4}}$. For $S$ states it has the pole
\begin{equation}
\frac1{4\pi}\ev{r^{-4}}_\eps=-\frac{\ev{\dd}}{2\eps}+O(\eps^0),
\label{eq:74}
\end{equation}
and for $l\ge1$ it is finite. The coefficient $a_q$ comes from the term $-(E-H_0)^3/k^4$ of $G$. Moving the factors $E-H_0$ onto the wave function by commutators, averaging over the directions of $\vk$ and integrating by parts with the $d$-dimensional Schr\"odinger equation one obtains
\begin{align}
a_q&=\frac{n_d}{C_\eps}\,\frac{d-1}{d\,(d+2)}\,\Bigl[\frac{5d-d^2-2}2\,\ev{r^{-4}}_\eps\nonumber\\
&\quad+8\pi E\ev{\dd}\Bigr],
\label{eq:75}
\end{align}
and the large electron momenta give for $S$ states
\begin{align}
b_q&=4\pi\ev{\dd}\Bigl[\frac2{15\eps}+\frac{17}{225}\nonumber\\
&\quad+\eps\Bigl(-\frac{8173}{3375}+4\ln2-\frac{32}{15}\ln^22+\frac{4\pi^2}{45}\Bigr)+O(\eps^2)\Bigr],
\label{eq:76}
\end{align}
and $b_q=0$ for $l\ge1$.

\emph{Corrections to the currents.} The remaining parts come from the relativistic correction to the current of the electron and from the correction to the current of the nucleus. Their coefficients $a_i$ come from the term $-(E-H_0)/k^2$ of $G$, with $(E-H_0)\,p^i\psi=-i\,(\partial_iV)\,\psi$, and are the expectation values of the commutators of the currents with $\partial_iV$. The spin parts of $\delta j$ and $\delta j_N$ do not contribute. The electron current gives $-\ev{(\nabla V)^2}-E\ev{\nabla^2V}$, and the nuclear current $\frac{d-1}2\ev{(\nabla V)^2}$, so that for all states
\begin{align}
a_j&=-\frac{n_d}{C_\eps}\,\frac{d-1}d\,\Big[\ev{r^{-4}}_\eps+4\pi E\ev{\dd}\Big],\nonumber\\
a_T&=\frac{n_d}{C_\eps}\,\frac{d-1}d\,(1-\eps)\ev{r^{-4}}_\eps,\nonumber\\
a_\sigma&=0,
\label{eq:77}
\end{align}
and $(\nabla V)^2$ cancels in the sum $a_j+a_T$ at $d=3$. The large electron momenta give for $S$ states
\begin{align}
b_j&=4\pi\ev{\dd}\Bigl[-\frac1{3\eps}+\frac{19}9-\frac43\ln2+\eps\Bigl(\frac{308}{27}\nonumber\\
&\quad-\frac{212}9\ln2+\frac{40}3\ln^22-\frac{\pi^2}3\Bigr)+O(\eps^2)\Bigr],\nonumber\\
b_T&=4\pi\ev{\dd}\Bigl[\frac1{3\eps}+\frac{14}9-\frac43\ln2+\eps\Bigl(\frac{109}{27}\nonumber\\
&\quad-\frac{56}9\ln2+\frac83\ln^22+\frac{\pi^2}9\Bigr)+O(\eps^2)\Bigr],
\label{eq:78}
\end{align}
and $b_\sigma=0$; for $l\ge1$ also $b_j=b_T=0$.

With Eq.~(\ref{eq:67}), the weights of Eq.~(\ref{eq:51}), the coefficients of Eqs.~(\ref{eq:71})--(\ref{eq:78}), and the factor of Eq.~(\ref{eq:31}) with $\tau=8$, the low-energy part for an arbitrary state is
\begin{widetext}
\begin{align}
E_L=\frac{m^2}M(\Za)^7\Bigl\{&\frac43\Bigl(\frac1\eps+8\lnz+\frac53-2\ln2\Bigr)\Bigl[2\ev{\psi|\dd|\delta\phi}-E\ev{\dd}\Bigr]\nonumber\\
&+\frac8{15}\Bigl(\frac1\eps+8\lnz+\frac{31}{15}-2\ln2\Bigr)E\ev{\dd}\nonumber\\
&+\Bigl[\frac13\Bigl(\frac1\eps+8\lnz\Bigr)+\frac59-\frac23\ln2\Bigr]\bigl(\ev{\vp\,\dd\,\vp}+i\ev{\sigma^{ij}\,p^i\,\dd\,p^j}\bigr)\nonumber\\
&+\frac2{15\pi}\Bigl(\frac1\eps+8\lnz+\frac1{15}-2\ln2\Bigr)\ev{r^{-4}}_\eps\nonumber\\
&+\ev{\dd}\Bigl[-\frac1{30\eps^2}+\Bigl(\frac{359}{450}+\frac23\ln2-\frac4{15}\lnz\Bigr)\frac1\eps+\frac{16}{15}\ln^2(\Za)^{-2}\nonumber\\
&+\Bigl(\frac{2284}{225}+\frac{64}{15}\ln2\Bigr)\lnz+\frac{12878}{3375}-\frac{592}{225}\ln2-\frac{10}3\ln^22+\frac{\pi^2}{90}\Bigr]+\frac1{\pi n^3}\,\mathcal L_{\rm rec}\Bigr\},
\label{eq:79}
\end{align}
\end{widetext}
with
\begin{equation}
\mathcal L_{\rm rec}=2\,(\beta_k+\beta_d+\beta_{\rm so})+\beta_q+\beta_j+\beta_T+3\beta_\sigma,
\label{eq:80}
\end{equation}
given in Table~\ref{tab:2}. The expectation values are in atomic units in $d$ dimensions, and the products are expanded in $\eps$ up to $\eps^0$. For $S$ states $\delta\phi$ is singular at the origin, Eq.~(\ref{eq:A9}), and we define in $d$ dimensions the function
\begin{align}
\delta\phi'(r)&=\delta\phi(r)+\frac{g^2\,r^{4\eps}-1}{8\,\eps}\,\psi(r)\nonumber\\
&\xrightarrow{d=3}\ \delta\phi(r)+\frac12\,(\ln r+\gamma_E)\,\psi(r),
\label{eq:81}
\end{align}
with $g$ of Eq.~(\ref{eq:28}), which is finite at the origin and is used for all states. For an arbitrary $\Za$, $g$ is replaced by $\Za\,g$ and the constant $1$ in the numerator by $p_A^2$ of Eq.~(\ref{eq:30}), so that $\delta\phi'$ scales with $\Za$ in the same way as $\delta\phi$. For $S$ states $2\ev{\psi|\dd|\delta\phi}$ and $\frac1{4\pi}\ev{r^{-4}}_\eps$ have the poles of Eqs.~(\ref{eq:A14}) and (\ref{eq:74}).

\subsection{Middle-energy part}\label{sec:4C}

For $\omega\sim k\sim m\Za$ the electron is nonrelativistic, and Eq.~(\ref{eq:24}) is written with the Foldy--Wouthuysen (FW) Hamiltonian $H_{\rm FW}$ of the electron in the field of the exchanged photons~\cite{nrqed}. It is the electron part of Eq.~(\ref{eq:34}) with $\vec\pi=\vp+\vec{\mathcal A}_T$ and $e\vec E\to\nabla V-\partial_t\vec{\mathcal A}_T$, where the term with the square of the electric field is needed because $\partial_t\mathcal A_T\sim\omega\,\mathcal A_T$ with $\omega\sim m\Za$. With $m=1$,
\begin{align}
E_{\rm rec}&=-\frac1{C_\eps M}\int_s\frac{d\omega}{2\pi i}\Bigl\langle\psi_{\rm FW}\Bigl|D^j(-\omega)\nonumber\\
&\quad\times\frac1{E+\omega-H_{\rm FW}}\,D^j(\omega)+\frac12\,S(\omega)\Bigr|\psi_{\rm FW}\Bigr\rangle,
\label{eq:82}
\end{align}
where the factor $1/C_\eps$ is that of the photon pair, rules (i) and (ii) of Sec.~\ref{sec:4A}. The photon pair is the vector potential
\begin{equation}
\mathcal A_T^{aj}=-4\pi\Za\,G_T^{aj}(\omega,\vr)
\label{eq:83}
\end{equation}
in the temporal gauge, where the index $j$ belongs to the nuclear current at the other end of the photon line. It couples to the electron through the vertex $D^j(\Omega)$, which is the part of $H_{\rm FW}$ linear in $\mathcal A_T$, with $\Omega=\omega$ for absorption and $\Omega=-\omega$ for emission, and through the seagull $S(\omega)$, which is the part quadratic in $\mathcal A_T$ and is shared by the two time orderings; $\psi_{\rm FW}$ is the FW wave function of Eq.~(\ref{eq:38}). Since $\omega\sim p\sim(E-V)/\omega\sim\Za$, the propagator and the vertex are expanded,
\begin{align}
\frac1{E+\omega-H_{\rm FW}}&=\frac1\omega+\frac1{\omega^2}(H_0-E)+\dots,\nonumber\\
D^j(\Omega)&=D_0^j+\frac{i\Omega}8\,Y^j+\dots,\nonumber\\
D_0^j&=\frac12\{p^a,\mathcal A_T^{aj}\}+\frac12\,\sigma^{ab}\,\partial_a\mathcal A_T^{bj},\nonumber\\
Y^j&=\partial_a\mathcal A_T^{aj}+\sigma^{ab}\bigl(\mathcal A_T^{aj}p^b-p^a\mathcal A_T^{bj}\bigr),
\label{eq:84}
\end{align}
where $D_0^j$ is the leading current and $Y^j$ is the Darwin and spin--orbit coupling to the electric field $i\Omega\,\mathcal A_T$ of the photon. The seagull is
\begin{align}
S(\omega)&=\Bigl(1+\frac{\omega^2}4\Bigr)\mathcal A_T^{aj}\mathcal A_T^{aj}-\frac14\,\{p^2,\mathcal A_T^{aj}\mathcal A_T^{aj}\}\nonumber\\
&\quad-D_0^jD_0^j,
\label{eq:85}
\end{align}
where the term with $\omega^2$ comes from the square of the electric field and the last two terms from $-(\vsig\cdot\vec\pi)^4/8$. The leading term, $\frac12\mathcal A_T^{aj}\mathcal A_T^{aj}$ of the seagull, gives the middle-energy part of the Salpeter correction, $E_M^{(5)}\propto\int_qB(q)\ev{e^{i\vq\cdot\vr}}$ with the photon loop
\begin{align}
B(q)&=\frac1{C_\eps}\int_s\frac{d\omega}{2\pi i}\int_{k_1}\frac1{(\omega^2-k_1^2)(\omega^2-k_2^2)}\nonumber\\
&=\frac{\Gamma(1-\eps)^2\,(q^2)^{-\eps}}{16\pi^2\eps\,\Gamma(2-2\eps)},
\label{eq:86}
\end{align}
where $\vk_2=\vq-\vk_1$, with the pole $-\frac73\frac{(\Za)^2}M\frac1\eps\ev{\dd}$. The terms odd in $\omega$, the term $D_0^j\frac1\omega D_0^j$ and the vertex corrections $-\frac14\{p^2,D_0^j\}$ and $\frac14\sigma^{ab}(\partial_aV)\mathcal A_T^{bj}$, which enter only together with $D_0^j/\omega$, contribute only at even orders, $(\Za)^6$ and $D_{60}$. At $(\Za)^7$ all terms are even in $\omega$, have no residue at $\omega=0$, and do not depend on the treatment of this pole. At $(\Za)^7$ Eq.~(\ref{eq:82}) gives two terms,
\begin{equation}
E_M=E_{M1}+E_{M2},
\label{eq:87}
\end{equation}
where
\begin{align}
E_{M1}&=-\frac1{C_\eps M}\int_s\frac{d\omega}{2\pi i}\Bigl\{\frac{\omega^2}8\ev{\mathcal A_T^{aj}\mathcal A_T^{aj}}\nonumber\\
&\quad-\frac1{16}\ev{\{p^2,\mathcal A_T^{aj}\mathcal A_T^{aj}\}}\nonumber\\
&\quad+\frac1{\omega^2}\ev{D_0^j(H_0-E)D_0^j}+\frac i8\ev{[D_0^j,Y^j]}\nonumber\\
&\quad-\frac12\ev{D_0^jD_0^j}\Bigr\},\nonumber\\
E_{M2}&=-\frac1{C_\eps M}\int_s\frac{d\omega}{2\pi i}\,{\rm Re}\bra{\delta\phi}\mathcal A_T^{aj}\mathcal A_T^{aj}\ket\psi.
\label{eq:88}
\end{align}
The term $E_{M2}$ is the first-order change of the leading $(\Za)^5$ expression when $\psi$ is replaced by $\psi+\delta\phi$, with $\delta\phi$ of Eq.~(\ref{eq:38}). The term $E_{M1}$ collects the corrections to the photon pair at fixed $\psi$: the term with $\omega^2$ from the term $\mathcal E^2/8$ of $H_{\rm FW}$; the term with $p^2$, which is the sum of $-\frac18\{p^2,\mathcal A_T^{aj}\mathcal A_T^{aj}\}$ from the term $-(\vsig\cdot\vec\pi)^4/8$ and of $\frac1{16}\{p^2,\mathcal A_T^{aj}\mathcal A_T^{aj}\}$ from the part $\frac{p^2}8\psi$ of $\delta\psi$; the first correction of the propagator, $\frac1{\omega^2}(H_0-E)$, between the leading currents $D_0^j$; the leading propagator $1/\omega$ between $D_0^j$ and the correction $\frac{i\Omega}8Y^j$ of the vertex, which cancels $1/\omega$; and the seagull term $-D_0^jD_0^j$, which comes from $-(\vsig\cdot\vec\pi)^4/8$.

The integrals over $\omega$ and over the photon momentum in $E_{M2}$ of Eq.~(\ref{eq:88}) give the photon loop $B(q)$ of Eq.~(\ref{eq:86}), which is proportional to $(q^2)^{-\eps}$, so that in coordinate space
\begin{align}
E_{M2}&=-\frac{(\Za)^2}M\,\frac{(d-1)(4d-5)\,\Gamma(1-\eps)^2}{6\,\eps\,\Gamma(2-2\eps)}\nonumber\\
&\quad\times2\ev{\psi\bigl|\mathcal C(\eps)\,r^{2\eps-d}\bigr|\delta\phi},
\label{eq:89}
\end{align}
where $\mathcal C(\eps)\,r^{2\eps-d}$ is the Fourier transform of $(q^2)^{-\eps}$. In general,
\begin{align}
\int_q\frac{e^{i\vq\cdot\vr}}{(q^2)^a}&=\mathcal C(a)\,r^{2a-d},
\label{eq:90}
\end{align}
with
\begin{align}
\mathcal C(a)&=\frac{\Gamma(\frac d2-a)}{4^a\pi^{d/2}\Gamma(a)}.
\label{eq:91}
\end{align}
The coefficient which multiplies the matrix element in Eq.~(\ref{eq:89}) is $-\frac7{3\eps}+O(\eps^0)$, and $\mathcal C(\eps)$ of Eq.~(\ref{eq:91}) vanishes linearly with $\eps$, so that the operator $-\frac7{3\eps}\,\mathcal C(\eps)\,r^{2\eps-d}$ is $-\frac7{3\eps}\dd$ at the origin and $-\frac7{6\pi}\,r^{-3}$ away from it. Near the origin $\delta\phi$ of an $S$ state has the form of Eq.~(\ref{eq:A9}), and only its two terms are singular enough to contribute to the poles. For an arbitrary state
\begin{widetext}
\begin{align}
E_{M2}=\frac{m^2}M(\Za)^7\Bigl\{&-\frac7{3\pi}\Bigl\langle \delta\phi\Bigl|\frac1{r^3}\Bigr|\psi\Bigr\rangle-\frac73\Bigl(\frac1\eps+7\lnz-\frac{15}7\Bigr)\,2\ev{\psi|\dd|\delta\phi}\nonumber\\
&+\ev{\dd}\Bigl[\frac7{36\eps^2}+\Bigl(-\frac5{12}+\frac{49}{36}\lnz\Bigr)\frac1\eps-\frac{343}{36}\ln^2(\Za)^{-2}+\frac{203}{18}\lnz+\frac{10}9-\frac{7\pi^2}{54}\Bigr]\Bigr\},
\label{eq:92}
\end{align}
\end{widetext}
where, as in Eq.~(\ref{eq:79}), the expectation values with $\dd$ are in atomic units in $d$ dimensions and the product is expanded in $\eps$ up to $\eps^0$. The matrix element of $r^{-3}$ is taken at $d=3$. For $S$ states it diverges at the origin, where $\delta\phi=\delta\phi'-\frac12(\ln r+\gamma_E)\psi$ by Eq.~(\ref{eq:81}), and it is defined, as all singular matrix elements at $d=3$, by the integral over $r>\epsilon$ with the powers of $\ln\epsilon+\gamma_E$ subtracted,
\begin{align}
\Bigl\langle \delta\phi\Bigl|\frac1{r^3}\Bigr|\psi\Bigr\rangle&=\lim_{\epsilon\to0}\Bigl[\int_{r>\epsilon}d^3r\,\frac{\delta\phi\,\psi}{r^3}\nonumber\\
&\quad+4\pi\,\psi(0)\,\delta\phi'(0)\,(\ln\epsilon+\gamma_E)\nonumber\\
&\quad-\pi\,\psi(0)^2\,(\ln\epsilon+\gamma_E)^2\Bigr].
\label{eq:93}
\end{align}
With this definition all dependence on $n$ which is not contained in $2\ev{\psi|\dd|\delta\phi}$ and $\ev{\dd}$ is in this matrix element, and $\gamma_E$ does not appear in Eq.~(\ref{eq:92}). Equation~(\ref{eq:92}) is obtained in the same way as $E_{M1}$ below: the two singular terms of $\delta\phi$ are integrated in $d$ dimensions, and the remainder at $d=3$ with the cut-off rule, and the factor of Eq.~(\ref{eq:31}) with $\tau=7$ is included.

For $l\ge1$ the product $\psi\,\delta\phi$ vanishes at the origin, the terms with $\dd$ in Eq.~(\ref{eq:92}) are absent, and $E_{M2}$ is finite. The operator of Eq.~(\ref{eq:89}) then has the limit
\begin{equation}
-\frac7{3\eps}\,\mathcal C(\eps)\,r^{2\eps-d}\to-\frac7{6\pi}\,\frac1{r^3},
\label{eq:94}
\end{equation}
which gives the first term of Eq.~(\ref{eq:92}) with $\delta\phi$ of Eq.~(\ref{eq:38}) including the spin--orbit term of $H^{(4)}$. For $l\ge1$ the integrals converge at the origin, because $\delta\phi$ is finite there for $l=1$ and $\psi\sim r^l$.

The term $E_{M1}$ of Eq.~(\ref{eq:88}) is
\begin{align}
E_{M1}&=-\frac1{C_\eps M}\int_s\frac{d\omega}{2\pi i}\Bigl\{\frac{\omega^2}8\ev{\mathcal A_T^{aj}\mathcal A_T^{aj}}\nonumber\\
&\quad-\frac1{16}\ev{\{p^2,\mathcal A_T^{aj}\mathcal A_T^{aj}\}}\nonumber\\
&\quad+\frac1{2\,\omega^2}\ev{[D_0^j,[H_0-E,D_0^j]]}+\frac i8\ev{[D_0^j,Y^j]}\nonumber\\
&\quad-\frac12\ev{D_0^jD_0^j}\Bigr\},
\label{eq:95}
\end{align}
where $(H_0-E)\,\psi=0$ and the hermiticity of $D_0^j$ have been used to write $\ev{D_0^j(H_0-E)D_0^j}$ as a double commutator.
The potential $\mathcal A_T^{aj}$ of Eq.~(\ref{eq:83}) is expressed by one scalar function,
\begin{align}
\mathcal A(r)&=-4\pi\Za\int_k\frac{e^{i\vk\cdot\vr}}{\omega^2-k^2},\nonumber\\
\mathcal A_T^{aj}&=\Bigl(\delta^{aj}+\frac{\partial_a\partial_j}{\omega^2}\Bigr)\mathcal A,
\label{eq:96}
\end{align}
which depends also on $\omega$; at $d=3$ and for $\omega=iy$ it is $\Za\,e^{-|y|r}/r$. For $r\neq0$ the divergence $\partial_a\mathcal A_T^{aj}$ vanishes, and the local terms at the origin lead to scaleless integrals. Since $\sigma^{ab}\partial_a\partial_b=0$, the operators of Eq.~(\ref{eq:84}) are then
\begin{align}
D_0^j&=\mathcal A_T^{aj}\,p^a+\frac12\,\sigma^{aj}\,\partial_a\mathcal A,\nonumber\\
Y^j&=2\,\sigma^{ab}\mathcal A_T^{aj}\,p^b+i\,\sigma^{aj}\,\partial_a\mathcal A.
\label{eq:97}
\end{align}
The product of two spin operators is reduced with
\begin{align}
\sigma^{ai}\sigma^{bj}={}&\delta^{ab}\delta^{ij}-\delta^{aj}\delta^{ib}
+i\,\bigl(\delta^{ij}\sigma^{ab}+\delta^{ab}\sigma^{ij}\nonumber\\
&+\delta^{aj}\sigma^{bi}+\delta^{ib}\sigma^{ja}\bigr),
\label{eq:98}
\end{align}
which follows from Eq.~(\ref{eq:36}). The completely antisymmetric part of this product, which is absent at $d=3$, is omitted, because it does not contribute to $E_{M1}$, where it is contracted with tensors which have a Kronecker delta. With $H_0=p^2/2+V$ and $\nabla^2\mathcal A=-\omega^2\mathcal A$ for $r\neq0$,
\begin{widetext}
\begin{align}
E_{M1}={}&-\frac1{C_\eps M}\int_s\frac{d\omega}{2\pi i}\,
\Bigl\langle\frac{\omega^2}8\,\mathcal A_T^{aj}\mathcal A_T^{aj}-\frac1{16}\,\{p^2,\mathcal A_T^{aj}\mathcal A_T^{aj}\}
-\frac12\,p^a\,\mathcal A_T^{aj}\mathcal A_T^{bj}\,p^b-\frac{d-2}8\,\omega^2\mathcal A^2\nonumber\\
&+\frac1{\omega^2}\,\Bigl(\frac14\,\bigl[\mathcal A_T^{aj}\,p^a,\bigl[p^2,\mathcal A_T^{bj}\,p^b\bigr]\bigr]
+\frac12\,\mathcal A_T^{aj}\,\partial_a\bigl(\mathcal A_T^{bj}\,\partial_bV\bigr)
-\frac18\,(\partial_a\partial_b\mathcal A)^2+\frac{d-1}{16}\,\nabla^2(\partial_a\mathcal A)^2\Bigr)\nonumber\\
&+\sigma^{ab}\,\Bigl\{-\frac12\,(\partial_a\mathcal A)\,\mathcal A_T^{cb}\,p^c
+\frac14\,\bigl[\mathcal A_T^{cj}\,(\partial_c\mathcal A_T^{aj})\,p^b-\mathcal A_T^{aj}\,(\partial_b\mathcal A_T^{cj})\,p^c\bigr]
+\frac{d-3}4\,\mathcal A\,(\partial_a\mathcal A)\,p^b\nonumber\\
&+\frac1{\omega^2}\,\Bigl(-\frac12\,\bigl[\mathcal A_T^{cb}\,(\partial_a\partial_c\partial_k\mathcal A)\,p^k-(\partial_a\partial_k\mathcal A)\,(\partial_k\mathcal A_T^{cb})\,p^c\bigr]
+\frac{d-3}4\,(\partial_a\mathcal A)\,(\partial_b\partial_c\mathcal A)\,p^c-\frac14\,(\partial_a\partial_c\mathcal A)\,(\partial_c\mathcal A)\,p^b\Bigr)\Bigr\}\Bigr\rangle,
\label{eq:99}
\end{align}
\end{widetext}
where $\partial_a$ acts only on the function which follows it, and $\vp$ is the momentum operator, which acts on everything to its right. The terms which contain only $\mathcal A$, and not $\mathcal A_T^{aj}$, come from the products of the spin-dependent parts of $D_0^j$ and $Y^j$, reduced with Eq.~(\ref{eq:98}).

The integral over $\omega$ is performed along the imaginary axis, $\omega=iy$, where
\begin{equation}
\mathcal A(r)=\frac{4\pi\Za}{(2\pi)^{d/2}}\Bigl(\frac yr\Bigr)^{\frac d2-1}K_{\frac d2-1}(y\,r),
\label{eq:100}
\end{equation}
with the modified Bessel function $K_\nu$. All terms of Eq.~(\ref{eq:99}) are then integrals over $y$ of a power of $y$ times a product of two functions $K_\nu$, which are expressed by $\Gamma$ functions; those with $1/\omega^2$ are defined by the analytic continuation in $d$. The terms with $\vr\cdot\vp$ are combined into Hermitian operators, which are written with the angular momentum tensor
\begin{equation}
L^{ij}=r^i\,p^j-r^j\,p^i
\label{eq:101}
\end{equation}
of Appendix~\ref{sec:B}, $C_\eps$ is replaced by its definition, and the potential by $V=-\Za\,g\,r^{2-d}$, Eq.~(\ref{eq:28}). The result is
\begin{widetext}
\begin{align}
E_{M1}={}&-\frac{(\Za)^2}{8\,M}\,\frac{\pi^{\eps-1}\,\Gamma(1-\eps)\,\Gamma(\frac52-2\eps)}{\Gamma(1+\eps)\,\Gamma(\frac32-\eps)}\,
\Bigl\langle\frac83\,(1-\eps)^2\,(4-5\,\eps)\,\frac1{r^{5-4\eps}}
-\frac{4\,(1-2\,\eps)\,(4+\eps-4\,\eps^2)}{15\,\eps}\;\frac{L^{ij}L^{ij}}{r^{5-4\eps}}\nonumber\\
&+\frac{2\,(1-\eps)\,(32-67\,\eps-88\,\eps^2+128\,\eps^3)}{15\,\eps\,(3-4\,\eps)}\;p^a\,\frac1{r^{3-4\eps}}\,p^a
+\frac{64\,(1-\eps)^2\,(1-2\,\eps)^2\,(1+2\,\eps)}{15\,\eps\,(1+\eps)\,(3-4\,\eps)}\,\frac{\Za\,g}{r^{4-6\eps}}\nonumber\\
&+\frac{2\,(1-\eps)\,(1-8\,\eps)}{3\,(3-4\,\eps)}\;i\,p^a\,\sigma^{ab}\,\frac1{r^{3-4\eps}}\,p^b\Bigr\rangle.
\label{eq:102}
\end{align}
\end{widetext}
The poles at $\eps=0$ come from the terms with $1/\omega^2$, whose integrals over $\omega$ diverge logarithmically at small $\omega$ for $d=3$.

\emph{Evaluation.} The operators with $\vp$ in Eq.~(\ref{eq:102}) are expressed by powers of $r$ in three steps. For a state with the angular momentum $l$, Eq.~(\ref{eq:B4}),
\begin{equation}
L^{ij}L^{ij}\,\psi=2\,l\,(l+1-2\,\eps)\,\psi.
\label{eq:103}
\end{equation}
The factor $l\,(l+1-2\,\eps)$ is then eliminated with the hypervirial relation in $d$ dimensions,
\begin{align}
&l\,(l+1-2\,\eps)\Bigl\langle\frac1{r^{5-4\eps}}\Bigr\rangle
=\frac{4\,(1-2\,\eps)}{3-4\,\eps}\,\Bigl\langle\frac{E-\frac54V}{r^{3-4\eps}}\Bigr\rangle\nonumber\\
&\qquad+(2-3\,\eps)(1-\eps)\Bigl\langle\frac1{r^{5-4\eps}}\Bigr\rangle,
\label{eq:104}
\end{align}
which is Eq.~(\ref{eq:B8}) for $k=-2+4\,\eps$. Finally, with $(H_0-E)\,\psi=0$,
\begin{align}
\Bigl\langle p^a\,\frac1{r^{3-4\eps}}\,p^a\Bigr\rangle&=2\,\Bigl\langle\frac{E-V}{r^{3-4\eps}}\Bigr\rangle\nonumber\\
&\quad+(3-4\,\eps)(1-\eps)\Bigl\langle\frac1{r^{5-4\eps}}\Bigr\rangle.
\label{eq:105}
\end{align}
With these three relations Eq.~(\ref{eq:102}) becomes
\begin{widetext}
\begin{align}
E_{M1}={}&-\frac{(\Za)^2}{8\,M}\,\frac{\pi^{\eps-1}\,\Gamma(1-\eps)\,\Gamma(\frac52-2\eps)}{\Gamma(1+\eps)\,\Gamma(\frac32-\eps)}\,
\Bigl\langle\frac{4\,(21-85\,\eps+56\,\eps^2)}{15\,(3-4\,\eps)}\,\frac{E}{r^{3-4\eps}}\nonumber\\
&+\frac2{15}\,(1-\eps)\,(85-237\,\eps+180\,\eps^2-32\,\eps^3)\,\frac1{r^{5-4\eps}}
+\frac{4\,(8-21\,\eps-34\,\eps^2+139\,\eps^3-272\,\eps^4+160\,\eps^5)}{15\,\eps\,(1+\eps)\,(3-4\,\eps)}\,\frac{\Za\,g}{r^{4-6\eps}}\nonumber\\
&+\frac{2\,(1-\eps)\,(1-8\,\eps)}{3\,(3-4\,\eps)}\;i\,p^a\,\sigma^{ab}\,\frac1{r^{3-4\eps}}\,p^b\Bigr\rangle,
\label{eq:106}
\end{align}
\end{widetext}
which does not depend on $l$ explicitly. The pole in $\eps$ stands only at $\ev{\Za\,g\,r^{6\eps-4}}$, and the other coefficients are finite. Since $\ev{r^{-4}}_\eps=C_\eps\,(\Za\,g)^2(1-2\,\eps)^2\ev{r^{4\eps-4}}$, Eq.~(\ref{eq:73}), the former is expressed by $\ev{r^{-4}}_\eps$ and by the expectation value of
\begin{equation}
\frac1\eps\,\frac{r^{2\eps}-1}{r^{4-4\eps}}\to\frac{2\ln r}{r^4}.
\label{eq:107}
\end{equation}
For $l\ge2$ all matrix elements converge at $d=3$. For $S$ and $P$ states they are singular at the origin. The radial integral is then split at $r=\epsilon$. For $r<\epsilon$ the wave function is expanded in $d$ dimensions, in atomic units for $S$ states
\begin{equation}
\frac{\psi}{\psi(0)}=1-\frac{g\,r^{1+2\eps}}{1+2\eps}-\frac{E\,r^2}{3-2\eps}+\frac{g^2r^{2+4\eps}}{(1+2\eps)^2(3+2\eps)}+\dots,
\label{eq:108}
\end{equation}
and for $P$ states $\psi=x^c\,u(r)\,\chi_c$ with $u(r)/u(0)=1-g\,r^{1+2\eps}/(2+4\,\eps)+\dots$, which gives the poles and the contact terms. For $r>\epsilon$ the integral is taken at $d=3$ with the cut-off rule of Eq.~(\ref{eq:93}). For an arbitrary state
\begin{widetext}
\begin{align}
E_{M1}=\frac{m^2}M(\Za)^7\Bigl\{&-\frac2{15\pi}\Bigl(\frac1\eps+7\lnz-\frac{13}8\Bigr)\ev{r^{-4}}_\eps+\frac{32}{15}\Bigl(\frac1\eps+7\lnz-\frac{881}{192}\Bigr)E\ev{\dd}\nonumber\\
&+\Bigl[-\frac{17}{12}\Bigl(\frac1\eps+7\lnz\Bigr)+\frac{284}{45}\Bigr]\ev{\vp\,\dd\,\vp}-\Bigl[\frac1{12}\Bigl(\frac1\eps+7\lnz\Bigr)-\frac{29}{36}\Bigr]i\ev{\sigma^{ij}\,p^i\,\dd\,p^j}\nonumber\\
&+\ev{\dd}\Bigl[-\frac4{45\eps^2}+\Bigl(-\frac{67}{36}-\frac{28}{45}\lnz\Bigr)\frac1\eps+\frac{196}{45}\ln^2(\Za)^{-2}-\frac{371}{20}\lnz+\frac{1753}{90}+\frac{8\pi^2}{135}\Bigr]\nonumber\\
&-\frac7{20\pi}\,E\Bigl\langle \frac1{r^3}\Bigr\rangle-\frac{17}{8\pi}\Bigl\langle \frac1{r^5}\Bigr\rangle+\frac1{16\pi}\Bigl\langle \frac{\sigma^{ij}L^{ij}}{r^5}\Bigr\rangle-\frac4{15\pi}\Bigl\langle \frac{\ln r+\gamma_E}{r^4}\Bigr\rangle\Bigr\},
\label{eq:109}
\end{align}
\end{widetext}
with $\sigma^{ij}$ of Eq.~(\ref{eq:36}). The expectation values of the first three lines are in atomic units in $d$ dimensions and the products are expanded in $\eps$ up to $\eps^0$, as in Eq.~(\ref{eq:79}); those of the last line are the regularized matrix elements at $d=3$. The matrix element of $r^{-4}$ at $d=3$ has been expressed by $\ev{r^{-4}}_\eps$ and $\ev{\dd}$ with Eq.~(\ref{eq:141}). The logarithms accompanying the poles follow from the factor of Eq.~(\ref{eq:31}) with $\tau=7$.

The middle-energy part is the sum $E_M=E_{M1}+E_{M2}$ of Eqs.~(\ref{eq:109}) and (\ref{eq:92}). For an arbitrary state
\begin{widetext}
\begin{align}
E_M=\frac{m^2}M(\Za)^7\Bigl\{&-\frac73\Bigl(\frac1\eps+7\lnz-\frac{15}7\Bigr)\,2\ev{\psi|\dd|\delta\phi}+\frac{32}{15}\Bigl(\frac1\eps+7\lnz-\frac{881}{192}\Bigr)E\ev{\dd}\nonumber\\
&-\frac2{15\pi}\Bigl(\frac1\eps+7\lnz-\frac{13}8\Bigr)\ev{r^{-4}}_\eps+\Bigl[-\frac{17}{12}\Bigl(\frac1\eps+7\lnz\Bigr)+\frac{284}{45}\Bigr]\ev{\vp\,\dd\,\vp}\nonumber\\
&-\Bigl[\frac1{12}\Bigl(\frac1\eps+7\lnz\Bigr)-\frac{29}{36}\Bigr]i\ev{\sigma^{ij}\,p^i\,\dd\,p^j}\nonumber\\
&+\ev{\dd}\Bigl[\frac{19}{180\eps^2}+\Bigl(-\frac{41}{18}+\frac{133}{180}\lnz\Bigr)\frac1\eps-\frac{931}{180}\ln^2(\Za)^{-2}-\frac{1309}{180}\lnz+\frac{1853}{90}-\frac{19\pi^2}{270}\Bigr]\nonumber\\
&-\frac7{3\pi}\Bigl\langle \delta\phi\Bigl|\frac1{r^3}\Bigr|\psi\Bigr\rangle-\frac7{20\pi}\,E\Bigl\langle \frac1{r^3}\Bigr\rangle-\frac{17}{8\pi}\Bigl\langle \frac1{r^5}\Bigr\rangle+\frac1{16\pi}\Bigl\langle \frac{\sigma^{ij}L^{ij}}{r^5}\Bigr\rangle-\frac4{15\pi}\Bigl\langle \frac{\ln r+\gamma_E}{r^4}\Bigr\rangle\Bigr\},
\label{eq:110}
\end{align}
\end{widetext}
where, as in Eq.~(\ref{eq:79}), the expectation values of the first four lines are taken in $d$ dimensions and the products are expanded in $\eps$ up to $\eps^0$, while those of the last line are the regularized matrix elements at $d=3$.

\subsection{High-energy part}\label{sec:4D}

In the high-energy part $\omega,k\sim m$: the electron is relativistic, the Coulomb field acts perturbatively, and the atomic state enters only through its short-distance behavior. We use Eq.~(\ref{eq:26}), whose photon vertices do not carry the electron momentum, and expand the electron propagator $G$ in the Coulomb potential around the free one. For $p\sim\Za$ the Dirac--Coulomb state is expressed by the Schr\"odinger--Pauli state, through the inverse FW transformation, which to this order gives the upper component $(1-\frac{p^2}8)\psi_{\rm FW}$ and the lower component $\frac12\vsig\!\cdot\!\vp\,\psi_{\rm FW}$,
\begin{equation}
\psi_D(\vp)=\Bigl(1-\frac{p^2}8\Bigr)\psi_{\rm FW}(\vp)\begin{pmatrix}\chi\\\tfrac12\vsig\!\cdot\!\vp\,\chi\end{pmatrix}.
\label{eq:111}
\end{equation}

Each Coulomb exchange and each power of the external momentum cost a factor $\Za$, and $E_D-1$ costs $(\Za)^2$, so that for $S$ states three terms occur at $(\Za)^7$, which are all proportional to $\ev{\dd}$ in $d$ dimensions (a term with one exchange and one power of $\vp$ or $\vp'$ vanishes, since $\int_p\psi(\vp)\,p^i=0$ for $S$ states),
\begin{equation}
E_H=E_{H1}+E_{H2}+E_{H3}.
\label{eq:112}
\end{equation}
Here $E_{H1}$ comes from the forward four-photon exchange amplitude, with two Coulomb photons and two recoil photons, on an electron at rest; $E_{H2}$ is the amplitude of the two recoil photons without Coulomb exchange, expanded in the external momenta and the binding energy; and $E_{H3}$ is the leading-order two-photon exchange amplitude with the relativistically corrected wave function at the origin. In $E_{H1}$ the state is taken as $\psi_D\to\psi(0)\binom\chi0$ and in $E_{H2}$ as $\psi_{\rm FW}\to\psi$.

The term $E_{H1}$ is
\begin{align}
E_{H1}&=\frac iM\frac{(\Za)^4}{C_\eps^3}\ev{\dd}\int_s\frac{d\omega}{2\pi}\int_{k_1}\!\int_{q_1}\!\int_{q_2}\nonumber\\
&\quad\times\frac{(4\pi)^4\,W_{ij}\,X^{ij}}{(\omega^2-k_1^2)(\omega^2-k_2^2)\,q_1^2\,q_2^2},
\label{eq:113}
\end{align}
where one factor $C_\eps$ is removed for each of the two Coulomb exchanges and for the photon pair (Sec.~\ref{sec:4A}), $\vk_2=\vk_1+\vq_1+\vq_2$, $q_{1,2}$ are the momenta of the two Coulomb photons,
\begin{equation}
W_{ij}=\Bigl(\delta_{il}-\frac{k_{2i}k_{2l}}{\omega^2}\Bigr)\Bigl(\delta_{jl}-\frac{k_{1j}k_{1l}}{\omega^2}\Bigr)
\label{eq:114}
\end{equation}
is the product of the two projectors of the recoil photons in Eq.~(\ref{eq:26}), and $X^{ij}$ is the trace over the electron line at rest, $t=(1,\vec0)$, summed over the six orderings of the two Coulomb vertices and the two photon vertices on free propagators. With the free propagator
\begin{equation}
S(p)=\frac{\sla p+1}{p^2-1},
\label{eq:115}
\end{equation}
it is
\begin{align}
X^{ij}=\Tr\Bigl[\Bigl(&\gamma^iS(t{+}k_2)\gamma^jS(t{+}q_1{+}q_2)\gamma^0S(t{+}q_1)\gamma^0\nonumber\\
+&\gamma^iS(t{+}k_2)\gamma^0S(t{+}k_1{+}q_1)\gamma^jS(t{+}q_1)\gamma^0\nonumber\\
+&\gamma^0S(t{-}q_2)\gamma^iS(t{+}k_1{+}q_1)\gamma^jS(t{+}q_1)\gamma^0\nonumber\\
+&\gamma^iS(t{+}k_2)\gamma^0S(t{+}k_1{+}q_1)\gamma^0S(t{+}k_1)\gamma^j\nonumber\\
+&\gamma^0S(t{-}q_2)\gamma^iS(t{+}k_1{+}q_1)\gamma^0S(t{+}k_1)\gamma^j\nonumber\\
+&\gamma^0S(t{-}q_2)\gamma^0S(t{-}q_1{-}q_2)\gamma^iS(t{+}k_1)\gamma^j\Bigr)\nonumber\\
\times&\frac{\gamma^0+1}4\Bigr],
\label{eq:116}
\end{align}
where the traces are taken in $D=d+1$ dimensions, with $\{\gamma^\mu,\gamma^\nu\}=2g^{\mu\nu}$ and $\Tr\,1=4$.

\emph{Reduction to master integrals.} The photon propagators and the electron propagators which carry the energy $\omega$ are massive propagators in $d$ dimensions, with the squared masses $u_1=-\omega^2-i0$ and $u_2=-\omega^2-2\omega-i0$, respectively, and the electron propagators between the Coulomb vertices are massless. After renaming the momenta all six orderings are expressed by the denominators
\begin{align}
r_1&=(\vk-\vq_2)^2+\mu_1,\nonumber\\
r_2&=(\vk-\vq_1)^2+\mu_2,\nonumber\\
r_3&=k^2+\mu_3,\nonumber\\
r_4&=q_1^2,\nonumber\\
r_5&=q_2^2,\nonumber\\
r_6&=(\vq_1-\vq_2)^2,
\label{eq:117}
\end{align}
where $\mu_1$ and $\mu_3$ are $u_1$ or $u_2$, and $\mu_2=u_2$. After the traces, products of a photon and an electron propagator with the same momentum are separated by partial fractions, and all scalar products are expressed through the $r_i$, so that
\begin{align}
E_{H1}&=-\frac{(4\pi)^4(\Za)^4}{C_\eps^3\,M}\ev{\dd}\int_s\frac{d\omega}{2\pi i}\,h_1(\omega),\nonumber\\
h_1&=\sum_{\rm ord.}\sum_{n_i}c_{n_1\dots n_6}\,g_i(n_1,\dots,n_6),\nonumber\\
g_i(n_1,\dots,n_6)&=\int_k\!\int_{q_1}\!\int_{q_2}\frac1{r_1^{n_1}r_2^{n_2}r_3^{n_3}r_4^{n_4}r_5^{n_5}r_6^{n_6}},
\label{eq:118}
\end{align}
in three families: $\mu_1=\mu_3=u_2$ for $g_1$; $\mu_1=u_2$, $\mu_3=u_1$ for $g_2$; and $\mu_1=\mu_3=u_1$ for $g_3$. Integrals without an electron propagator carrying the energy $\omega$ are pure powers of $\omega$ and vanish under $\int_sd\omega$. The remaining integrals are reduced with integration-by-parts identities (Kira~\cite{kira}), exactly in $d$ and $\omega$, to ten master integrals, which are listed in Eqs.~(\ref{eq:120}) and (\ref{eq:121}). Nine of them are products of one-loop integrals and of the sunrise integral, with at most one hypergeometric function ${}_2F_1$, and in the last one, $g_3(1,1,1,1,0,1)$, the $\vq_1$ and $\vq_2$ loops factorize into the square of the same one-loop bubble, which leads to a one-dimensional integral of ${}_2F_1^2$. The function $h_1$ is a linear combination of these ten master integrals, with coefficients rational in $d$ and $\omega$, with poles up to $(d-3)^{-2}$.
With $\mathcal N=(4\pi)^{-3d/2}$ and
\begin{align}
c_S&=\frac{\Gamma(1-\frac d2)\Gamma(\frac d2-1)\Gamma(2-\frac d2)^2\Gamma(3-d)}{\Gamma(4-d)\Gamma(\frac d2)},\nonumber\\
c_V&=\frac{\Gamma(2-\frac d2)\Gamma(\frac d2-1)^2\Gamma(3-d)^2\Gamma(4-\frac{3d}2)}{\Gamma(6-2d)\Gamma(\frac d2)},
\label{eq:119}
\end{align}
the master integrals are
\begin{widetext}
\begin{align}
g_2(1,1,1,1,0,0)&=\mathcal N\,c_S\,u_2^{\frac d2-1}\,u_1^{d-3}\,\Fhyp{3-d}{2-\frac d2}{4-d}{1-\tfrac{u_2}{u_1}},\nonumber\\
g_3(1,1,1,1,0,0)&=\mathcal N\,c_S\,u_1^{\frac d2-1}\,u_2^{d-3}\,\Fhyp{3-d}{2-\frac d2}{4-d}{1-\tfrac{u_1}{u_2}},\nonumber\\
g_2(1,0,1,1,0,1)&=\mathcal N\,c_V\,u_1^{\frac{3d}2-4}\,\Fhyp{4-\frac{3d}2}{3-d}{6-2d}{1-\tfrac{u_2}{u_1}},\nonumber\\
g_2(2,0,1,1,0,1)&=\mathcal N\,c_V\,\frac{8-3d}4\,u_1^{\frac{3d}2-5}\,\Fhyp{5-\frac{3d}2}{4-d}{7-2d}{1-\tfrac{u_2}{u_1}},
\label{eq:120}
\end{align}
\end{widetext}
and
\begin{align}
g_1(1,1,1,0,0,0)&=\mathcal N\,\Gamma^3\bigl(1-\tfrac d2\bigr)\,u_2^{\frac{3d}2-3},\nonumber\\
g_2(1,1,1,0,0,0)&=\mathcal N\,\Gamma^3\bigl(1-\tfrac d2\bigr)\,u_2^{d-2}\,u_1^{\frac d2-1},\nonumber\\
g_3(1,1,1,0,0,0)&=\mathcal N\,\Gamma^3\bigl(1-\tfrac d2\bigr)\,u_1^{d-2}\,u_2^{\frac d2-1},\nonumber\\
g_2(1,1,0,1,1,0)&=\mathcal N\,c_V\,u_2^{\frac{3d}2-4},\nonumber\\
g_3(1,0,1,1,0,1)&=\mathcal N\,c_V\,u_1^{\frac{3d}2-4},\nonumber\\
g_3(1,1,1,1,0,1)&=u_1^{\frac{3d}2-5}\,\Phi\Bigl(\frac{u_2}{u_1}\Bigr),
\label{eq:121}
\end{align}
where in the last master integral
\begin{align}
b\Bigl(\frac{k^2}\mu\Bigr)&=\mu^{2-\frac d2}\int\!\frac{d^dq}{(2\pi)^d}\,\frac1{q^2\,[(k-q)^2+\mu]},\nonumber\\
b(x)&=\frac{\Gamma(2-\frac d2)}{(\frac d2-1)(4\pi)^{d/2}}\,\Fhyp1{2-\frac d2}{\frac d2}{-x},\nonumber\\
\Phi(y)&=\int\frac{d^dx}{(2\pi)^d}\,\frac{b(x^2)^2}{x^2+y}.
\label{eq:122}
\end{align}

\emph{Integration over the photon energy.} The correction is written as
\begin{equation}
E_{H1}=\frac{(\Za)^4}M\ev{\dd}\,\frac{128\pi^3J}{C_\eps^3},
\label{eq:123}
\end{equation}
where
\begin{align}
J&=-2\pi\int_s\frac{d\omega}{2\pi i}\,h_1(\omega)\nonumber\\
&=-i\int_0^\infty d\omega\,\bigl[h_1(\omega-i0)-h_1(\omega+i0)\bigr].
\label{eq:124}
\end{align}
In the second line the contour is wrapped around the branch cut, which $h_1(\omega)$ has along positive $\omega$ after the integrations over $\vk$, $\vq_1$, and $\vq_2$. On the cut $u_1$ and $u_2$ are both negative and have the same phase, so that their ratio $u_2/u_1=1+z$ with $z=2/\omega$ is real and positive. Each master integral is a power of $u_1$ times a function of $u_2/u_1$, and only this power of $u_1$ has a discontinuity. After a linear transformation of the hypergeometric functions, each coefficient is a sum of terms $z^j(1+z)^{-q}$ with $q\le2$, and the integrals over $z$ are Beta integrals and Mellin transforms of hypergeometric functions. All master integrals but $g_3(1,1,1,1,0,1)$ give $\Gamma$ functions and generalized hypergeometric functions at unit argument, which multiply poles up to $\eps^{-2}$ and are expanded to $O(\eps^2)$ with Thomae's relation~\cite{bailey}. For the integral $g_3(1,1,1,1,0,1)$, the integration-by-parts identities give the first-order differential equation
\begin{align}
&2\,y\,(1-y)\,\Phi'(y)=\bigl[2-d+(10-3d)\,y\bigr]\,\Phi(y)+R(y),\nonumber\\
&R(y)=4\,(d-3)\,\Phi(1)-2\,(d-2)\,\mathcal N\,c_S\nonumber\\
&\qquad\times\Bigl[\Fhyp{3-d}{2-\frac d2}{4-d}{1-y}-1\Bigr].
\label{eq:125}
\end{align}
Multiplied by $z^{j+1+6\eps}(1+z)^{-2}$ at $y=1+z$ and integrated by parts, it gives a two-term recurrence for the Mellin moments,
\begin{align}
N_j&=\int_0^\infty dz\,z^{j+1+6\eps}\,(1+z)^{-2}\,\Phi(1+z),\nonumber\\
&(2j+4+4\eps)\,N_j+(2j+1+6\eps)\,N_{j+1}\nonumber\\
&\quad=\int_0^\infty dz\,z^{j+1+6\eps}\,(1+z)^{-2}\,R(1+z),
\label{eq:126}
\end{align}
where the right-hand side is a Beta integral and a Mellin transform of ${}_2F_1$. Since this master integral multiplies a coefficient finite at $d=3$, only $N_{-1}$ at $d=3$ is needed,
\begin{widetext}
\begin{align}
\Phi(1)&=\frac{3d-8}{4(d-3)}\,\mathcal Nc_V+\frac{(d-2)^2}{4(d-3)^2}\,\mathcal N\,\Gamma\bigl(1-\tfrac d2\bigr)^3\ \xrightarrow{d\to3}\ \frac1{768\pi},\nonumber\\
N_{-1}\big|_{d=3}&=\frac1{1152\pi}-\frac{1-\ln2-\ln^22}{96\pi^3}.
\label{eq:127}
\end{align}
\end{widetext}
The sum over all ten master integrals gives $J$, and since $E_{H1}$ depends on the atomic momentum only through $\ev{\dd}$, $\tau=4$ in Eqs.~(\ref{eq:31}) and (\ref{eq:32}). For an arbitrary state
\begin{widetext}
\begin{align}
E_{H1}&=\frac{m^2}M(\Za)^7\,\ev{\dd}\Bigl[-\frac{13}{180}\Bigl(\frac1{\eps^2}+\frac4\eps\lnz+8\ln^2(\Za)^{-2}-8\lnz\Bigr)\nonumber\\
&\quad+\Bigl(\frac{47}{225}-\frac8{15}\ln2\Bigr)\Bigl(\frac1\eps+4\lnz\Bigr)-\frac{352831}{9000}+\frac{4168}{75}\ln2+\frac{16}5\ln^22-\frac{91\pi^2}{540}-3\zeta(3)\Bigr],
\label{eq:128}
\end{align}
\end{widetext}
which contributes only for $S$ states.

The terms $E_{H2}$ and $E_{H3}$ come from the one-loop diagram without Coulomb exchange, in which the binding enters only through the external momenta and the energy. Its electron line is the scattering amplitude of a free electron with the spinors of the equation above,
\begin{equation}
u(\vp)=\Bigl(1-\frac{p^2}8\Bigr)\binom{\chi}{\frac12\vsig\cdot\vp\,\chi},
\label{eq:129}
\end{equation}
and the energy $E_D=1+E$, where $E$ is the Schr\"odinger energy (the relativistic shift $\ev{H^{(4)}}$ of the energy contributes only at $(\Za)^9$). The term $E_{H2}$ is the part of this amplitude of order $p^2,p'^2,\vp\!\cdot\!\vp',E$, for any state,
\begin{widetext}
\begin{align}
E_{H2}={}&-\frac{(4\pi\Za)^2}{C_\eps\,M}\!\int_{p,p'}\!\psi^*(\vp')\,\psi(\vp)\int_s\frac{d\omega}{2\pi i}\,h_2(\omega),\nonumber\\
h_2={}&\int_k
G_T^{il}(\omega,\vk-\vp')\,G_T^{jl}(\omega,\vk-\vp)\;
u^\dagger(\vp')\,\alpha^i\,\frac{1+E+\omega+\vec\alpha\cdot\vk+\beta}{(1+E+\omega)^2-1-k^2}\,\alpha^j\,u(\vp)\,\Big|_{O(p^2,p'^2,pp',E)},
\label{eq:130}
\end{align}
\end{widetext}
where $G_T^{ij}(\omega,\vk)$ is the photon propagator of Eq.~(\ref{eq:4}), $\vk$ is the momentum of the electron between the photon vertices, the last fraction is the free propagator of the electron, and one factor $C_\eps$ is removed for the photon pair.

\emph{Expansion of the amplitude.} The function $h_2$ is expanded to second order in $\vp,\vp',E$, averaged over the directions of $\vk$ in $d$ dimensions, $k^ak^b\to k^2\delta^{ab}/d$, $k^ak^bk^ck^e\to k^4(\delta^{ab}\delta^{ce}+\delta^{ac}\delta^{be}+\delta^{ae}\delta^{bc})/[d(d+2)]$, and the Pauli matrices are reduced with $\{\sigma^a,\sigma^b\}=2\delta^{ab}$ in $d$ dimensions. The completely antisymmetric products of three and more Pauli matrices do not contribute, because after the average over the directions of $\vk$ they are contracted with tensors built of $\delta^{ab}$ and of only two vectors, $\vp$ and $\vp'$; the reduction therefore agrees with Eq.~(\ref{eq:98}). Partial fractions in $\omega$ reduce all $k$ integrals to tadpoles, and the only $\omega$ integral is
\begin{align}
&\int_s\frac{d\omega}{2\pi i}\,\omega^l(-\omega^2-2\omega-i0)^\nu\nonumber\\
&\quad=\frac{2^{2\nu+l+1}\Gamma(l+\nu+1)\Gamma(-l-2\nu-1)}{\Gamma(1+\nu)\Gamma(-\nu)^2}.
\label{eq:131}
\end{align}
In the scattering amplitude the energy is that of the external electron on its mass shell. We take the average of the incoming and the outgoing line, $E=\frac{p^2+p'^2}4$; any other choice, e.g.\ $E=\frac{p^2}2$, differs by terms proportional to $p^2-p'^2$, which do not contribute below. The terms linear in $\vp$ and $\vp'$ vanish, and the amplitude is
\begin{align}
&-\frac{(4\pi)^2}{C_\eps}\!\int_s\frac{d\omega}{2\pi i}\,h_2(\omega)=c_{H1}+c_{H2}\,(p^2+p'^2)\nonumber\\
&\qquad+c_{H3}\,\vp\!\cdot\!\vp'+c_{H4}\,\chi^\dagger\,i\,\sigma^{ab}\chi\,p'^ap^b+O(p^3),
\label{eq:132}
\end{align}
with $\chi^\dagger\chi=1$ in the scalar terms and $\sigma^{ab}$ of Eq.~(\ref{eq:36}). The coefficients are exact in $d$,
\begin{align}
c_{H1}&=\frac{d(d^2-7d+14)}{2\eps(d-2)(d-4)(d-6)}\nonumber\\
&=\frac1\eps-\frac13+\frac{50}9\eps-\frac{100}{27}\eps^2+\dots,\nonumber\\
c_{H2}&=\frac{d^4-7d^3-18d^2+192d-416}{8(d-2)(d-3)(d-4)(d-6)(d-8)}\nonumber\\
&=-\frac{11}{24\eps}+\frac{167}{360}-\frac{7171}{2700}\eps+\dots,\nonumber\\
c_{H3}&=\frac{d^4-15d^3+86d^2-128d+64}{4(d-2)(d-3)(d-4)(d-6)(d-8)}\nonumber\\
&=\frac{13}{12\eps}-\frac{481}{180}+\frac{9533}{1350}\eps+\dots,\nonumber\\
c_{H4}&=\frac{d^3-15d^2+54d-48}{4(d-2)(d-3)(d-4)(d-6)}\nonumber\\
&=-\frac1{4\eps}-\frac7{12}+\frac7{18}\eps+\dots,
\label{eq:133}
\end{align}
where $c_{H1}$, the zeroth order, is the coefficient of the $(\Za)^5$ hard term, Eq.~(\ref{eq:138}). The external momenta act on the wave function at the origin, and the terms of second order give
\begin{align}
E_{H2}&=\frac{(\Za)^2}M\,\Bigl\{c_{H2}\,\ev{\{p^2,\dd\}}+c_{H3}\,\ev{\vp\,\dd\,\vp}\nonumber\\
&\quad+c_{H4}\,i\,\ev{\sigma^{ab}\,p^a\,\dd\,p^b}\Bigr\}.
\label{eq:134}
\end{align}
For an arbitrary state
\begin{equation}
\ev{\{p^2,\dd\}}=4\,E\,\ev{\dd},
\label{eq:135}
\end{equation}
because $p^2\psi=2(E-V)\psi$, and $(V\psi)(0)=\psi(0)\int_qV(q)$ is a scaleless integral; for $l>0$ both sides vanish.

With $\tau=6$ in Eq.~(\ref{eq:31}), for an arbitrary state
\begin{widetext}
\begin{align}
E_{H2}=\frac{m^2}M(\Za)^7\Bigl\{&-\frac{11}6\Bigl(\frac1\eps+6\lnz-\frac{167}{165}\Bigr)E\ev{\dd}+\Bigl[\frac{13}{12}\Bigl(\frac1\eps+6\lnz\Bigr)-\frac{481}{180}\Bigr]\ev{\vp\,\dd\,\vp}\nonumber\\
&-\Bigl[\frac14\Bigl(\frac1\eps+6\lnz\Bigr)+\frac7{12}\Bigr]i\ev{\sigma^{ij}\,p^i\,\dd\,p^j}\Bigr\},
\label{eq:136}
\end{align}
\end{widetext}
where, as in Eq.~(\ref{eq:79}), the expectation values and $E$ are in atomic units in $d$ dimensions, the products are expanded in $\eps$ up to $\eps^0$, and $\sigma^{ij}$ is that of Eq.~(\ref{eq:36}).

The term $E_{H3}$ is the zeroth order of the same amplitude, $\vp=\vp'=0$, $E=0$, multiplied by the correction $\psi(0)^2\to2\psi(0)\delta\psi(0)$ of $\psi_{\rm FW}$ at the origin, Eq.~(\ref{eq:38}). At zeroth order the electron line is a free electron at rest, the two photons carry the same momentum $\vk$, and the loop does not depend on the atomic momenta. The integrals over the state then factor out, $\int_{p'}\int_p\psi_D^\dagger(\vp')\psi_D(\vp)\to[\int_p\psi_{\rm FW}(\vp)]^2=\psi_{\rm FW}(0)^2$, and the loop is that of the $(\Za)^5$ high-energy term. With $\psi_{\rm FW}(0)^2=\psi(0)^2+2\psi(0)\delta\psi(0)+\dots$, the first term gives the $(\Za)^5$ contribution and the second, which is smaller by $(\Za)^2$ because $\delta\psi=G'\,H^{(4)}\,\psi$, gives $E_{H3}$. The other corrections of relative order $(\Za)^2$ to this diagram depend on the momenta: the terms of order $p^2,p'^2,\vp\!\cdot\!\vp',E$ of the loop, the lower component $\frac12\vsig\!\cdot\!\vp\,\chi$, and the normalization factor $1-\frac{p^2}8$ of the upper component. They are all contained in $E_{H2}$, the last one as the factor $1-\frac{p^2+p'^2}8$. For this reason $E_{H3}$ contains the FW correction $\delta\psi$ and not $\delta\phi=\delta\psi-\frac{p^2}8\psi$:
\begin{equation}
E_{H3}=\frac{(\Za)^2}M\,2\psi(0)\,\delta\psi(0)\,c_{H1},
\label{eq:137}
\end{equation}
where the coefficient of the $(\Za)^5$ hard term is
\begin{align}
c_{H1}&=-\frac{(4\pi)^2}{C_\eps}\int_s\frac{d\omega}{2\pi i}\int_k\frac1{(\omega^2-k^2)^2}\nonumber\\
&\quad\times\frac{d\,\omega-2k^2/\omega+k^4/\omega^3}{\omega^2+2\omega-k^2}.
\label{eq:138}
\end{align}
With Eq.~(\ref{eq:A15}) and $\tau=6$ in Eq.~(\ref{eq:31}), for an arbitrary state
\begin{align}
E_{H3}&=\frac{m^2}M(\Za)^7\Bigl\{\Bigl(\frac1\eps+6\lnz-\frac13\Bigr)\nonumber\\
&\quad\times\Bigl(2\ev{\psi|\dd|\delta\phi}+\frac E2\ev{\dd}\Bigr)\nonumber\\
&\quad+\ev{\dd}\Bigl(\frac92\ln^2(\Za)^{-2}-\frac72\lnz+\frac{25}{18}\Bigr)\Bigr\},
\label{eq:139}
\end{align}
with the same conventions. The last term comes from the terms of order $\eps$ of $c_{H1}$ and of the factor of Eq.~(\ref{eq:31}) multiplying the pole of $2\ev{\psi|\dd|\delta\phi}$, Eq.~(\ref{eq:A14}).

The sum of Eqs.~(\ref{eq:128}), (\ref{eq:136}) and (\ref{eq:139}) gives the high-energy part for an arbitrary state,
\begin{widetext}
\begin{align}
E_H=\frac{m^2}M(\Za)^7\Bigl\{&\Bigl(\frac1\eps+6\lnz-\frac13\Bigr)\,2\ev{\psi|\dd|\delta\phi}-\frac43\Bigl(\frac1\eps+6\lnz-\frac{19}{15}\Bigr)E\ev{\dd}\nonumber\\
&+\Bigl[\frac{13}{12}\Bigl(\frac1\eps+6\lnz\Bigr)-\frac{481}{180}\Bigr]\ev{\vp\,\dd\,\vp}-\Bigl[\frac14\Bigl(\frac1\eps+6\lnz\Bigr)+\frac7{12}\Bigr]i\ev{\sigma^{ij}\,p^i\,\dd\,p^j}\nonumber\\
&+\ev{\dd}\Bigl[-\frac{13}{180\eps^2}+\Bigl(\frac{47}{225}-\frac8{15}\ln2-\frac{13}{45}\lnz\Bigr)\frac1\eps+\frac{353}{90}\ln^2(\Za)^{-2}\nonumber\\
&-\Bigl(\frac{313}{150}+\frac{32}{15}\ln2\Bigr)\lnz-\frac{340331}{9000}+\frac{4168}{75}\ln2+\frac{16}5\ln^22-\frac{91\pi^2}{540}-3\zeta(3)\Bigr]\Bigr\}.
\label{eq:140}
\end{align}
\end{widetext}

\subsection{Sum of the regions}\label{sec:4E}

The low-, middle- and high-energy parts, Eqs.~(\ref{eq:79}), (\ref{eq:109}), (\ref{eq:92}) and (\ref{eq:140}), are written in terms of the same operators, and the poles cancel separately in the coefficient of each of them. For $S$ states the coefficients of $\frac1\eps\,2\ev{\psi|\dd|\delta\phi}$, $\frac1\eps E\ev{\dd}$, $\frac1\eps\,\frac1{4\pi}\ev{r^{-4}}_\eps$ and $\frac1{\eps^2}\ev{\dd}$ vanish in the sum of the regions, and the remaining poles of $\ev{\dd}$ cancel against the poles of $2\ev{\psi|\dd|\delta\phi}$ and $\frac1{4\pi}\ev{r^{-4}}_\eps$, Eqs.~(\ref{eq:A14}) and (\ref{eq:74}). For $P$ states the coefficients of $\frac1\eps\ev{\vp\,\dd\,\vp}$, $\frac{-i}\eps\ev{\sigma^{ij}\,p^i\,\dd\,p^j}$ and $\frac1\eps\ev{r^{-4}}_\eps$ vanish as well, and for $l\ge2$ only the last cancellation occurs. Since the coefficients of all poles vanish, the terms of order $\eps$ of the $d$-dimensional matrix elements, of $2\ev{\psi|\dd|\delta\phi}$ and $\ev{r^{-4}}_\eps$, drop out.

The finite remainders of the $d$-dimensional matrix elements are then replaced by matrix elements at $d=3$, regularized as in Eq.~(\ref{eq:93}): the integral is taken over $r>\epsilon$, and powers of $1/\epsilon$ and of $\ln\epsilon+\gamma_E$ are dropped. For $S$ states this gives
\begin{align}
2\ev{\psi|\dd|\delta\phi}&=\frac{\ev{\dd}}{4\eps}+2\ev{\psi|\delta^3(r)|\delta\phi'}+O(\eps),\nonumber\\
\frac1{4\pi}\ev{r^{-4}}_\eps&=-\frac{\ev{\dd}}{2\eps}+\frac1{4\pi}\ev{r^{-4}}+2\ev{\dd}+O(\eps),
\label{eq:141}
\end{align}
where $2\ev{\psi|\delta^3(r)|\delta\phi'}=2\psi(0)\delta\phi'(0)$ is finite, Eq.~(\ref{eq:A14}), and for $l\ge1$, $\ev{r^{-4}}_\eps=\ev{r^{-4}}+O(\eps)$. The constant $2\ev{\dd}$ was obtained from the singular terms of $\psi^2/r^4$ at the origin, in the same way as the contact terms of $E_{M1}$. The total $(\Za)^7$ recoil correction for an arbitrary state is then
\begin{widetext}
\begin{align}
E^{(7)}_{\rm rec}=\frac{m^2}M(\Za)^7\Bigl\{&-\frac{11}{60}\ev{\delta^3(r)}\ln^2(\Za)^{-2}+\lnz\Bigl[\Bigl(\frac{1673}{900}+\frac{32}{15}\ln2\Bigr)\ev{\delta^3(r)}+\frac8{15}E\ev{\delta^3(r)}\nonumber\\
&+\frac13\,2\ev{\psi|\delta^3(r)|\delta\phi'}-\frac34\ev{\vp\,\delta^3(r)\,\vp}+\frac{7}{12}\,i\ev{\sigma^{ij}\,p^i\,\delta^3(r)\,p^j}+\frac2{15\pi}\ev{r^{-4}}\Bigr]\nonumber\\
&+\Bigl(-\frac{313349}{27000}+\frac{11432}{225}\ln2-\frac2{15}\ln^22-\frac{41\pi^2}{180}-3\zeta(3)\Bigr)\ev{\delta^3(r)}+\Bigl(-\frac{461}{50}+\frac85\ln2\Bigr)E\ev{\delta^3(r)}\nonumber\\
&+\Bigl(\frac{62}9-\frac83\ln2\Bigr)2\ev{\psi|\delta^3(r)|\delta\phi'}+\Bigl(\frac{151}{36}-\frac23\ln2\Bigr)\ev{\vp\,\delta^3(r)\,\vp}+\Bigl(\frac79-\frac23\ln2\Bigr)i\ev{\sigma^{ij}\,p^i\,\delta^3(r)\,p^j}\nonumber\\
&+\frac2{15\pi}\Bigl(\frac{203}{120}-2\ln2\Bigr)\Bigl\langle \frac1{r^4}\Bigr\rangle-\frac7{3\pi}\Bigl\langle \delta\phi\Bigl|\frac1{r^3}\Bigr|\psi\Bigr\rangle-\frac7{20\pi}\,E\Bigl\langle \frac1{r^3}\Bigr\rangle-\frac{17}{8\pi}\Bigl\langle \frac1{r^5}\Bigr\rangle\nonumber\\
&+\frac1{16\pi}\Bigl\langle \frac{\sigma^{ij}L^{ij}}{r^5}\Bigr\rangle-\frac4{15\pi}\Bigl\langle \frac{\ln r+\gamma_E}{r^4}\Bigr\rangle+\frac{\mathcal L_{\rm rec}}{\pi n^3}\Bigr\},
\label{eq:142}
\end{align}
\end{widetext}
where all matrix elements are taken at $d=3$ in atomic units, with the regularization described above, $E=-\frac1{2n^2}$, and $\mathcal L_{\rm rec}$ is the Bethe logarithm of Table~\ref{tab:2}. The contact terms contribute only for the states for which they do not vanish: $\ev{\delta^3(r)}$, $E\ev{\delta^3(r)}$ and $\ev{\psi|\delta^3(r)|\delta\phi'}$ for $S$ states, and $\ev{\vp\,\delta^3(r)\,\vp}$ and $\ev{\sigma^{ij}\,p^i\,\delta^3(r)\,p^j}$ for $P$ states. At $d=3$, $\frac12\sigma^{ij}L^{ij}=\vsig\cdot\vec L$, and with $s_L$ of Eq.~(\ref{eq:69})
\begin{equation}
-i\ev{\sigma^{ij}\,p^i\,\delta^3(r)\,p^j}=s_L\,\ev{\vp\,\delta^3(r)\,\vp}.
\label{eq:143}
\end{equation}
The coefficient of $\ev{r^{-4}}$ is the same for all states. Equation~(\ref{eq:142}) is the main result of this section: the $(\Za)^7$ recoil correction is a sum of expectation values of nonrelativistic operators and of the Bethe logarithm.

We write the result for the hydrogenic state $nl_j$ in the form of Eq.~(\ref{eq:11}),
where $D_{70}$ is the sum of the Bethe logarithm $\mathcal L_{\rm rec}$ and of a part which is given in closed form. The coefficients follow from Eq.~(\ref{eq:142}) with the matrix elements of all its operators, which are elementary integrals of hydrogenic functions and are given for an arbitrary state in Appendix~\ref{sec:B}. For $l=0$, $D_{72}$ and $D_{71}$ are those of Eq.~(\ref{eq:12}), and
\begin{widetext}
\begin{align}
D_{70}&=\mathcal L_{\rm rec}-\frac{19}{15}\,x_n^2+\Bigl(\frac{2579}{150}+\frac8{15}\ln2+\frac{124}{15n}-\frac{721}{90n^2}\Bigr)x_n+\frac{17}5H_n^{(2)}-\frac{242981}{6750}+\frac{61\pi^2}{180}-3\zeta(3)\nonumber\\
&\quad-\frac2{15}\ln^22+\frac{10732}{225}\ln2+\frac1n\Bigl(\frac{491}{300}-\frac{64}{15}\ln2\Bigr)-\frac1{n^2}\Bigl(\frac{23329}{1800}-\frac{218}{45}\ln2\Bigr)+\frac{251}{60n^3},
\label{eq:144}
\end{align}
where
\begin{align}
H_n&=\sum_{k=1}^n\frac1k,\nonumber\\
H_n^{(2)}&=\sum_{k=1}^n\frac1{k^2},\nonumber\\
x_n&=H_n-\ln n+\ln2.
\label{eq:145}
\end{align}
For $l=1$, with $s_L$ of Eq.~(\ref{eq:69}),
\begin{align}
D_{72}&=0,\nonumber\\
D_{71}&=\frac4{225}-\frac{193+175s_L}{900}\Bigl(1-\frac1{n^2}\Bigr),\label{eq:146}\\
D_{70}&=\mathcal L_{\rm rec}+\frac8{225}\,(H_{n+1}-\ln n)+\frac{1199}{810}+\frac{509s_L}{6480}+\frac1n\Bigl(-\frac{1769}{900}+\frac{13s_L}{72}\Bigr)+\frac{17-s_L}{36n^3}\nonumber\\
&\quad+\Bigl(1-\frac1{n^2}\Bigr)\Bigl[\Bigl(\frac{457}{450}-\frac {s_L}{18}\Bigr)(H_{n+1}-\ln n)+\frac{13+3s_L}{18}\ln2-\frac{9581}{5400}-\frac {s_L}{40}\Bigr].
\label{eq:147}
\end{align}
For $l\ge2$ there are no contact terms, the high-energy region and the double logarithm are absent, and with $s_L$ of Eq.~(\ref{eq:69}),
\begin{align}
D_{71}&=\frac{8\,[3-l(l+1)/n^2]}{15\,l(l+1)(2l-1)(2l+1)(2l+3)},\label{eq:148}\\
D_{70}&=\mathcal L_{\rm rec}+D_{71}\Bigl[2H_{n+l}-2H_{2l-2}-2H_{2l+1}-2\ln n\nonumber\\
&\qquad-\frac{20968l^5+74348l^4+52406l^3-53333l^2-31209l+32445}{240\,l(l-1)(l+1)(l+2)(2l+3)}+\frac{75\,s_L\,(2l^2+2l-3)}{16\,l(l-1)(l+1)(l+2)}\Bigr]\nonumber\\
&\quad+\frac{6640l^6+19920l^5+7924l^4-17352l^3-9698l^2+2298l+1743}{30\,l^2(l-1)(l+1)^2(l+2)(2l-1)(2l+1)^3(2l+3)}-\frac{172l^2+172l-97}{5\,l(l+1)(2l-1)(2l+1)^2(2l+3)\,n}\nonumber\\
&\quad+s_L\,\frac{15l^4+30l^3-25l^2-40l-7}{3\,l^3(l-1)(l+1)^3(l+2)(2l+1)^3}+\frac{7s_L}{2\,l^2(l+1)^2(2l+1)^2\,n}.
\label{eq:149}
\end{align}
\end{widetext}

\subsection{Results for the lowest states and comparison with all-order calculations}\label{sec:4F}

The sums $\mathcal L_{\rm rec}$ of the Bethe logarithms for the states with $n\le6$ are given in Table~\ref{tab:2}, together with $D_{70}$.
\begin{table}[t]
\caption{The coefficient $D_{70}$ of $E^{(7)}_{\rm rec}$, Eq.~(\ref{eq:11}), for the states with $n\le6$; $D_{71}$ is given by Eqs.~(\ref{eq:12}), (\ref{eq:146}) and (\ref{eq:148}), and $\mathcal L_{\rm rec}$ is the Bethe logarithm of Eq.~(\ref{eq:80}), which for all states enters $E_L$ in the combination $\mathcal L_{\rm rec}/(\pi n^3)$. The last column is the fit of Yerokhin and Shabaev~\cite{ys16} to $D_{70}$. The numerical uncertainty of $\mathcal L_{\rm rec}$ is below one unit of its last digit.}\label{tab:2}
\begin{ruledtabular}
\footnotesize\setlength{\tabcolsep}{0pt}
\begin{tabular}{lD{.}{.}{2.9}D{.}{.}{3.9}D{.}{.}{2.9}D{.}{.}{2.7}}
state & \multicolumn{1}{c}{$D_{70}-\mathcal L_{\rm rec}$} & \multicolumn{1}{c}{$\mathcal L_{\rm rec}$} & \multicolumn{1}{c}{$D_{70}$} & \multicolumn{1}{c}{Ref.~\cite{ys16}}\\ \hline
$1S$ & 19.93703643 & -21.39126923 & -1.45423280 & -1.32(10)\\
$2S$ & 25.14108961 & -25.59528106 & -0.45419145 & -0.26(6)\\
$3S$ & 25.17313319 & -25.70066430 & -0.52753111 & \\
$4S$ & 24.85901656 & -25.53757587 & -0.67855931 & \\
$5S$ & 24.56469731 & -25.37248262 & -0.80778530 & \\
$6S$ & 24.32446214 & -25.23446845 & -0.91000631 & \\
\hline
$2P_{1/2}$ & 0.138757771 & -0.090259577 & 0.048498195 & -0.035(15)\\
$3P_{1/2}$ & 0.295263648 & -0.119571112 & 0.175692536 & \\
$4P_{1/2}$ & 0.365336997 & -0.134318640 & 0.231018356 & \\
$5P_{1/2}$ & 0.404561701 & -0.144243436 & 0.260318265 & \\
$6P_{1/2}$ & 0.429502281 & -0.151505653 & 0.277996628 & \\
$2P_{3/2}$ & 0.695979510 & 0.071989183 & 0.767968693 & 0.685(20)\\
$3P_{3/2}$ & 0.803895079 & 0.088936903 & 0.892831983 & \\
$4P_{3/2}$ & 0.849537630 & 0.095899975 & 0.945437605 & \\
$5P_{3/2}$ & 0.874097229 & 0.099071901 & 0.973169130 & \\
$6P_{3/2}$ & 0.889264791 & 0.100610751 & 0.989875542 & \\
\hline
$3D_{3/2}$ & -0.057078880 & 0.029500486 & -0.027578394 & \\
$4D_{3/2}$ & -0.066753901 & 0.034392164 & -0.032361737 & \\
$5D_{3/2}$ & -0.070574156 & 0.036773477 & -0.033800679 & \\
$6D_{3/2}$ & -0.072292038 & 0.038150204 & -0.034141834 & \\
$3D_{5/2}$ & -0.028714682 & 0.019380250 & -0.009334432 & \\
$4D_{5/2}$ & -0.037839935 & 0.023071280 & -0.014768655 & \\
$5D_{5/2}$ & -0.041627948 & 0.024861414 & -0.016766534 & \\
$6D_{5/2}$ & -0.043448343 & 0.025860242 & -0.017588102 & \\
\end{tabular}
\end{ruledtabular}
\end{table}

\begin{figure*}[!t]
\centering\includegraphics[width=0.85\textwidth]{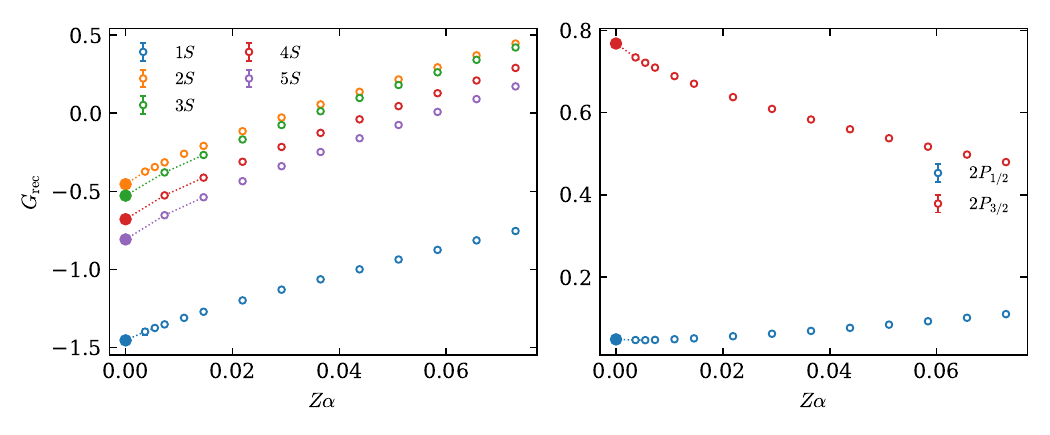}
\caption{$G_{\rm rec}(Z)$ of Eq.~(\ref{eq:150}), obtained from the all-order data of Yerokhin and Shabaev~\cite{ys16} by subtracting the logarithmic terms with our analytic $D_{72}$ and $D_{71}$ (points with the quoted uncertainties); the filled points at $\Za=0$ are our $D_{70}$. No parameter is fitted.}\label{pr:fig:d70}
\end{figure*}

The only independent determination is the numerical all-order calculation of Yerokhin and Shabaev~\cite{ys15,ys16}, who tabulate the sum of all terms of the recoil correction beyond $(\Za)^6$ for $Z=0.5$--$10$ and fit the coefficients $D_{72}$, $D_{71}$ and $D_{70}$ to it. We write this sum, i.e.\ $E_{\rm rec}$ of Eq.~(\ref{eq:23}) without its terms through $(\Za)^6$, as
\begin{align}
E_{\rm rec}^{(7+)}&=\frac{m^2}M\frac{(\Za)^7}{\pi n^3}\Bigl[D_{72}\ln^2(\Za)^{-2}+D_{71}\lnz\nonumber\\
&\quad+G_{\rm rec}(\Za)\Bigr],\nonumber\\
G_{\rm rec}&=D_{70}+O(\Za),
\label{eq:150}
\end{align}
so that $G_{\rm rec}$ is their tabulated function with the logarithmic terms subtracted. Their fitted $D_{72}$ (for $1S$) and $D_{71}$ agree with ours within $1.5\sigma$; their fitted $D_{70}$ minus ours is $0.13$, $0.19$, $-0.08$ and $-0.08$ for $1S$, $2S$, $2P_{1/2}$ and $2P_{3/2}$; the three fitted coefficients are strongly correlated.

Instead of a fit we compare directly with the tabulated values. With our analytic $D_{72}$ and $D_{71}$, $G_{\rm rec}$ has no free parameter and must tend to $D_{70}$; Fig.~\ref{pr:fig:d70} shows that it does so for all seven states with all-order data, $1S$--$5S$ and $2P_j$. At the smallest $Z$ of the all-order data, $Z=0.5$, the difference $G_{\rm rec}-D_{70}$ is $0.056(20)$ for $1S$, $0.081(10)$ for $2S$, $-0.0015(8)$ for $2P_{1/2}$ and $-0.0338(8)$ for $2P_{3/2}$; for $3S$, where the data start at $Z=1$, it is $0.149(3)$.

For hydrogen the $(\Za)^7$ term is about $227$~Hz for $1S$ and $44$~Hz for $2S$; the difference between our $D_{70}$ and the fitted values of Ref.~\cite{ys16} corresponds to about $3$~Hz and $0.6$~Hz. The uncalculated higher-order recoil terms, estimated from $G_{\rm rec}-D_{70}$ of the all-order data at $Z=1$, amount to about $2$~Hz for $1S$ and $0.4$~Hz for $2S$.

\section{Self-energy radiative recoil}\label{sec:5}
The correction $E^{(7)}_{\rm serec}$ is split into five parts according to the momenta of the radiative photon and of the exchanged photons,
\begin{equation}
E^{(7)}_{\rm serec}=E_L+E_M+E_H+E_P+E_Y .
\label{eq:151}
\end{equation}
The parts $E_L$, $E_M$, and $E_H$ are derived within NRQED, as for $l>0$ in Ref.~\cite{pp_twobody}, the hard part $E_P$ by the reduced-mass scaling of the hard part of the nonrecoil self-energy, and the hard part $E_Y$ directly from
Eq.~(\ref{eq:6}), as for the hyperfine splitting in Ref.~\cite{hevler26}. We use the conventions of Sec.~\ref{sec:4A}, with $m=1$: the parts are written as $\alpha(Z\alpha)^6m^2/M$ times expectation values in atomic units in $d$ dimensions, with the operators $\dd$ and $\ev{r^{-4}}_\eps$ of Eqs.~(\ref{eq:28}) and (\ref{eq:73}), the products are expanded in $\eps$ up to $\eps^0$, and the logarithms of $Z\alpha$ follow from the factor of Eq.~(\ref{eq:31}), here with
\begin{equation}
\tau=8,\ 7,\ 6,\ 4,\ 4\quad\text{for}\quad E_L,\ E_M,\ E_H,\ E_P,\ E_Y .
\label{eq:152}
\end{equation}
The extension to $d$ dimensions follows the two rules of Sec.~\ref{sec:4A}: (i) every photon exchanged between the electron and the nucleus and the self-energy photon are divided by $C_\eps$, i.e.\ $Z\alpha\to Z\alpha/C_\eps$ and $\alpha\to\alpha/C_\eps$, and (ii) $E^{(7)}_{\rm serec}$ is multiplied by $C_\eps$. With rule (i) alone all parts are proportional to $1/C_\eps$, which comes with $\ev{\nabla^2V}=4\pi\ev{\dd}/C_\eps$ and $\ev{(\vec\nabla V)^2}=\ev{r^{-4}}_\eps/C_\eps$; rule (ii) removes this common factor from the sum of the parts.

\subsection{Low-energy part}\label{sec:5A}

The radiative photon with $k\sim m(Z\alpha)^2$ couples to the electron as in Sec.~\ref{sec:4B}, and the exchanged photons, taken at the pole $\omega=0$, give the instantaneous interaction with the nucleus contained in Eq.~(\ref{eq:34}). With $\vec P=-\vec p$, and to first order in $1/M$, the Hamiltonian, its relativistic correction, and the correction to the electron current are
\begin{align}
H&=\frac{p^2}2+\frac{p^2}{2M}+V,\nonumber\\
H^{(4)}&=H_k+H_d+\Big(1+\frac2M\Big)H_{\rm so}+H_B,\nonumber\\
H_B&=-\frac{Z\alpha}{2M}\,p^i\Big[\frac{\delta^{ij}}r+\frac{r^ir^j}{r^3}\Big]_\eps p^j,\nonumber\\
\delta j^i&=i\,[H^{(4)},r_1^i]=-\frac{p^2p^i}2+\frac14\,\sigma^{ji}\,\partial_jV+\delta j_B^i,\nonumber\\
\delta j_B^i&=i\,[H_B,r_1^i]=-\frac{Z\alpha}{2M}\Big[\frac{\delta^{ij}}r+\frac{r^ir^j}{r^3}\Big]_\eps p^j,
\label{eq:153}
\end{align}
where $H_k$, $H_d$, and $H_{\rm so}$ are those of Eq.~(\ref{eq:37}), $H_B$ is the Breit interaction, and $\vec r_1$ is the position of the electron relative to the center of mass; only $\vec p_1$ is conjugate to $\vec r_1$, hence $\delta j_B$. The spin--orbit interaction $H_{\rm so}$ contributes only for states with $l>0$. Its part proportional to $2/M$ is the interaction of the electron spin with the magnetic field of the moving nucleus; it depends on the momentum of the nucleus and therefore does not contribute to $\delta j^i$.

The leading term is the Bethe logarithm,
\begin{align}
E_{L0}&=e^2\!\int\!\frac{d^dk}{(2\pi)^d\,2k}\Big(\delta^{ij}-\frac{k^ik^j}{k^2}\Big)\la p^i\,G\,p^j\ra\nonumber\\
&=\frac\alpha\pi\,n_d\,\frac{d-1}d\int_0^\infty\!dk\,k^{d-2}\la p^i\,G\,p^i\ra ,
\label{eq:154}
\end{align}
where $n_d$ is that of Eq.~(\ref{eq:54}), the factor $1/C_\eps$ of the self-energy photon, rule (i), is cancelled by $C_\eps$ of rule (ii), and $G$ is the propagator of Eq.~(\ref{eq:42}) with $H_0$ replaced by $H$ of Eq.~(\ref{eq:153}), which includes the kinetic energy of the nucleus.
Its corrections of relative order $(Z\alpha)^2$ are those of the pure recoil, Eq.~(\ref{eq:52}), and three additional ones: the quadrupole term with $\vec k\cdot\vec r_1$ in both vertices, the recoil of the atom after the emission of the photon, and the perturbation by the Breit interaction,
\begin{align}
E_L&=\sum_iE_{Li},\quad i=k,d,{\rm so},q,qq,j,r,B,T,\sigma,\nonumber\\
E_{Lqq}&=e^2\!\int\!\frac{d^dk}{(2\pi)^d\,2k}\Big(\delta^{ij}-\frac{k^ik^j}{k^2}\Big)\nonumber\\
&\quad\times\la p^i(\vec k\!\cdot\!\vec r_1)G\,p^j(\vec k\!\cdot\!\vec r_1)\ra,\nonumber\\
E_{Lr}&=e^2\,\frac{d-1}d\!\int\!\frac{d^dk}{(2\pi)^d\,2k}\,\frac{k^2}{2M}\,\la p^i\,G^2\,p^i\ra,\nonumber\\
E_{LB}&=\delta_BE_{L0},
\label{eq:155}
\end{align}
where $\delta_B$ is the perturbation $\delta_Q$ of Eq.~(\ref{eq:53}) by $Q=H_B$. The parts $E_{Lk}$, $E_{Ld}$, $E_{L\rm so}$, $E_{Lq}$, $E_{Lj}$, $E_{LT}$, and $E_{L\sigma}$ are those of Eq.~(\ref{eq:52}) with the coupling $4\pi Z\alpha$ of the exchanged photon replaced by $e^2$ and without the factor $1/M$, which remains only in $E_{LT}$, with $H_0$ replaced by $H$ and $\vec r$ by $\vec r_1$, and with the factor $1+\frac2M$ in $E_{L\rm so}$.
The parts $E_{Lk}$, $E_{Ld}$, $E_{Lq}$, $E_{Lqq}$, $E_{Lj}$, $E_{L\rm so}$, and $E_{L\sigma}$ are present for an infinitely heavy nucleus and depend on $M$ through $H$ and $\vec r_1$, and $E_{L\rm so}$ also through the factor $1+\frac2M$ which multiplies $H_{\rm so}$ in $H^{(4)}$, Eq.~(\ref{eq:153}), while $E_{Lr}$, $E_{LB}$, $E_{LT}$ are proportional to $1/M$; in $E_{Lr}$ the propagator is expanded in the kinetic energy $k^2/(2M)$ of the recoiling atom.

After the angular average each part has the form of Eq.~(\ref{eq:54}),
\begin{equation}
E_{Li}=\frac\alpha\pi\int_0^\infty dk\,k^{d-2}\,f_i(k),
\label{eq:156}
\end{equation}
in atomic units, with the factor $n_d\,\frac{d-1}d$ of Eq.~(\ref{eq:154}) included in $f_i$, and the integral is evaluated as in Sec.~\ref{sec:4B}: the part with $k<\Lambda$ at $d=3$ defines the Bethe logarithm $\beta_i$, and for $k>\Lambda$ only the two terms of Eq.~(\ref{eq:60}) are needed.

\emph{Expansion in $(H-E)/k$.} The coefficients $a_i$ are expectation values of local operators and of their perturbations by $H^{(4)}$. The factor $1/C_\eps$ of the Coulomb potential, $\nabla^2V=4\pi Z\alpha\,\dd/C_\eps$ and $\ev{(\vec\nabla V)^2}=\ev{r^{-4}}_\eps/C_\eps$, combines with $n_d$ into $n_d/C_\eps$ of Eq.~(\ref{eq:55}). The coefficients $a_i$ and $b_i$ of the parts which are common with the pure recoil are given in Eqs.~(\ref{eq:71})--(\ref{eq:78}), and for the additional ones
\begin{align}
a_{qq}&=\frac{n_d}{C_\eps}\,\frac1{d+2}\,\Big[\frac{d^3-3d^2+16d-16}{2d}\ev{r^{-4}}_\eps\nonumber\\
&\quad+4\pi E\ev{\dd}+2\pi\ev{\vp\,\dd\,\vp}\Big],\nonumber\\
a_r&=\frac{n_d}{C_\eps}\,\frac{d-1}d\,\frac32\ev{r^{-4}}_\eps,\nonumber\\
a_B&=\frac{n_d}{C_\eps}\,\frac{d-1}d\,\Big[\frac12\la p^i\,4\pi\delta_\perp^{ij}(r)\,p^j\ra\nonumber\\
&\quad+4\pi\Big\la H_B\,\frac1{(E-H)'}\,\dd\Big\ra\Big],
\label{eq:157}
\end{align}
where
\begin{equation}
4\pi\delta_\perp^{ij}(r)=\int\!\frac{d^dq}{(2\pi)^d}\,4\pi\Big(\delta^{ij}-\frac{q^iq^j}{q^2}\Big)\,e^{i\vec q\cdot\vec r},
\label{eq:158}
\end{equation}
$a_k$, $a_d$, $a_q$, $a_{qq}$, $a_j$, and $a_{\rm so}$ are taken at $M=\infty$, and $a_r$, $a_B$, $a_T$ are the coefficients of $1/M$, with $M=1$ in $H_B$. The contact terms with $\vp\,\dd\,\vp$ and $\sigma^{ij}p^i\dd\,p^j$ come from the double commutators $\frac12[p^i,[Q,p^i]]$ with the Darwin term and with $H_{\rm so}$, and in $a_{qq}$ from the term $(\vp\!\cdot\!\vec k)(H-E)(\vp\!\cdot\!\vec k)$ of the expansion of the propagator. The first term of $a_B$ comes from the double commutator $\frac{C_\eps}2\la[\vec p,[H_B,\vec p]]\ra$. For $l>0$ these coefficients agree with Eqs.~(3.15), (3.19), (3.24) of Ref.~\cite{nrqed} and with Eqs.~(18), (24), (34) of Ref.~\cite{pp_twobody}.

\emph{Large electron momenta.} The coefficients $b_i$ come from the electron momenta $p\sim\sqrt{2k}$, where the wave function in the momentum representation $\psi(\vp)$ and its corrections $\delta_k\psi(\vp)$ and $\delta_d\psi(\vp)$ due to $H_k$ and $H_d$ are replaced by their large-momentum tails, and the resolvent by the free one with a single Coulomb exchange,
\begin{align}
\frac{\psi(\vp)}{\psi(0)}&\to\frac{8\pi}{C_\eps\,p^4}+\frac{64\pi^2}{C_\eps^2}\,G_m(1,2)\,(p^2)^{\frac d2-4},\nonumber\\
\frac{\delta_k\psi(\vp)}{\psi(0)}&\to\frac{2\pi}{C_\eps\,p^2},\nonumber\\
\frac{\delta_d\psi(\vp)}{\psi(0)}&\to-\frac{\pi}{C_\eps\,p^2},\nonumber\\
\frac1{H-E+k}&\to G_0-G_0\,\tilde V\,G_0,\nonumber\\
G_0&=\Big(\frac{p^2}2+\frac{p^2}{2M}+k\Big)^{-1},
\label{eq:159}
\end{align}
with $\tilde V(q)=-4\pi/(C_\eps q^2)$ and the massless bubble
\begin{equation}
G_m(n_1,n_2)=\frac{\Gamma(\frac d2-n_1)\,\Gamma(\frac d2-n_2)\,\Gamma(n_1+n_2-\frac d2)}{(4\pi)^{d/2}\,\Gamma(n_1)\,\Gamma(n_2)\,\Gamma(d-n_1-n_2)} .
\label{eq:160}
\end{equation}
The tails of $\delta_k\psi$ and $\delta_d\psi$ enter $b_k$ and $b_d$; in the other parts both wave functions are unperturbed. The terms with one subleading tail or one Coulomb exchange are expressed by $\Gamma$ functions and give
\begin{widetext}
\begin{align}
b_{qq}&=4\pi\ev{\dd}\Bigl[\frac8{15\eps}-\frac{82}{225}+\eps\Bigl(-\frac{26992}{3375}+\frac{248}{15}\ln2-\frac{128}{15}\ln^22+\frac{16\pi^2}{45}\Bigr)\Bigr],\nonumber\\
b_r&=4\pi\ev{\dd}\Bigl[\frac1{2\eps}+\frac16+\eps\Bigl(-\frac{38}9+12\ln2-8\ln^22+\frac{\pi^2}3\Bigr)\Bigr],\nonumber\\
b_B&=4\pi\ev{\dd}\Bigl[-\frac1{2\eps}-\frac{23}6+\frac{14}3\ln2+\eps\Bigl(-\frac{131}9+\frac{274}9\ln2-20\ln^22+\frac{\pi^2}{18}\Bigr)\Bigr],
\label{eq:161}
\end{align}
\end{widetext}
up to terms of order $\eps^2$, as in Eqs.~(\ref{eq:72})--(\ref{eq:78}). In $b_{qq}$ the photon momentum enters through the quadrupole operator, whose traceless part propagates in the $l=2$ channel, and in $b_B$ the Breit interaction acts between the two tails.

\emph{Poles.} As in Eq.~(\ref{eq:67}),
\begin{equation}
E_{Li}=m\,\alpha(Z\alpha)^6\,\Bigl(\frac{p_A}{\Za}\Bigr)^{\!8}\,\Bigl\{\frac1\pi\Big[\frac{a_i}{2\eps}+\frac{b_i}{4\eps}\Big]+\frac{\beta_i}{\pi n^3}\Bigr\},
\label{eq:162}
\end{equation}
where $\beta_i$ is the Bethe logarithm of $E_{Li}$, Eq.~(\ref{eq:68}), and $b_{\rm so}=b_\sigma=0$.

The parts $E_{Lr}$, $E_{LB}$ and $E_{LT}$ are of first order in $1/M$. The parts $E_{Lk}$, $E_{Ld}$, $E_{Lq}$, $E_{Lqq}$, $E_{Lj}$, $E_{L\rm so}$, and $E_{L\sigma}$ contribute to this order in two ways.

(a) Reduced mass. The nonrelativistic Hamiltonian of the two-body system is
\begin{align}
H_\mu&=\frac{p^2}{2\,\mu}+V,\nonumber\\
\mu&=\frac M{1+M},
\label{eq:163}
\end{align}
where $\mu$ is the reduced mass. The dilatation $\vec r=\mu^{-1/(1+2\eps)}\vec\rho$ transforms it into
\begin{equation}
H_\mu=\mu^{\frac{1-2\eps}{1+2\eps}}\Big[\frac{p_\rho^2}2+V(\rho)\Big].
\label{eq:164}
\end{equation}
Each of these $E_{Li}$ is a matrix element of operators homogeneous in $r$ with energy denominators, so that $E_{Li}$ is proportional to $\mu^{\kappa_i}$, where
$\kappa_i$ includes the scaling of the integration over the photon energy. The exponents follow from counting powers under the rescaling: momenta scale as $\rho^{-1}$, energies and the photon energy $k$ as $(\mu\rho^2)^{-1}$, Green functions as $\mu\rho^2$, $\delta^d(r)$ as $\rho^{-d}$, with $\rho\propto\mu^{-1/(1+2\eps)}$. The base integral $\int dk\,k^{d-2}\la pGp\ra$ scales as $(\mu\rho^2)^{1-d}\mu$; $E_{Ld}$ adds $\delta^d$ and one Green function, i.e.\ $\mu\rho^{2-d}$; $E_{Lk}$ adds $p^4$ and one Green function, $\mu\rho^{-2}$; $E_{Lj}$ adds $p^2$, $\rho^{-2}$; $E_{Lq}$ and $E_{Lqq}$ add $(kr)^2$, $(\mu\rho^2)^{-2}\rho^2$. Collecting the powers of $\mu$,
\begin{align}
\kappa_k&=\frac{6-2\eps+4\eps^2}{1+2\eps},\nonumber\\
\kappa_d&=\kappa_j=\kappa_{\rm so}=\frac{5-4\eps+4\eps^2}{1+2\eps},\nonumber\\
\kappa_q&=\kappa_{qq}=\frac{(3-2\eps)(1-2\eps)}{1+2\eps}.
\label{eq:165}
\end{align}
The part $E_{L\sigma}$ has no pole, and it is needed only at $\eps=0$, where it scales as $\mu^4$.

(b) Electron coordinate. The radiative photon couples to $\vec r_1=\mu\,\vec r$, so the quadrupole terms $E_{Lq}$ and $E_{Lqq}$ carry the additional factor $\mu^2$.

Altogether, the part of $E_L$ of first order in $1/M$ is
\begin{align}
E_L^{(1/M)}&=\frac1M\big[-\kappa_kE_{Lk}-\kappa_dE_{Ld}\nonumber\\
&\quad-(\kappa_q+2)(E_{Lq}+E_{Lqq})-\kappa_jE_{Lj}\nonumber\\
&\quad-(\kappa_{\rm so}-2)E_{L\rm so}-4E_{L\sigma}\big]_{M=\infty}\nonumber\\
&\quad+E_{Lr}+E_{LB}+E_{LT},
\label{eq:166}
\end{align}
where the term $-2$ in the weight of $E_{L\rm so}$ comes from its factor $1+\frac2M$, Eq.~(\ref{eq:155}).

In addition to the Bethe logarithms of Eq.~(\ref{eq:68}), the additional parts of Eq.~(\ref{eq:155}) give
\begin{align}
\frac{\beta_{qq}}{n^3}&=\mathrm{FP}\!\int_0^\Lambda\!dk\,k\int\!\frac{d\Omega}{\Omega_d}\Big(\delta^{ij}-\frac{k^ik^j}{k^2}\Big)\nonumber\\
&\quad\times\la p^i(\vec k\cdot\vec r)Gp^j(\vec k\cdot\vec r)\ra,\nonumber\\
\frac{\beta_r}{n^3}&=\frac23\,\mathrm{FP}\!\int_0^\Lambda\!dk\,k\,\frac{k^2}2\,\la p^iG^2p^i\ra,\nonumber\\
\frac{\beta_B}{n^3}&=\frac23\,\mathrm{FP}\!\int_0^\Lambda\!dk\,k\,\delta_B\la p^iGp^i\ra.
\label{eq:167}
\end{align}
The Bethe logarithms enter the energy in the combination
\begin{align}
\mathcal L_{\rm se}&=-6\beta_k-5\beta_d-5(\beta_q+\beta_{qq})-5\beta_j+\beta_r+\beta_B\nonumber\\
&\quad+\beta_T-3\beta_{\rm so}-4\beta_\sigma,
\label{eq:168}
\end{align}
which follows from Eq.~(\ref{eq:166}) at $\eps=0$.
The values for the $nS$, $nP_j$ and $nD_j$ states with $n\le6$ are given in Tables~\ref{tab:5} and \ref{tab:6} of Appendix~\ref{sec:D}. With these values Eq.~(\ref{eq:80}) gives $\mathcal L_{\rm rec}$ of Table~\ref{tab:2}.

With Eq.~(\ref{eq:162}), the weights of Eq.~(\ref{eq:166}), and the factor of Eq.~(\ref{eq:31}) with $\tau=8$, the low-energy part for an arbitrary state is
\begin{widetext}
\begin{align}
E_L=\alpha(Z\alpha)^6\frac{m^2}M\Bigl\{&-4\Bigl(\frac1\eps+8\lnz-\frac23-2\ln2\Bigr)\,2\ev{\psi|\dd|\delta\phi}
+\frac53\Bigl(\frac1\eps+8\lnz-\frac{241}{75}-2\ln2\Bigr)E\ev{\dd}\nonumber\\
&-\frac5{6\pi}\Bigl(\frac1\eps+8\lnz-\frac{10}3-2\ln2\Bigr)\ev{r^{-4}}_\eps\nonumber\\
&+\frac23\Bigl(\frac1\eps+8\lnz+\frac53-2\ln2\Bigr)\frac\pi{C_\eps}\Big\la\dd\,\frac1{(E-H)'}\,\dd\Big\ra\nonumber\\
&+\Bigl(\frac1\eps+8\lnz+\frac53-2\ln2\Bigr)\Bigl[\frac1{6\pi}\la p^i\,4\pi\delta_\perp^{ij}(r)\,p^j\ra+\frac43\Big\la H_B\,\frac1{(E-H)'}\,\dd\Big\ra\Bigr]\nonumber\\
&-\frac{11}6\Bigl(\frac1\eps+8\lnz-\frac{11}{15}-2\ln2\Bigr)\ev{\vp\,\dd\,\vp}\nonumber\\
&-\frac12\Bigl(\frac1\eps+8\lnz-3-2\ln2\Bigr)\,i\ev{\sigma^{ij}\,p^i\,\dd\,p^j}\nonumber\\
&+\ev{\dd}\Bigl[-\frac3{4\eps^2}+\Bigl(\frac{23}{12}-\ln2-6\lnz\Bigr)\frac1\eps+24\ln^2(Z\alpha)^{-2}-\Bigl(\frac{74}3+32\ln2\Bigr)\lnz\nonumber\\
&\qquad+\frac{1891}{90}-\frac{50}3\ln2+21\ln^22-\frac{13}{12}\pi^2\Bigr]+\frac{\mathcal L_{\rm se}}{\pi n^3}\Bigr\},
\label{eq:169}
\end{align}
\end{widetext}
with the Bethe logarithm $\mathcal L_{\rm se}$ of Eq.~(\ref{eq:168}); the conventions are those of Eq.~(\ref{eq:79}). In addition to the poles of Eqs.~(\ref{eq:A14}) and (\ref{eq:74}), the operators have the poles
\begin{align}
\frac\pi{C_\eps}\Big\la\dd\frac1{(E-H)'}\dd\Big\ra&=-\frac{\ev{\dd}}{4\eps}+O(\eps^0),\nonumber\\
\la p^i\,4\pi\delta_\perp^{ij}(r)\,p^j\ra&=\frac{2\pi}\eps\ev{\dd}+O(\eps^0),\nonumber\\
\Big\la H_B\,\frac1{(E-H)'}\,\dd\Big\ra&=\frac{\ev{\dd}}{2\eps}+O(\eps^0),
\label{eq:170}
\end{align}
which come from $r\to0$ and are the same for all $nS$ states. The terms with $\ev{\dd}$ alone come from $b_i$ and from the expansion of the coefficients multiplying these poles.

For an infinitely heavy nucleus only $E_{Lk}$, $E_{Ld}$, $E_{Lq}$, $E_{Lqq}$, $E_{Lj}$, $E_{L\rm so}$, and $E_{L\sigma}$ are present, and they enter with unit weights. With Eq.~(\ref{eq:162}) and the same conventions as in Eq.~(\ref{eq:169}), their sum is
\begin{widetext}
\begin{align}
E_{L\rm nrec}=\alpha(Z\alpha)^6\,m\,\Bigl\{&\frac23\Bigl(\frac1\eps+8\lnz+\frac53-2\ln2\Bigr)\,2\ev{\psi|\dd|\delta\phi}
-\frac25\Bigl(\frac1\eps+8\lnz+\frac25-2\ln2\Bigr)E\ev{\dd}\nonumber\\
&+\frac1{3\pi}\Bigl(\frac1\eps+8\lnz+\frac{53}{30}-2\ln2\Bigr)\ev{r^{-4}}_\eps
+\frac{11}{30}\Bigl(\frac1\eps+8\lnz+\frac{31}{15}-2\ln2\Bigr)\ev{\vp\,\dd\,\vp}\nonumber\\
&+\frac16\Bigl(\frac1\eps+8\lnz+\frac53-2\ln2\Bigr)\,i\ev{\sigma^{ij}\,p^i\,\dd\,p^j}\nonumber\\
&+\ev{\dd}\Bigl[\frac1{4\eps^2}+\Bigl(\frac7{20}+\frac13\ln2+2\lnz\Bigr)\frac1\eps-8\ln^2(Z\alpha)^{-2}-\Bigl(\frac25-\frac{32}3\ln2\Bigr)\lnz\nonumber\\
&\qquad-\frac{434}{75}+\frac{98}9\ln2-7\ln^22+\frac{13}{36}\pi^2\Bigr]
+\frac{\beta_k+\beta_d+\beta_q+\beta_{qq}+\beta_j+\beta_{\rm so}+\beta_\sigma}{\pi n^3}\Bigr\}.
\label{eq:171}
\end{align}
\end{widetext}
The operators with $H_B$ and $\delta_\perp^{ij}$, and the second-order matrix element of $\dd$, which cancels between $E_{Lk}$ and $E_{Ld}$, are absent here.

\subsection{Middle-energy part}\label{sec:5B}
In the middle-energy region the radiative photon $(\omega,\vec k)$ and both exchanged photons $(\omega',\vec k_1)$, $(\omega',\vec k_2)$, with $\vec k_1+\vec k_2=\vec q$,
have momenta and energies of the order of the atomic momentum $mZ\alpha$.

As for the pure recoil, Sec.~\ref{sec:4C}, the electron is nonrelativistic in this region, and we use the Foldy--Wouthuysen Hamiltonian $H_{\rm FW}$ of that section. The radiative photon is included in it by
\begin{equation}
\vec\pi=\vp+\vec{\mathcal A}_T+e\vec A,
\label{eq:172}
\end{equation}
where $\vec{\mathcal A}_T$ is the vector potential of the exchanged photon, Eq.~(\ref{eq:83}), with $\omega\to\omega'$, and $\vec A$ is the quantized field of the radiative photon in the Coulomb gauge. The kinetic term $\pi^2/2$ of $H_{\rm FW}$ then contains the mixed seagull, in which the radiative and the exchanged photon couple at one point,
\begin{equation}
\delta H=\frac em\,A^a(\vr)\,\mathcal A_T^{aj}(\omega',\vr).
\label{eq:173}
\end{equation}
The middle-energy part is the second-order correction in $\delta H$: the electron absorbs the first exchanged photon and emits the radiative one, propagates, and absorbs the radiative photon together with the second exchanged photon. This is a triple-seagull correction: three photons, the radiative one and the two exchanged ones, are attached to the electron line only through seagull vertices. In the intermediate state the energy of the electron differs from $E$ by $\omega'-k\sim mZ\alpha$, which is much larger than the atomic excitation energies, so that the electron is static,
\begin{equation}
\frac1{E+\omega'-k-H}\to\frac1{\omega'-k+i0},
\label{eq:174}
\end{equation}
and its coordinate commutes with the propagator. All other couplings of $H_{\rm FW}$ are of higher order. The single-photon vertices $e\,\vp\cdot\vec A$ and $D_0^j$ of Eq.~(\ref{eq:84}) give in place of a seagull the factor $p^2/\omega'$, which is smaller by $Z\alpha$; the term $\sigma^{ab}\partial_a(\mathcal A_T^b+eA^b)$ of $(\vsig\cdot\vec\pi)^2$ does not contribute to the spin-independent energy at this order; and the remaining terms of $H_{\rm FW}$ are suppressed by $(Z\alpha)^2$. The Coulomb interaction of the radiative photon with the static charge gives scaleless integrals.

The reducible terms of Eq.~(\ref{eq:6}) contain no pair of mixed seagulls and do not contribute. Since the electron is static, the phases of the radiative photon, emitted and absorbed at the same point, cancel, while those of the exchanged photons combine to $e^{i\vec q\cdot\vec r}$: the momentum transfer to the nucleus is what gives this region its scale. The result depends on the electron coordinate only through
$e^{i\vec q\cdot\vec r}$,
\begin{widetext}
\begin{align}
E_M&=\frac{i\,(4\pi Z\alpha)^2\,4\pi\alpha}{C_\eps^2\,M}\,\frac{d-1}d\int_s\frac{d\omega'}{2\pi}\int\!\frac{d^dq}{(2\pi)^d}\,\la e^{i\vec q\cdot\vec r}\ra
\int\!\frac{d^dk_1}{(2\pi)^d}\,\frac1{(\omega'^2-k_1^2)(\omega'^2-k_2^2)}\nonumber\\
&\quad\times\Big[d-\frac{k_1^2+k_2^2}{\omega'^2}+\frac{(\vec k_1\cdot\vec k_2)^2}{\omega'^4}\Big]
\int\!\frac{d^dk}{(2\pi)^d\,2k}\,\frac1{\omega'-k+i0},
\label{eq:175}
\end{align}
where $\vec k_2=\vec q-\vec k_1$, and the factor $1/C_\eps^2$ follows from the two rules stated at the beginning of this section: each of the three photons is divided by $C_\eps$, and the correction is multiplied by $C_\eps$. The last integral is the loop of the radiative photon with the static propagator of the electron, and the factor $(d-1)/d$ comes from its polarization sum averaged over the directions of $\vec k$. The square bracket is the trace of the tensor $W_{ij}$ of Eq.~(\ref{eq:114}), with $\omega\to\omega'$: the two factors $\mathcal A_T^{aj}$ of Eq.~(\ref{eq:173}) are contracted over $a$ by the polarization sum of the radiative photon and over $j$ at the nucleus.

\emph{Integration over $\vec k$ and rotation of the contour.} The integral over $\vec k$ is
\begin{equation}
\int\!\frac{d^dk}{(2\pi)^d\,2k}\,\frac1{\omega'-k+i0}=\frac{\pi\,\Omega_d\,(-\omega'-i0)^{1-2\eps}}{2\,(2\pi)^d\,\sin2\pi\eps},
\label{eq:176}
\end{equation}
with $\Omega_d$ of Eq.~(\ref{eq:27}). It is analytic in the upper half plane of $\omega'$, and the photon propagators and the square bracket of Eq.~(\ref{eq:175}) depend only on $\omega'^2$. The contour is therefore rotated to the imaginary axis, $\omega'=iy$, where $(-iy)^{1-2\eps}=|y|^{1-2\eps}e^{\mp i\pi(1-2\eps)/2}$ for $y\gtrless0$. The two halves of the axis add to $2\,i\sin(\pi\eps)\int_0^\infty dy\,y^{1-2\eps}$, and
\begin{align}
E_M&=-\frac{(4\pi Z\alpha)^2\,4\pi\alpha}{C_\eps^2\,M}\,\frac{d-1}d\,\frac{\Omega_d}{4\,(2\pi)^d\,\cos\pi\eps}
\int\!\frac{d^dq}{(2\pi)^d}\,\la e^{i\vec q\cdot\vec r}\ra\nonumber\\
&\quad\times\int_0^\infty\!dy\,y^{1-2\eps}\int\!\frac{d^dk_1}{(2\pi)^d}\,\frac1{(k_1^2+y^2)(k_2^2+y^2)}\,\Big[d+\frac{k_1^2+k_2^2}{y^2}+\frac{(\vec k_1\cdot\vec k_2)^2}{y^4}\Big].
\label{eq:177}
\end{align}
\emph{Integration over $\vec k_1$ and $y$.} The integral over $\vec k_1$ is performed with a Feynman parameter. The scalar products in the square bracket are expressed by the two denominators, $q^2$ and $y^2$; the terms in which a denominator is cancelled do not depend on $\vec q$, lead to scaleless integrals and are omitted. After the integrations over $\vec k_1$, over $y$ and over the Feynman parameter we get
\begin{align}
E_M&=\frac{\alpha\,(Z\alpha)^2}{M}\,K(\eps)\int\!\frac{d^dq}{(2\pi)^d}\,\la e^{i\vec q\cdot\vec r}\ra\,q^{1-4\eps},\nonumber\\
K(\eps)&=\frac{2^{6\eps-4}\,\pi^2\,(1-\eps)^3\,(2-\eps)}{\eps\,(1+\eps)\cos(\pi\eps)\cos(2\pi\eps)\,\Gamma(\frac32-\eps)\,\Gamma(\frac52-\eps)\,\Gamma(1+\eps)^2}\nonumber\\
&=\frac\pi{3\eps}+\frac\pi2\Big(\frac19+\frac43\ln2\Big)+\pi\,\Big(\frac{28}{27}+\frac{11\pi^2}{18}+\frac19\ln2+\frac23\ln^22\Big)\,\eps+O(\eps^2),
\label{eq:178}
\end{align}
where the term of order $\eps$ is needed only for $S$ states, for which the matrix element has a pole. The single pole of $K$ comes from the infrared end of the $y$ integral. With the Fourier transform of Eq.~(\ref{eq:90}) for $a=-\frac12+2\eps$, $E_M$ is a moment of the wave function. In atomic units, with $\vr\to\vr/p_A$,
\begin{equation}
E_M=\alpha(Z\alpha)^6\frac{m^2}M\,\Bigl(\frac{p_A}{\Za}\Bigr)^{\!7}K(\eps)\,\mathcal C\big(-\tfrac12+2\eps\big)\,\Big\la\frac1{r^{4-6\eps}}\Big\ra,
\label{eq:179}
\end{equation}
where $(\Za)^2\,p_A^{4-6\eps}=(\Za)^6\,(p_A/\Za)^7$ gives the factor of Eq.~(\ref{eq:31}) with $\tau=7$. At $d=3$ this is the matrix element of $r^{-4}$, as is $\ev{(\vec\nabla V)^2}$, which in $d$ dimensions is proportional to $\ev{r^{-4+4\eps}}$. We therefore write
\begin{equation}
\frac1{r^{4-6\eps}}=\frac1{r^{4-4\eps}}+\frac{r^{2\eps}-1}{r^{4-4\eps}},
\label{eq:180}
\end{equation}
where the first term gives $\ev{r^{-4}}_\eps$ of Eq.~(\ref{eq:73}). The second term is of order $\eps$, apart from the region $r\to0$, and is evaluated as in Sec.~\ref{sec:4C}: the singular term of $\psi^2=\psi(0)^2\,[1-2g\,r^{1+2\eps}/(1+2\eps)+\dots]$, with $V=-g\,r^{2-d}$, is integrated in $d$ dimensions, which gives a contact term, and the remainder at $d=3$, where $(r^{2\eps}-1)/\eps\to2\ln r$,
\begin{equation}
\Big\la\frac{r^{2\eps}-1}{r^{4-4\eps}}\Big\ra=\frac{\Omega_d\,g}{6\,\eps\,(1+2\eps)}\,\ev{\dd}+2\eps\,\Big[\Bigl\langle \frac{\ln r+\gamma_E}{r^4}\Bigr\rangle
-\gamma_E\Bigl\langle \frac1{r^4}\Bigr\rangle-4\pi\gamma_E^2\ev{\delta^3(r)}\Big]+O(\eps^2),
\label{eq:181}
\end{equation}
with the regularized matrix elements of Sec.~\ref{sec:4E}. Expanding the coefficients in $\eps$, with the products with $\ev{r^{-4}}_\eps$ kept up to $\eps^0$ as in Eq.~(\ref{eq:109}), all terms with $\gamma_E$ cancel. With the factor $(p_A/\Za)^7$ expanded in $\eps$ we obtain for an arbitrary state
\begin{align}
E_M&=\alpha(Z\alpha)^6\frac{m^2}M\Bigl\{-\frac1{3\pi}\Bigl(\frac1\eps+7\lnz-\frac{17}6\Bigr)\ev{r^{-4}}_\eps-\frac2{3\pi}\Bigl\langle \frac{\ln r+\gamma_E}{r^4}\Bigr\rangle\nonumber\\
&\quad+\ev{\dd}\Bigl[-\frac2{9\eps^2}+\Bigl(\frac{41}{27}-\frac{14}9\lnz\Bigr)\frac1\eps
+\frac{98}9\ln^2(Z\alpha)^{-2}-\frac{238}{27}\lnz-\frac{398}{81}+\frac{4\pi^2}9\Bigr]\Bigr\},
\label{eq:182}
\end{align}
where the logarithms follow from the factor of Eq.~(\ref{eq:31}) with $\tau=7$, and the last matrix element is the regularized one at $d=3$, as in Eq.~(\ref{eq:109}).
\end{widetext}

\subsection{High-energy part}\label{sec:5C}
For the radiative photon with $k\sim m$ and soft exchanged photons, the radiative correction is described by the one-loop form factors (divided by $C_\eps$, rule (i))
\begin{align}
F_1(q^2)&=1+\frac\alpha\pi\Big[q^2\Big(-\frac18-\frac1{6\eps}-\frac\eps2\Big)\nonumber\\
&\quad+q^4\Big(-\frac{11}{240}-\frac1{40\eps}-\frac{5\eps}{48}\Big)\Big],\nonumber\\
F_2(q^2)&=\frac\alpha\pi\Big[\frac12+2\eps+q^2\Big(\frac1{12}+\frac{5\eps}{12}\Big)\Big],
\label{eq:183}
\end{align}
and by the low-energy limit of the scattering amplitude off two Coulomb photons, 
\begin{equation}
\delta H=\frac\alpha\pi\Big(\frac16-\frac1{3\eps}-\frac43\,\eps\Big)(\vec\nabla V)^2.
\label{eq:184}
\end{equation}
The Foldy--Wouthuysen transformation in the presence of the moving nucleus~\cite{nrqed,pach05} gives
\begin{align}
E_H&=E_{H1}+E_{H2}+E_{H3},\nonumber\\
E_{H1}&=2\,\Big(F_1'+\frac{F_2}4\Big)4\pi Z\alpha\,\Big\la\dd\,\frac1{(E-H)'}\,H^{(4)}\Big\ra\nonumber\\
&\quad+\Big(\frac{F_1'+2F_2'}8+F_1^{(4)}\Big)4\pi Z\alpha\,\la\nabla^2\dd\ra\nonumber\\
&\quad-\frac{\pi Z\alpha\,F_2}4\la\{p^2,\dd\}\ra+\frac{F_2(Z\alpha)^2}8\ev{r^{-4}}_\eps\nonumber\\
&\quad+\pi Z\alpha\,(F_1'+2F_2')\,i\la\sigma^{ij}\,p^i\,\dd\,p^j\ra\nonumber\\
&\quad+4F_2\Big(1+\frac1M\Big)\Big\la H_{\rm so}\,\frac1{(E-H)'}\,H^{(4)}\Big\ra\nonumber\\
&\quad-\frac{F_2}2\la\{p^2,H_{\rm so}\}\ra,\nonumber\\
E_{H2}&=\frac{Z\alpha}M\Big(F_1'+\frac{F_2}8\Big)\Big[\la p^i\,4\pi\delta_\perp^{ij}(r)\,p^j\ra+Z\alpha\,\ev{r^{-4}}_\eps\Big]\nonumber\\
&\quad+\frac{(d-1)F_2(Z\alpha)^2}{4M}\ev{r^{-4}}_\eps\nonumber\\
&\quad+\frac{2\pi Z\alpha}M\,(F_1'+F_2')\,i\la\sigma^{ij}\,p^i\,\dd\,p^j\ra\nonumber\\
&\quad+\frac{F_2}M\Big[\frac{\pi Z\alpha}4\,i\la\sigma^{ij}\,p^i\,\dd\,p^j\ra\nonumber\\
&\qquad-\frac{3(Z\alpha)^2}8\Big\la\frac{\sigma^{ij}L^{ij}}{r^4}\Big\ra\Big],\nonumber\\
E_{H3}&=\frac\alpha\pi\Big(\frac16-\frac1{3\eps}-\frac43\,\eps\Big)(Z\alpha)^2\ev{r^{-4}}_\eps,
\label{eq:185}
\end{align}
where $F_1'$, $F_2'$, and $F_1^{(4)}$ are the coefficients of $q^2$ and $q^4$, and $4\pi\delta_\perp^{ij}(r)$ is that of Eq.~(\ref{eq:158}). The $1/M$ part of $E_{H1}$ and $E_{H3}$ comes from $p^2/(2M)$ and $H_B$ in $H$ and $H^{(4)}$;
$E_{H2}$ is the magnetic coupling to the moving nucleus, $c_M-1=8F_1'+F_2$, together with the exchange at $q\sim mZ\alpha$ with the anomalous magnetic moment. The terms with $\sigma^{ij}$ and with $H_{\rm so}$ contribute only for $l>0$. In $E_{H1}$ they are the slope of the form factors in the spin--orbit interaction, and the anomalous magnetic moment in $H_{\rm so}$, in the second order with $H^{(4)}$ and in the first order through the relativistic correction to this interaction. In $E_{H2}$ the first of them is the slope of the magnetic form factor in the term $\frac2MH_{\rm so}$ of Eq.~(\ref{eq:153}), and the last line collects the corrections of relative order $(Z\alpha)^2$ to the interaction of the anomalous magnetic moment with the moving nucleus: the terms of the NRQED Hamiltonian with the magnetic field and two powers of the momentum, which give the contact term, and the seagull terms of the electron and of the nucleus with one Coulomb and one transverse photon together with the retardation of the transverse photon, which give the term with $r^{-4}$.

The part of Eq.~(\ref{eq:185}) of first order in $1/M$ is obtained as in Sec.~\ref{sec:5A}. The term with $H_B$ and $E_{H2}$ are proportional to $1/M$, and the remaining terms depend on $M$ through the reduced mass: under the dilatation of Sec.~\ref{sec:5A} the matrix elements $\la\dd\,(E-H)'^{-1}p^4\ra$, $\la\dd\,(E-H)'^{-1}\dd\ra$, $\la\nabla^2\dd\ra$, $\la\{p^2,\dd\}\ra$, and $\ev{r^{-4}}_\eps$ scale as $\mu^k$ with
\begin{equation}
k=\frac6{1+2\eps},\quad\frac{5-2\eps}{1+2\eps},\quad\frac{5-2\eps}{1+2\eps},\quad\frac{5-2\eps}{1+2\eps},\quad\frac{4-4\eps}{1+2\eps},
\label{eq:186}
\end{equation}
respectively; the contact term with $\sigma^{ij}$ scales as $\la\nabla^2\dd\ra$, and the finite matrix elements $\la\{p^2,H_{\rm so}\}\ra$, $\la H_{\rm so}(E-H)'^{-1}p^4\ra$, and $\la H_{\rm so}(E-H)'^{-1}H_{\rm so}\ra$ scale with $k=5$, $6$, and $5$. For an arbitrary state $\la\{p^2,\dd\}\ra=4E\ev{\dd}$ and $\la\nabla^2\dd\ra=-4E\ev{\dd}+2\ev{\vp\,\dd\,\vp}$, and with Eq.~(\ref{eq:70}) the high-energy part is expressed by the same operators as $E_L$ and by the spin--orbit terms,
\begin{widetext}
\begin{align}
E_H=\alpha(Z\alpha)^6\frac{m^2}M\Bigl\{&4\Bigl(\frac1\eps+6\lnz-2\Bigr)\,2\ev{\psi|\dd|\delta\phi}
-\frac23\Bigl(\frac1\eps+6\lnz\Bigr)\frac\pi{C_\eps}\Big\la\dd\,\frac1{(E-H)'}\,\dd\Big\ra\nonumber\\
&-\frac53\Bigl(\frac1\eps+6\lnz-\frac{243}{100}\Bigr)E\ev{\dd}
+\frac7{6\pi}\Bigl(\frac1\eps+6\lnz-\frac{227}{56}\Bigr)\ev{r^{-4}}_\eps\nonumber\\
&-\frac1{6\pi}\Bigl(\frac1\eps+6\lnz+\frac38\Bigr)\la p^i\,4\pi\delta_\perp^{ij}(r)\,p^j\ra
-\frac43\Bigl(\frac1\eps+6\lnz\Bigr)\Big\la H_B\,\frac1{(E-H)'}\,\dd\Big\ra\nonumber\\
&+\frac{11}6\Bigl(\frac1\eps+6\lnz-\frac{333}{220}\Bigr)\ev{\vp\,\dd\,\vp}+\frac12\Bigl(\frac1\eps+6\lnz-\frac{13}3\Bigr)\,i\ev{\sigma^{ij}\,p^i\,\dd\,p^j}\nonumber\\
&+\frac5{8\pi}\,E\,\Bigl\langle \frac{\sigma^{ij}L^{ij}}{r^3}\Bigr\rangle+\frac7{16\pi}\Bigl\langle \frac{\sigma^{ij}L^{ij}}{r^4}\Bigr\rangle\nonumber\\
&+\frac2\pi\Bigl[-5\Big\la H_{\rm so}\,\frac1{(E-H)'}\,H_k\Big\ra-2\Big\la H_{\rm so}\,\frac1{(E-H)'}\,H_{\rm so}\Big\ra+\Big\la H_{\rm so}\,\frac1{(E-H)'}\,H_B\Big\ra\Bigr]\nonumber\\
&+\ev{\dd}\Bigl[-39\ln^2(Z\alpha)^{-2}+70\lnz-\frac{83}3\Bigr]\Bigr\},
\label{eq:187}
\end{align}
\end{widetext}
with the conventions of Eq.~(\ref{eq:169}) and the factor of Eq.~(\ref{eq:31}) with $\tau=6$, where $H$ and $H_B$ in the second-order terms are those of Eq.~(\ref{eq:153}) at $M=\infty$ and $M=1$, respectively, and $\la\{p^2,H_{\rm so}\}\ra=\frac12E\la\sigma^{ij}L^{ij}/r^3\ra+\frac12\la\sigma^{ij}L^{ij}/r^4\ra$ has been used. The terms with $\ev{\dd}$ alone come from the expansion of the coefficients multiplying the poles of the operators.

\emph{Nonrecoil limit.} For an infinitely heavy nucleus $E_{H2}$ and the term with $H_B$ are absent, and the remaining terms of Eq.~(\ref{eq:185}) enter with unit weights,
\begin{widetext}
\begin{align}
E_{H\rm nrec}=\alpha(Z\alpha)^6\,m\,\Bigl\{&-\frac23\Bigl(\frac1\eps+6\lnz\Bigr)\,2\ev{\psi|\dd|\delta\phi}
+\frac25\Bigl(\frac1\eps+6\lnz+\frac38\Bigr)E\ev{\dd}\nonumber\\
&-\frac1{3\pi}\Bigl(\frac1\eps+6\lnz-\frac{11}{16}\Bigr)\ev{r^{-4}}_\eps
-\frac{11}{30}\Bigl(\frac1\eps+6\lnz+\frac{39}{44}\Bigr)\ev{\vp\,\dd\,\vp}\nonumber\\
&-\frac16\Bigl(\frac1\eps+6\lnz-\frac14\Bigr)\,i\ev{\sigma^{ij}\,p^i\,\dd\,p^j}
+\frac2\pi\Bigl[\Big\la H_{\rm so}\,\frac1{(E-H)'}\,H_k\Big\ra+\Big\la H_{\rm so}\,\frac1{(E-H)'}\,H_{\rm so}\Big\ra\Bigr]\nonumber\\
&-\frac1{8\pi}\,E\,\Bigl\langle \frac{\sigma^{ij}L^{ij}}{r^3}\Bigr\rangle-\frac1{8\pi}\Bigl\langle \frac{\sigma^{ij}L^{ij}}{r^4}\Bigr\rangle
+\ev{\dd}\Bigl[9\ln^2(Z\alpha)^{-2}-\frac{35}4\lnz+\frac{13}6\Bigr]\Bigr\},
\label{eq:188}
\end{align}
\end{widetext}
with the same conventions as in Eq.~(\ref{eq:187}). The second-order matrix element of $\dd$ cancels between $H_k$ and $H_d$.

\subsection{Hard part $E_P$}\label{sec:5D}
In the nonrecoil limit the hard part is~\cite{maronEH}
\begin{equation}
E_{P\mathrm{nrec}}=\alpha(Z\alpha)^6\,m\,\ev{\dd}\,\Bigl(\frac{p_A}{\Za}\Bigr)^{\!4}\,P(\eps),
\label{eq:189}
\end{equation}
where
\begin{align}
P(\eps)&=-\frac1{4\eps^2}+\Big(\frac{121}{120}-\frac43\ln2\Big)\frac1\eps+\frac{377}{1800}-\frac{224}{15}\ln2\nonumber\\
&\quad+8\ln^22-\frac{23}{36}\pi^2+\frac52\,\zeta(3)+O(\eps).
\label{eq:190}
\end{align}
Expanding in $\eps$
\begin{align}
E_{P\rm nrec}&=\alpha(Z\alpha)^6\,m\,\ev{\dd}\Big[-\frac1{4\eps^2}\nonumber\\
&\quad+\Big(\frac{121}{120}-\frac43\ln2-\lnz\Big)\frac1\eps\nonumber\\
&\quad-2\ln^2(Z\alpha)^{-2}+\Big(\frac{181}{30}-\frac{16}3\ln2\Big)\lnz\nonumber\\
&\quad+\frac{377}{1800}-\frac{224}{15}\ln2+8\ln^22-\frac{23}{36}\pi^2+\frac52\,\zeta(3)\Big].
\label{eq:191}
\end{align}
The part $E_P$ comes from the reduced-mass scaling of $\ev{\dd}$. The nonrelativistic electron is then described by the Hamiltonian $H_\mu$ of Eq.~(\ref{eq:163}), and the hard contribution of order $\alpha(Z\alpha)^6$ is
\begin{equation}
E_{P\mu}=\alpha(Z\alpha)^6\,m\,\ev{\dd}_\mu\,\Bigl(\frac{p_A}{\Za}\Bigr)^{\!4}\,P(\eps),
\label{eq:192}
\end{equation}
where $\ev{\dd}_\mu$ is the expectation value with the eigenfunction of $H_\mu$.
The dilatation $\vr=\mu^{-1/(1+2\eps)}\vec\rho$ of Sec.~\ref{sec:5A} gives
\begin{align}
\ev{\dd}_\mu&=\mu^{\frac d{1+2\eps}}\ev{\dd}\nonumber\\
&=\Big(1-\frac{3-2\eps}{1+2\eps}\,\frac1M\Big)\ev{\dd}+O(M^{-2}),
\label{eq:193}
\end{align}
and $E_P$ is the term of first order in $1/M$ of Eq.~(\ref{eq:192}),
\begin{equation}
E_P=-\alpha(Z\alpha)^6\,\frac{m^2}M\,\ev{\dd}\,\Bigl(\frac{p_A}{\Za}\Bigr)^{\!4}\,\frac{3-2\eps}{1+2\eps}\,P(\eps).
\label{eq:194}
\end{equation}
Expanding in $\eps$
\begin{align}
E_P&=\alpha(Z\alpha)^6\frac{m^2}M\ev{\dd}\Big[\frac3{4\,\eps^2}\nonumber\\
&\quad+\Big(-\frac{201}{40}+4\ln2+3\lnz\Big)\frac1\eps\nonumber\\
&\quad+6\ln^2(Z\alpha)^{-2}+\Big(-\frac{261}{10}+16\ln2\Big)\lnz\nonumber\\
&\quad+\frac{6863}{600}+\frac{23\pi^2}{12}+\frac{512}{15}\ln2-24\ln^22-\frac{15}2\zeta(3)\Big].
\label{eq:195}
\end{align}

\subsection{Hard part $E_Y$}\label{sec:5E}
The hard part is the contribution to $E^{(7)}_{\rm serec}$, Eq.~(\ref{eq:6}), of the region in which the radiative photon and both exchanged photons have momenta and energies of the order of the electron mass. All quantities used in this section are defined by the equations of this section; we set $m=1$.
It is represented as a contact interaction,
\begin{equation}
E_Y=\alpha(Z\alpha)^6\,\frac{m^2}M\,\ev{\dd}\,\Bigl(\frac{p_A}{\Za}\Bigr)^{\!4}\;\mathcal Y(\eps),
\label{eq:196}
\end{equation}
where $\ev{\dd}$ is in atomic units, and the factor $(p_A/\Za)^4$ is that of Eq.~(\ref{eq:31}) with $\tau=4$.
All three photons exchanged with the nucleus are taken as incoming to the electron line, with the four-momenta
\begin{align}
k_A&=(\omega',\vec k_1),\nonumber\\
k_B&=(-\omega',-\vec k_2),\nonumber\\
k_C&=(0,\vec k_2-\vec k_1),
\label{eq:197}
\end{align}
so that $k_A+k_B+k_C=0$. Here $k_A$ and $k_B$ belong to the two photons $D_T^j$ of Eq.~(\ref{eq:2}) and $k_C$ to the Coulomb photon, for which 
$\tilde V=-4\pi Z\alpha/(C_\eps\,k_C^2)$. The four-momentum of the radiative photon is $l$. The two photons $D_T^j$ enter through the tensor of Eq.~(\ref{eq:114}),
\begin{equation}
W_{ij}(k_A,k_B)=\Bigl(\delta_{in}-\frac{k_B^i\,k_B^n}{(t\cdot k_B)^2}\Bigr)\Bigl(\delta_{jn}-\frac{k_A^j\,k_A^n}{(t\cdot k_A)^2}\Bigr),
\label{eq:198}
\end{equation}
where $t\cdot k_A=-t\cdot k_B=\omega'$. With $D=d+1=4-2\eps$, the integration over $\omega'$, $\vec k_1$ and $\vec k_2$ is
\begin{align}
&\int_s\!\frac{d\omega'}{2\pi}\int\!\frac{d^dk_1}{(2\pi)^d}\int\!\frac{d^dk_2}{(2\pi)^d}\nonumber\\
&\quad=\int_s\!\frac{d^Dk_A}{(2\pi)^D}\frac{d^Dk_B}{(2\pi)^D}\,2\pi\,\delta\big(t\cdot(k_A+k_B)\big),
\label{eq:199}
\end{align}
with the symmetric integration of Eq.~(\ref{eq:271}) around the poles of $W_{ij}$ at $t\cdot k_A=0$.

\emph{Electron line without the radiative photon.} The three vertices $\gamma^j$ (photon $A$), $\gamma^i$ (photon $B$) and $\gamma^0$ (photon $C$) on the electron line give three strings, which differ by the position of the Coulomb vertex,
\begin{align}
T_1^{ij}&=\gamma^i\,S(t-k_B)\,\gamma^0\,S(t+k_A)\,\gamma^j,\nonumber\\
T_2^{ij}&=\gamma^i\,S(t-k_B)\,\gamma^j\,S(t+k_C)\,\gamma^0,\nonumber\\
T_3^{ij}&=\gamma^0\,S(t-k_C)\,\gamma^i\,S(t+k_A)\,\gamma^j .
\label{eq:200}
\end{align}
Each of them has the form
\begin{equation}
T=\Gamma_3\,S(p_2)\,\Gamma_2\,S(p_1)\,\Gamma_1 ,
\label{eq:201}
\end{equation}
with three vertices $\Gamma_a$ and two internal momenta $p_1$, $p_2$. Below, $\mathcal R[T]$ and $\mathcal C[T]$ denote traces which are built from the vertices $\Gamma_a$ and the momenta $p_a$ of the string $T$. The three strings with the photons $A$ and $B$ interchanged follow from Eq.~(\ref{eq:200}) by $k_A\leftrightarrow k_B$, $i\leftrightarrow j$. Since $W_{ij}(k_A,k_B)=W_{ji}(k_B,k_A)$, they give the same integral, so that the six orderings of the three photons give twice the three strings of Eq.~(\ref{eq:200}).

\emph{Radiative photon.} For a string of the form of Eq.~(\ref{eq:201}) the radiative photon with the momentum $l$ is attached to the electron line in all possible ways, except for the self-energy of the external lines. Its expectation value is the trace with $(\gamma^0+1)/4$
\begin{widetext}
\begin{align}
\mathcal R[T]={}&\Tr\Bigl\{\Bigl[\gamma_\mu S(t-l)\,\Gamma_3\,S(p_2-l)\,\Gamma_2\,S(p_1-l)\,\Gamma_1\,S(t-l)\gamma^\mu
+\Gamma_3\,S(p_2)\gamma_\mu S(p_2-l)\,\Gamma_2\,S(p_1-l)\gamma^\mu S(p_1)\,\Gamma_1\nonumber\\
&+\gamma_\mu S(t-l)\,\Gamma_3\,S(p_2-l)\,\Gamma_2\,S(p_1-l)\gamma^\mu S(p_1)\,\Gamma_1
+\Gamma_3\,S(p_2)\gamma_\mu S(p_2-l)\,\Gamma_2\,S(p_1-l)\,\Gamma_1\,S(t-l)\gamma^\mu\nonumber\\
&+\gamma_\mu S(t-l)\,\Gamma_3\,S(p_2-l)\gamma^\mu S(p_2)\,\Gamma_2\,S(p_1)\,\Gamma_1
+\Gamma_3\,S(p_2)\,\Gamma_2\,S(p_1)\gamma_\mu S(p_1-l)\,\Gamma_1\,S(t-l)\gamma^\mu\nonumber\\
&+\Gamma_3\,S(p_2)\gamma_\mu S(p_2-l)\gamma^\mu S(p_2)\,\Gamma_2\,S(p_1)\,\Gamma_1
+\Gamma_3\,S(p_2)\,\Gamma_2\,S(p_1)\gamma_\mu S(p_1-l)\gamma^\mu S(p_1)\,\Gamma_1\Bigr]\,\frac{\gamma^0+1}4\Bigr\}.
\label{eq:202}
\end{align}
\end{widetext}
The first four terms are those of Eq.~(\ref{eq:7}) with one more vertex, the fifth and the sixth are the radiative corrections to the outer vertices, and the last two are the self-energy insertions in the internal lines. The counterterms are defined with
\begin{align}
\mathcal C[T]&=\Tr\Bigl\{\Bigl[\Gamma_3\,S(p_2)^2\,\Gamma_2\,S(p_1)\,\Gamma_1\nonumber\\
&\quad+\Gamma_3\,S(p_2)\,\Gamma_2\,S(p_1)^2\,\Gamma_1\nonumber\\
&\quad+\Gamma_3\,S(p_2)\,\Gamma_2\,S(p_1)\,\Gamma_1\Bigr]\,\frac{\gamma^0+1}4\Bigr\},
\label{eq:203}
\end{align}
where the first two terms are the mass counterterm in the internal lines, and the third, which is the string of Eq.~(\ref{eq:201}) itself, is the wave-function renormalization, which replaces the reducible terms of Eq.~(\ref{eq:6}).

\emph{Loop integrals.} With the above definitions,
\begin{align}
\mathcal J_{\mathcal R}&=\int_s\!\frac{d^Dk_A}{i\pi^{D/2}}\frac{d^Dk_B}{i\pi^{D/2}}\int\!\frac{d^Dl}{i\pi^{D/2}}\,\delta\big(t\cdot(k_A+k_B)\big)\nonumber\\
&\quad\times\frac{W_{ij}(k_A,k_B)}{k_A^2\,k_B^2\,k_C^2\,l^2}\,\sum_{a=1}^3\mathcal R\big[T_a^{ij}\big],\nonumber\\
\mathcal J_{\mathcal C}&=\int_s\!\frac{d^Dk_A}{i\pi^{D/2}}\frac{d^Dk_B}{i\pi^{D/2}}\,\delta\big(t\cdot(k_A+k_B)\big)\nonumber\\
&\quad\times\frac{W_{ij}(k_A,k_B)}{k_A^2\,k_B^2\,k_C^2}\,\sum_{a=1}^3\mathcal C\big[T_a^{ij}\big],
\label{eq:204}
\end{align}
where $k_C=-k_A-k_B$, the squares are those of four-vectors, $k^2=(k^0)^2-\vec k^{\,2}+i0$, and the traces are evaluated in $D$ dimensions. The integrals $\mathcal J_{\mathcal R}$ and $\mathcal J_{\mathcal C}$ are defined with the measure $d^Dl/(i\pi^{D/2})$ and without the coupling constants. In the same normalization the loop integral of the mass counterterm is
\begin{align}
\delta m'&=\int\!\frac{d^Dl}{i\pi^{D/2}}\,\frac1{l^2}\,\Tr\Bigl[\gamma_\mu S(t-l)\gamma^\mu\,\frac{\gamma^0+1}4\Bigr]\nonumber\\
&=\Gamma(\eps)\,\frac{3-2\eps}{1-2\eps}.
\label{eq:205}
\end{align}
The on-shell mass counterterm $\delta m$ itself contains in addition the coupling constant $e^2=4\pi\alpha$ and the factor $\pi^{D/2}/(2\pi)^D$ of the measure $d^Dl/[(2\pi)^D\,i]$, and it gives also the wave-function renormalization constant,
\begin{align}
\delta m&=\alpha\,(4\pi)^{\eps-1}\,\delta m',\nonumber\\
Z_2-1&=-\delta m.
\label{eq:206}
\end{align}
Since all coupling constants and the factors of the measures are collected in one prefactor, which is common to $\mathcal J_{\mathcal R}$ and $\mathcal J_{\mathcal C}$, Eq.~(\ref{eq:208}), the counterterms enter $\mathcal Y$ through $\delta m'$ and not through $\delta m$: the mass counterterm, $\Sigma_{\rm rad}\to\Sigma_{\rm rad}-\delta m$ in the internal lines, and the factor $Z_2-1$ of the wave-function renormalization are both given by $-\delta m'\,\mathcal J_{\mathcal C}$.

\emph{Normalization.} The coupling constants and the factors of $2\pi$ are collected as follows. The three exchanged photons give $(4\pi Z\alpha)^3$ and the radiative one $4\pi\alpha$; each of the four photons is divided by $C_\eps$ and the result is multiplied by $C_\eps$ (Sec.~\ref{sec:4A}), which gives $C_\eps^{-3}$; Eq.~(\ref{eq:2}) gives $i/M$, Eq.~(\ref{eq:5}) gives $1/i$, and the measures of Eq.~(\ref{eq:199}) and of the radiative loop give $2\pi/(2\pi)^{3D}$. With $C_\eps=(4\pi)^\eps\Gamma(1+\eps)$,
\begin{equation}
\frac{(4\pi)^4}{C_\eps^3}\,\frac{2\pi\,\pi^{3D/2}}{(2\pi)^{3D}}\,i^3=-\frac{i\,\Gamma(1+\eps)^{-3}}{8\pi},
\label{eq:207}
\end{equation}
where $i^3$ comes from the three measures of Eq.~(\ref{eq:204}), and therefore
\begin{equation}
\mathcal Y=-\frac{i\,\Gamma(1+\eps)^{-3}}{8\pi}\,\big(\mathcal J_{\mathcal R}-\delta m'\,\mathcal J_{\mathcal C}\big).
\label{eq:208}
\end{equation}

\emph{Reduction to master integrals.} After the traces, $\mathcal J_{\mathcal R}$ and $\mathcal J_{\mathcal C}$ are linear combinations of scalar integrals
\begin{align}
J(\nu_1,\dots,\nu_{12})&=\int_s\!\frac{d^Dk_A}{i\pi^{D/2}}\frac{d^Dk_B}{i\pi^{D/2}}\int\!\frac{d^Dl}{i\pi^{D/2}}\nonumber\\
&\quad\times\delta\big(t\cdot(k_A+k_B)\big)\prod_{n=1}^{12}\frac1{D_n^{\nu_n}},
\label{eq:209}
\end{align}
with the denominators
\begin{align}
D_1&=k_A^2,\nonumber\\
D_2&=k_B^2,\nonumber\\
D_3&=(k_A+k_B)^2,\nonumber\\
D_4&=l^2,\nonumber\\
D_5&=(t+k_A)^2-1,\nonumber\\
D_6&=(t+k_A+k_B)^2-1,\nonumber\\
D_7&=(t-l)^2-1,\nonumber\\
D_8&=(t+k_A-l)^2-1,\nonumber\\
D_9&=(t+k_A+k_B-l)^2-1,\nonumber\\
D_{10}&=t\cdot k_A,\nonumber\\
D_{11}&=t\cdot k_B,\nonumber\\
D_{12}&=t\cdot(k_A+k_B),
\label{eq:210}
\end{align}
to which all terms of Eq.~(\ref{eq:204}) are brought by relabelling of the integration momenta; $D_{10}$ and $D_{11}$ are the static denominators of $W_{ij}$, Eq.~(\ref{eq:198}). The integrals are reduced by integration by parts~\cite{laporta}, with our own reducer over finite fields, and selected families are checked with Kira~\cite{kira}, to master integrals $J_j$ with coefficients $c_j(\eps)$ which are rational functions of $\eps$,
\begin{align}
2\,\mathcal J_{\mathcal R}&=\sum_jc_j^{\mathcal R}(\eps)\,J_j,\nonumber\\
2\,\mathcal J_{\mathcal C}&=\sum_jc_j^{\mathcal C}(\eps)\,J_j,
\label{eq:211}
\end{align}
where the factor $2$ is that of the six orderings. Each master integral is calculated from its parametric representation,
\begin{align}
J_j&=\frac{(-1)^{N_\nu}}{i\sqrt\pi}\,P_j,\nonumber\\
N_\nu&=\sum_n\nu_n,
\label{eq:212}
\end{align}
where $P_j$ is the integral over the Feynman parameters, Eq.~(\ref{eq:217}). In terms of
\begin{align}
S_{\mathcal R}&=\sum_jc_j^{\mathcal R}(\eps)\,(-1)^{N_\nu}P_j=2\,i\sqrt\pi\,\mathcal J_{\mathcal R},\nonumber\\
S_{\mathcal C}&=\sum_jc_j^{\mathcal C}(\eps)\,(-1)^{N_\nu}P_j=2\,i\sqrt\pi\,\mathcal J_{\mathcal C},
\label{eq:213}
\end{align}
Eq.~(\ref{eq:208}) takes the form
\begin{equation}
\mathcal Y=-\frac{\Gamma(1+\eps)^{-3}}{16\,\pi^{3/2}}\big(S_{\mathcal R}-\delta m'\,S_{\mathcal C}\big) .
\label{eq:214}
\end{equation}
According to Eq.~(\ref{eq:272}) with $n=1$, every master integral with a static denominator is the sum of two terms,
\begin{equation}
P_j=P_{j+}-\sqrt\pi\,P_{j\delta},
\label{eq:215}
\end{equation}
where $P_{j+}$ is defined by Eqs.~(\ref{eq:209}) and (\ref{eq:212}) with $1/(t\cdot k_A+i0)$, and $P_{j\delta}=(-1)^{N_\nu}\pi\,J_{j\delta}$ with $J_{j\delta}$ defined by Eq.~(\ref{eq:209}) with $1/(t\cdot k_A)$ replaced by $\delta(t\cdot k_A)$. In $P_{j\delta}$ the two delta functions, $\delta(t\cdot k_A)$ and $\delta(t\cdot(k_A+k_B))$, set the energy of both exchanged photons to zero, $\omega'=0$. This term is the contribution of the pole at $\omega'=0$ in the region in which the momenta $\vec k_1$ and $\vec k_2$ of the exchanged photons and the four-momentum $l$ of the radiative photon are of the order of the electron mass. The sum of these terms, the pole contribution to $\mathcal Y$, is
\begin{align}
\mathcal Y_{\rm pole}&=-\frac{17}{240\,\eps^2}+\Big(\frac{2617}{3600}+\frac{16}{15}\ln2\Big)\frac1\eps\nonumber\\
&\quad-\frac{33441}{18000}+\frac{2152}{225}\ln2-\frac{32}5\ln^22\nonumber\\
&\quad+\frac{133}{360}\pi^2-\frac32\,\zeta(3)+O(\eps).
\label{eq:216}
\end{align}

\emph{Master integrals.} The parametric integral $P_j$ of every master integral $J_j$, Eq.~(\ref{eq:212}), has the form
\begin{equation}
P_j=\Gamma(g)\int\delta\Big(1-\sum_ix_i\Big)\,U^a\,B^b\,A^c,
\label{eq:217}
\end{equation}
with polynomials $U$, $A$, $B$ in the Feynman parameters $x_i$ of the denominators, and with exponents $a$, $b$, $c$, $g$ which depend on the master integral. We give two examples, in which the static denominators $D_{10}$ and $D_{11}$ are absent, so that $P_j=P_{j+}$. The first one is the master integral with the denominators $D_1$, $D_2$, $D_7$, and $D_9$ of Eq.~(\ref{eq:210}),
\begin{align}
J_1&=\int_s\!\frac{d^Dk_A}{i\pi^{D/2}}\frac{d^Dk_B}{i\pi^{D/2}}\int\!\frac{d^Dl}{i\pi^{D/2}}\,\delta\big(t\cdot(k_A+k_B)\big)\nonumber\\
&\quad\times\frac1{k_A^2\,k_B^2\,[(t-l)^2-1]\,[(t+k_A+k_B-l)^2-1]}.
\label{eq:218}
\end{align}
Its polynomials are $U=rs$, $A=r^2s$, $B=x_1x_4\,s+x_2x_3\,r$ with $r=x_1+x_4$, $s=x_2+x_3$,
and the exponents are $a=-2+3\eps$, $b=-\frac32+\eps$, $c=\frac32-3\eps$, $g=-\frac32+3\eps$. The Cheng--Wu theorem allows one to set $s=1$, and with $x_2=v$, $x_1=\rho\,t$, $x_4=\rho\,(1-t)$
all integrals are Beta functions,
\begin{align}
P_1&=\Gamma\big(-\tfrac32+3\eps\big)\,B\big(\tfrac32-2\eps,\eps\big)\,B\big(-\tfrac12+2\eps,-\tfrac12+2\eps\big)\nonumber\\
&\quad\times B(1-\eps,1-\eps)=-\frac{64}3\,\pi^{3/2}+O(\eps).
\label{eq:219}
\end{align}
Other master integrals are obtained from one-fold Mellin--Barnes representations~\cite{smirnovMB,tausk}. An example is the master integral with the three electron propagators $D_5$, $D_8$, and $D_9$,
\begin{align}
J_2&=\int_s\!\frac{d^Dk_A}{i\pi^{D/2}}\frac{d^Dk_B}{i\pi^{D/2}}\int\!\frac{d^Dl}{i\pi^{D/2}}\,\delta\big(t\cdot(k_A+k_B)\big)\nonumber\\
&\quad\times\frac1{[(t+k_A)^2-1]\,[(t+k_A-l)^2-1]}\nonumber\\
&\quad\times\frac1{(t+k_A+k_B-l)^2-1},
\label{eq:220}
\end{align}
for which $U=x_1x_2+x_1x_3+x_2x_3$, $A=(x_1+x_2)(x_1+x_3)(x_2+x_3)$, and $B=x_1x_2x_3$. With $x_3=1$ one has $A=(x_1+x_2)(1+U)$, and the Mellin--Barnes representation of the power of $1+U$ gives
\begin{align}
P_2&=\int\!\frac{dz}{2\pi i}\,\Gamma(-z)\,\Gamma\big(z-\tfrac52+3\eps\big)\,\Gamma\big(z-\tfrac32+2\eps\big)\nonumber\\
&\quad\times\frac{\Gamma(\frac92-5\eps-2z)\,\Gamma(1-\eps-z)^2}{\Gamma(3-3\eps-z)\,\Gamma(2-2\eps-2z)},
\label{eq:221}
\end{align}
whose term of order $\eps^0$ is $-27.130\,365\,723\,939\,316$. The remaining master integrals are calculated by sector decomposition~\cite{psd}.

\emph{Result.} The coefficients $c_j(\eps)$ have poles up to $\eps^{-3}$, so that $S_{\mathcal R}$ has formal poles up to $\eps^{-4}$; their cancellation is verified analytically for $\eps^{-4}$ and $\eps^{-3}$. The result is
\begin{align}
\mathcal Y&=\frac2{9\,\eps^2}-\frac{383}{1080\,\eps}+c_{\rm se}+O(\eps),\nonumber\\
c_{\rm se}&=-0.863\,163\,214\,008\,078,
\label{eq:222}
\end{align}
and expanding the factor $(p_A/\Za)^4$ of Eq.~(\ref{eq:196}) with Eq.~(\ref{eq:32}) for $\tau=4$,
\begin{align}
E_Y&=\alpha(Z\alpha)^6\frac{m^2}M\ev{\dd}\Big[c_{\rm se}+\frac2{9\,\eps^2}\nonumber\\
&\quad+\Big(-\frac{383}{1080}+\frac89\lnz\Big)\frac1\eps\nonumber\\
&\quad+\frac{16}9\ln^2(Z\alpha)^{-2}-\frac{863}{270}\lnz\Big].
\label{eq:223}
\end{align}

\subsection{Sum of the regions}\label{sec:5F}
The five parts, Eqs.~(\ref{eq:169}), (\ref{eq:182}), (\ref{eq:187}), (\ref{eq:195}), and (\ref{eq:223}), are written in terms of the same operators, and, as in Sec.~\ref{sec:4E}, the poles cancel separately in the coefficient of each of them: the coefficient of $\frac1\eps$ vanishes in the sum for each of the operators, and so does the coefficient of $\ev{\dd}/\eps^2$. The sum of the five parts, without any transformation of the operators, is
\begin{widetext}
\begin{align}
E^{(7)}_{\rm serec}=\alpha(Z\alpha)^6\frac{m^2}M\Bigl\{&-8\Bigl(\lnz+\frac23-\ln2\Bigr)\,2\ev{\psi|\dd|\delta\phi}
+\frac{10}3\Bigl(\lnz-\frac{47}{120}-\ln2\Bigr)E\ev{\dd}\nonumber\\
&+\frac43\Bigl(\lnz+\frac56-\ln2\Bigr)\frac\pi{C_\eps}\Big\la\dd\,\frac1{(E-H)'}\,\dd\Big\ra
-\frac2\pi\Bigl(\lnz+\frac{145}{288}-\frac56\ln2\Bigr)\ev{r^{-4}}_\eps\nonumber\\
&+\frac1{3\pi}\Bigl(\lnz+\frac{31}{48}-\ln2\Bigr)\la p^i\,4\pi\delta_\perp^{ij}(r)\,p^j\ra\nonumber\\
&+\frac83\Bigl(\lnz+\frac56-\ln2\Bigr)\Big\la H_B\,\frac1{(E-H)'}\,\dd\Big\ra\nonumber\\
&-\frac{11}3\Bigl(\lnz+\frac{103}{264}-\ln2\Bigr)\ev{\vp\,\dd\,\vp}-\Bigl(\lnz+\frac23-\ln2\Bigr)\,i\ev{\sigma^{ij}\,p^i\,\dd\,p^j}\nonumber\\
&+\frac5{8\pi}\,E\,\Bigl\langle \frac{\sigma^{ij}L^{ij}}{r^3}\Bigr\rangle+\frac7{16\pi}\Bigl\langle \frac{\sigma^{ij}L^{ij}}{r^4}\Bigr\rangle\nonumber\\
&+\frac2\pi\Bigl[-5\Big\la H_{\rm so}\,\frac1{(E-H)'}\,H_k\Big\ra-2\Big\la H_{\rm so}\,\frac1{(E-H)'}\,H_{\rm so}\Big\ra+\Big\la H_{\rm so}\,\frac1{(E-H)'}\,H_B\Big\ra\Bigr]\nonumber\\
&+\ev{\dd}\Bigl[-\Bigl(\frac{11}3\lnz+\frac{35}{18}-3\ln2\Bigr)\frac1\eps+\frac{11}3\ln^2(Z\alpha)^{-2}\nonumber\\
&\qquad+\Bigl(\frac{65}9-16\ln2\Bigr)\lnz-\frac{2119}{16200}+\frac{262}{15}\ln2-3\ln^22+\frac{23}{18}\pi^2-\frac{15}2\zeta(3)+c_{\rm se}\Bigr]\nonumber\\
&-\frac2{3\pi}\Bigl\langle \frac{\ln r+\gamma_E}{r^4}\Bigr\rangle+\frac{\mathcal L_{\rm se}}{\pi n^3}\Bigr\}.
\label{eq:224}
\end{align}
\end{widetext}
The remaining pole of $\ev{\dd}$ cancels against the poles of the operators, Eqs.~(\ref{eq:A14}), (\ref{eq:74}), and (\ref{eq:170}). Two of the operators are not independent: for an arbitrary state
\begin{align}
\la p^i\,4\pi\delta_\perp^{ij}(r)\,p^j\ra&=4\pi E\ev{\dd}+2\pi\ev{\vp\,\dd\,\vp}\nonumber\\
&\quad-\ev{r^{-4}}_\eps,\nonumber\\
\Big\la H_B\,\frac1{(E-H)'}\,\dd\Big\ra&=(1-\eps)\Bigl[4\ev{\psi|\dd|\delta\phi}\nonumber\\
&\quad-\frac{4\,(1-\eps)}{1+2\eps}\,E\ev{\dd}\Bigr].
\label{eq:225}
\end{align}
Both relations are exact in $d$ dimensions; for $l>0$ both sides of the second one vanish. They are derived in Appendix~\ref{sec:C}. The symmetric matrix element is obtained there from the Coulomb Green function at the origin; for $nS$ states
\begin{align}
&\frac\pi{C_\eps}\Big\la\dd\,\frac1{(E-H)'}\,\dd\Big\ra=-\frac{\ev{\dd}}{4\eps}-2\ev{\psi|\delta^3(r)|\delta\phi'}\nonumber\\
&\qquad+\frac92\,E\ev{\dd}+2\ev{\dd}+O(\eps).
\label{eq:226}
\end{align}
As in Sec.~\ref{sec:4E}, the finite remainders of the $d$-dimensional matrix elements are then replaced by the regularized matrix elements at $d=3$, Eq.~(\ref{eq:141}), and the self-energy radiative recoil correction for an arbitrary state is, in atomic units,
\begin{widetext}
\begin{align}
E^{(7)}_{\rm serec}=\alpha(Z\alpha)^6\frac{m^2}M\Bigl\{&\frac{11}3\ev{\delta^3(r)}\ln^2(Z\alpha)^{-2}+\lnz\Bigl[-\Bigl(\frac{91}9+16\ln2\Bigr)\ev{\delta^3(r)}-8\ev{\psi|\delta^3(r)|\delta\phi'}-\frac7{3\pi}\Bigl\langle \frac1{r^4}\Bigr\rangle\Bigr]\nonumber\\
&+\Bigl(-\frac{142519}{16200}+\frac{482}{15}\ln2-3\ln^22+\frac{23}{18}\pi^2-\frac{15}2\zeta(3)+c_{\rm se}\Bigr)\ev{\delta^3(r)}-\frac{13}3E\ev{\delta^3(r)}\nonumber\\
&+\bigl(8\ln2-4\bigr)\ev{\psi|\delta^3(r)|\delta\phi'}+\frac1\pi\Bigl(2\ln2-\frac{11}9\Bigr)\Bigl\langle \frac1{r^4}\Bigr\rangle-\frac2{3\pi}\Bigl\langle \frac{\ln r+\gamma_E}{r^4}\Bigr\rangle\nonumber\\
&-\Bigl(3\lnz+1-3\ln2\Bigr)\ev{\vp\,\delta^3(r)\,\vp}-\Bigl(\lnz+\frac23-\ln2\Bigr)\,i\ev{\sigma^{ij}\,p^i\,\delta^3(r)\,p^j}\nonumber\\
&+\frac5{8\pi}\,E\,\Bigl\langle \frac{\sigma^{ij}L^{ij}}{r^3}\Bigr\rangle+\frac7{16\pi}\Bigl\langle \frac{\sigma^{ij}L^{ij}}{r^4}\Bigr\rangle\nonumber\\
&+\frac2\pi\Bigl[-5\Big\la H_{\rm so}\,\frac1{(E-H)'}\,H_k\Big\ra-2\Big\la H_{\rm so}\,\frac1{(E-H)'}\,H_{\rm so}\Big\ra+\Big\la H_{\rm so}\,\frac1{(E-H)'}\,H_B\Big\ra\Bigr]+\frac{\mathcal L_{\rm se}}{\pi n^3}\Bigr\},
\label{eq:227}
\end{align}
\end{widetext}
where $c_{\rm se}$ is the constant of Eq.~(\ref{eq:222}), and $\mathcal L_{\rm se}$ the Bethe logarithm of Eq.~(\ref{eq:168}). The term with $\ev{(\ln r+\gamma_E)/r^4}$ comes from the factor $q^{-4\eps}$ of the middle-energy part. The constants $\gamma_E$ and $\ln\pi$ cancel between the parts. The Breit-type operators have been eliminated with Eq.~(\ref{eq:225}). The terms with $\ev{\delta^3(r)}$ and $\ev{\psi|\delta^3(r)|\delta\phi'}$ contribute only for $S$ states, the contact terms with $\vp\,\delta^3(r)\,\vp$ and $\sigma^{ij}p^i\delta^3(r)p^j$ only for $P$ states, and the terms with $\sigma^{ij}r^ip^j$ and with $H_{\rm so}$ for $l>0$; the nonlocal terms with $\ev{r^{-4}}$ and $\ev{(\ln r+\gamma_E)/r^4}$ are present for all states.

\subsection{Nonrecoil limit}\label{sec:5G}
For an infinitely heavy nucleus there is no middle-energy part, because the mixed seagull of Eq.~(\ref{eq:173}) requires the exchange of the transverse photon with the nucleus, and the self-energy correction of order $\alpha(Z\alpha)^6$ is
\begin{equation}
E_{\rm nrec}=E_{L\rm nrec}+E_{H\rm nrec}+E_{P\rm nrec},
\label{eq:228}
\end{equation}
with the parts of Eqs.~(\ref{eq:171}), (\ref{eq:188}), and (\ref{eq:191}). For an arbitrary state, in atomic units,
\begin{widetext}
\begin{align}
E_{\rm nrec}=\alpha(Z\alpha)^6\,m\,\Bigl\{&-\ev{\delta^3(r)}\ln^2(Z\alpha)^{-2}+\lnz\Bigl[\Bigl(\frac{133}{60}+\frac{16}3\ln2\Bigr)\ev{\delta^3(r)}+\frac83\ev{\psi|\delta^3(r)|\delta\phi'}+\frac2{3\pi}\Bigl\langle \frac1{r^4}\Bigr\rangle\nonumber\\
&\qquad-\frac45E\ev{\delta^3(r)}+\frac{11}{15}\ev{\vp\,\delta^3(r)\,\vp}+\frac13\,i\ev{\sigma^{ij}\,p^i\,\delta^3(r)\,p^j}\Bigr]\nonumber\\
&+\Bigl(\frac{5641}{1800}-\frac{422}{45}\ln2+\ln^22-\frac5{18}\pi^2+\frac52\zeta(3)\Bigr)\ev{\delta^3(r)}+\Bigl(\frac{20}9-\frac83\ln2\Bigr)\ev{\psi|\delta^3(r)|\delta\phi'}\nonumber\\
&+\frac2{3\pi}\Bigl(\frac{589}{480}-\ln2\Bigr)\Bigl\langle \frac1{r^4}\Bigr\rangle-\frac45\Bigl(\frac1{80}-\ln2\Bigr)E\ev{\delta^3(r)}
+\frac{11}{15}\Bigl(\frac{779}{1320}-\ln2\Bigr)\ev{\vp\,\delta^3(r)\,\vp}\nonumber\\
&+\frac13\Bigl(\frac{23}{24}-\ln2\Bigr)\,i\ev{\sigma^{ij}\,p^i\,\delta^3(r)\,p^j}
-\frac1{8\pi}\,E\,\Bigl\langle \frac{\sigma^{ij}L^{ij}}{r^3}\Bigr\rangle-\frac1{8\pi}\Bigl\langle \frac{\sigma^{ij}L^{ij}}{r^4}\Bigr\rangle\nonumber\\
&+\frac2\pi\Bigl[\Big\la H_{\rm so}\,\frac1{(E-H)'}\,H_k\Big\ra+\Big\la H_{\rm so}\,\frac1{(E-H)'}\,H_{\rm so}\Big\ra\Bigr]
+\frac{\beta_k+\beta_d+\beta_q+\beta_{qq}+\beta_j+\beta_{\rm so}+\beta_\sigma}{\pi n^3}\Bigr\},
\label{eq:229}
\end{align}
\end{widetext}
with the Bethe logarithms of Eqs.~(\ref{eq:68}) and (\ref{eq:167}). For the $1S$ state, with the matrix elements of Eq.~(\ref{eq:B10}) and the Bethe logarithms of Table~\ref{tab:6},
\begin{align}
E_{\rm nrec}(1S)&=\frac\alpha\pi\,(Z\alpha)^6\,m\,\Big[-\ln^2(Z\alpha)^{-2}\nonumber\\
&\quad+\Big(\frac{28}3\ln2-\frac{21}{20}\Big)\lnz+A_{60}\Big],\nonumber\\
A_{60}&=-\frac{121}{60}-\frac{61}{90}\ln2-3\ln^22-\frac5{18}\pi^2+\frac52\zeta(3)\nonumber\\
&\quad+\beta_k+\beta_d+\beta_q+\beta_{qq}+\beta_j\nonumber\\
&=-30.924\,149\,46,
\label{eq:230}
\end{align}
where the analytic part is $-3.664\,239\,98$ and the sum of the Bethe logarithms is $-27.259\,909\,47$. This agrees with $A_{60}(1S)=-30.924\,149\,46(1)$ of Ref.~\cite{nrqed}. For the $nS$ states with $n=2,\dots,5$ Eq.~(\ref{eq:229}) gives $A_{60}=-31.840\,465\,09$, $-31.702\,500\,8$, $-31.561\,921\,9$, and $-31.455\,392\,7$, in agreement with $-31.840\,465\,09(1)$, $-31.702\,501(1)$, $-31.561\,922(1)$, and $-31.455\,393(1)$ of Ref.~\cite{nrqed}.

\subsection{Explicit results}\label{sec:5H}
The coefficients are defined in Eq.~(\ref{eq:13}), whose first term includes the reduced-mass scaling of the nonrecoil correction,
\begin{equation}
\frac{\mu^3}{m^2}=m\,\Big(1-3\,\frac mM\Big)+O\Big(\frac{m^3}{M^2}\Big),
\label{eq:231}
\end{equation}
so the self-energy contribution to the recoil coefficients is
\begin{align}
E^{(7)}_{\rm serec}+3\,\frac mM\,E_{\rm nrec}&=\frac{\alpha\,(Z\alpha)^6}{\pi\,n^3}\,\frac{m^2}{M}\,\Big[A_{62\mathrm{se}}^\mathrm{rec}\ln^2(Z\alpha)^{-2}\nonumber\\
&\quad+A_{61\mathrm{se}}^\mathrm{rec}\lnz+A_{60\mathrm{se}}^\mathrm{rec}\Big],
\label{eq:232}
\end{align}
with $E^{(7)}_{\rm serec}$ of Eq.~(\ref{eq:227}) and $E_{\rm nrec}$ of Eq.~(\ref{eq:229}). The Bethe logarithms of Eqs.~(\ref{eq:168}) and (\ref{eq:229}) enter $A_{60\mathrm{se}}^\mathrm{rec}$ in the combination
\begin{align}
\mathcal L_{\rm se}^{\rm rec}&=\mathcal L_{\rm se}+3\,(\beta_k+\beta_d+\beta_q+\beta_{qq}+\beta_j+\beta_{\rm so}+\beta_\sigma)\nonumber\\
&=-3\beta_k-2\beta_d-2(\beta_q+\beta_{qq})-2\beta_j\nonumber\\
&\quad+\beta_r+\beta_B+\beta_T-\beta_\sigma.
\label{eq:233}
\end{align}

\emph{$S$ states.} With the matrix elements of Eq.~(\ref{eq:B10}), the logarithmic coefficients $A_{62\mathrm{se}}^\mathrm{rec}$ and $A_{61\mathrm{se}}^\mathrm{rec}$ are those of Eq.~(\ref{eq:14}), because the vacuum polarization does not contribute to them. The double logarithm $A_{62\mathrm{se}}^\mathrm{rec}$ agrees with the term $\frac23\pi(Z\alpha)\ln^2(Z\alpha)^{-2}$ of the radiative recoil correction in Ref.~\cite{CODATA22}. The coefficient of $\ln n$ in $A_{61\mathrm{se}}^\mathrm{rec}$ is $4A_{62\mathrm{se}}^\mathrm{rec}$, which follows from the atomic scale $Z\alpha/n$. The constant is the sum of the Bethe logarithms, the hard constant, and the analytic remainder,
\begin{align}
A_{60\mathrm{se}}^\mathrm{rec}&=\mathcal L_{\rm se}^{\rm rec}+c_{\rm se}-\frac{14789}{2025}+4\ln2+\frac89\pi^2\nonumber\\
&\quad-\frac{11}{30}\,x_n+\frac83\,x_n^2+\frac83\,H_n^{(2)}+\frac{97}{20n}\nonumber\\
&\quad-\frac{8\,x_n}{3n}+\frac{8\,x_n}{9n^2}-\frac1{n^2}\Big(\frac{4349}{5400}+\frac65\ln2\Big),
\label{eq:234}
\end{align}
with $x_n$ and $H_n^{(2)}$ of Eq.~(\ref{eq:145}). The terms with $\ln^22$ and $\zeta(3)$ of $E^{(7)}_{\rm serec}$ and of $E_{\rm nrec}$ cancel in this sum. The numerical values are given in Table~\ref{tab:3}.

\begin{table}[t]
\caption{Self-energy radiative recoil coefficients of Eq.~(\ref{eq:232}); $A_{62\mathrm{se}}^\mathrm{rec}=\frac23$ for $nS$ states and $A_{62\mathrm{se}}^\mathrm{rec}=0$ for $l>0$. The Bethe logarithm $\mathcal L_{\rm se}^{\rm rec}$ is obtained from Eq.~(\ref{eq:233}) with the elementary Bethe logarithms of Tables~\ref{tab:5} and \ref{tab:6}. The uncertainty of $A_{60\mathrm{se}}^\mathrm{rec}$ is that of $\mathcal L_{\rm se}^{\rm rec}$, and does not exceed a few units of the last digit.}
\label{tab:3}
\begin{ruledtabular}
\footnotesize\setlength{\tabcolsep}{0pt}
\begin{tabular}{lD{.}{.}{2.6}D{.}{.}{2.9}D{.}{.}{2.9}D{.}{.}{2.9}}
state & \multicolumn{1}{c}{$A_{61\mathrm{se}}^\mathrm{rec}$} & \multicolumn{1}{c}{$\mathcal L_{\rm se}^{\rm rec}$} & \multicolumn{1}{c}{$A_{60\mathrm{se}}^\mathrm{rec}-\mathcal L_{\rm se}^{\rm rec}$} & \multicolumn{1}{c}{$A_{60\mathrm{se}}^\mathrm{rec}$}\\ \hline
$1S$ & -1.442837 & -5.24862942 & 13.27251660 & 8.02388719\\
$2S$ & -2.161111 & -2.72317552 & 12.51157724 & 9.78840172\\
$3S$ & -2.295920 & -2.27659279 & 12.22866499 & 9.95207220\\
$4S$ & -2.343274 & -2.12221114 & 12.08002558 & 9.95781444\\
$5S$ & -2.365225 & -2.05111077 & 11.98842329 & 9.93731251\\
$6S$ & -2.377157 & -2.01258365 & 11.92633005 & 9.91374640\\ \hline
$2P_{1/2}$ & -0.311111 & 0.340729318 & 0.547472029 & 0.888201346\\
$2P_{3/2}$ & -0.311111 & 0.600746620 & 0.491916473 & 1.092663093\\
$3P_{1/2}$ & -0.360494 & 0.397070334 & 0.706079717 & 1.103150051\\
$3P_{3/2}$ & -0.360494 & 0.690006360 & 0.575292679 & 1.265299039\\
$4P_{1/2}$ & -0.377778 & 0.416185521 & 0.767526497 & 1.183712018\\
$4P_{3/2}$ & -0.377778 & 0.720429051 & 0.602595942 & 1.323024992\\
$5P_{1/2}$ & -0.385778 & 0.424902658 & 0.798758069 & 1.223660727\\
$5P_{3/2}$ & -0.385778 & 0.734340614 & 0.614452513 & 1.348793128\\
$6P_{1/2}$ & -0.390123 & 0.429600174 & 0.817246893 & 1.246847067\\
$6P_{3/2}$ & -0.390123 & 0.741849093 & 0.620487634 & 1.362336727\\ \hline
$3D_{3/2}$ & -0.004938 & -0.004456662 & -0.015985046 & -0.020441708\\
$3D_{5/2}$ & -0.004938 & 0.001539660 & -0.001123935 & 0.000415725\\
$4D_{3/2}$ & -0.005556 & -0.006798206 & -0.013060432 & -0.019858638\\
$4D_{5/2}$ & -0.005556 & 0.000179052 & -0.000687746 & -0.000508694\\
$5D_{3/2}$ & -0.005841 & -0.007942416 & -0.011300105 & -0.019242521\\
$5D_{5/2}$ & -0.005841 & -0.000525803 & -0.000698254 & -0.001224057\\
$6D_{3/2}$ & -0.005996 & -0.008584902 & -0.010119307 & -0.018704209\\
$6D_{5/2}$ & -0.005996 & -0.000933442 & -0.000813751 & -0.001747194\\
\end{tabular}
\end{ruledtabular}
\end{table}

\emph{States with $l>0$.} With the matrix elements of Eqs.~(\ref{eq:B11})--(\ref{eq:B13}), and with the second-order matrix elements of Eq.~(\ref{eq:C17}), for $nP_j$ states $A_{62\mathrm{se}}^\mathrm{rec}=0$, and
\begin{align}
A_{61\mathrm{se}}^\mathrm{rec}&=-\frac25+\frac{16}{45n^2},\nonumber\\
A_{60\mathrm{se}}^\mathrm{rec}&=\mathcal L_{\rm se}^{\rm rec}+\frac{409}{2160}-\frac{53}{120n}-\frac{89}{5400n^2}\nonumber\\
&\quad+\Big(\frac4{15}-\frac8{45n^2}\Big)(H_{n+1}-\ln n)\nonumber\\
&\quad+\Big(\frac8{15}-\frac4{9n^2}\Big)\ln2\nonumber\\
&\quad+s_L\,\Big(-\frac{73}{864}+\frac5{48n}+\frac1{18n^2}\Big),
\label{eq:235}
\end{align}
with $s_L$ of Eq.~(\ref{eq:69}). For $l\ge2$, with
\begin{equation}
\Delta=l(l+1)(2l-1)(2l+1)(2l+3),
\label{eq:236}
\end{equation}
$A_{62\mathrm{se}}^\mathrm{rec}=0$, and
\begin{widetext}
\begin{align}
A_{61\mathrm{se}}^\mathrm{rec}&=-\frac4{3\Delta}\Big[3-\frac{l(l+1)}{n^2}\Big],\nonumber\\
A_{60\mathrm{se}}^\mathrm{rec}&=\mathcal L_{\rm se}^{\rm rec}+\frac1\Delta\Big\{\frac{611}{30}+\frac3{4l}-\frac3{4(l+1)}+\frac2{(2l+1)^2}-\frac1n\Big[\frac{19}4+\frac{19}2\,l-\frac3{2l+1}\Big]+\frac1{n^2}\Big[\frac43-\frac{248}{45}\,l(l+1)\Big]\nonumber\\
&\quad-\frac83\Big[3-\frac{l(l+1)}{n^2}\Big]\big(H_{2l-2}+H_{2l+3}-H_{n+l}+\ln n-\ln2\big)\nonumber\\
&\quad+s_L\Big[-\frac3{4l^2}+\frac7{4l}-\frac3{4(l+1)^2}-\frac7{4(l+1)}+\frac4{(2l+1)^2}\nonumber\\
&\qquad+\frac1n\Big(\frac32+3l-\frac9{4l}-\frac9{4(l+1)}+\frac6{2l+1}\Big)+\frac{3-4\,l(l+1)}{4n^2}\Big]\Big\}.
\label{eq:237}
\end{align}
\end{widetext}
The logarithmic coefficient $A_{61\mathrm{se}}^\mathrm{rec}$ does not depend on $j$ for any $l>0$. The values of $A_{61\mathrm{se}}^\mathrm{rec}$, $\mathcal L_{\rm se}^{\rm rec}$, and $A_{60\mathrm{se}}^\mathrm{rec}$ for the lowest states are given in Table~\ref{tab:3}.

\emph{Checks.} For $l>0$ the result agrees with the term of the first order in the mass ratio of the general formulas of Ref.~\cite{pp_twobody}, and in the limit of the infinite nuclear mass with Ref.~\cite{nrqed}. In the nonrecoil limit the same construction reproduces $A_{61}(nS)=4H_n-4\ln n+\frac{28}3\ln2-\frac{601}{180}-\frac{77}{45n^2}$, $A_{61}(2P_{1/2})=\frac{103}{180}$ and $A_{61}(2P_{3/2})=\frac{29}{90}$.

\section{Vacuum polarization}\label{sec:6}
To first order in $\alpha$ the vacuum polarization changes the photon propagator by
\begin{align}
-\frac{\bar\omega(k^2)}{k^2}&=\frac\alpha\pi\int_4^\infty\!d(\lambda^2)\,\frac{u(\lambda^2)}{\lambda^2}\,\frac1{k^2-\lambda^2},\nonumber\\
u(\lambda^2)&=\frac13\sqrt{1-\frac4{\lambda^2}}\,\Big(1+\frac2{\lambda^2}\Big),
\label{eq:238}
\end{align}
which is a superposition of massive photons with the mass $\lambda$, where $m=1$ as in Sec.~\ref{sec:5}. The recoil correction is linear in the photon propagator, so it is calculated for a single massive photon,
as a function of $\lambda$, and then integrated with the dispersive weight,
\begin{align}
E^{(7)}_{\rm vprec}&=\frac\alpha\pi\,\big[E_\lambda\big]_{\rm vp},\nonumber\\
[F]_{\rm vp}&=-\int_4^\infty\!d(\lambda^2)\,\frac{u(\lambda^2)}{\lambda^2}\,F(\lambda),
\label{eq:239}
\end{align}
so that, for example,
\begin{align}
[\lambda^{-2}]_{\rm vp}&=-\frac1{15},\nonumber\\
[\lambda^{-4}]_{\rm vp}&=-\frac1{140},\nonumber\\
[\lambda^{-2}\ln\lambda]_{\rm vp}&=-\frac{77}{900}.
\label{eq:240}
\end{align}
In Eq.~(\ref{eq:2}) the vacuum polarization enters the exchanged photons and the Coulomb potential,
\begin{align}
E^{(7)}_{\rm vprec}&=\frac iM\int_s\frac{d\omega}{2\pi}\Big[2\,\big\la D_{T{\rm vp}}^j\,S_F\,D_T^j\big\ra\nonumber\\
&\quad+2\,\big\la\gamma^0V_{\rm vp}\,S_F'(E_D)\,D_T^j\,S_F\,D_T^j\big\ra\nonumber\\
&\quad+\big\la D_T^j\,S_F\,\gamma^0\big(V_{\rm vp}-\la V_{\rm vp}\ra\big)\,S_F\,D_T^j\big\ra\Big],
\label{eq:241}
\end{align}
where $S_F\equiv S_F(E_D+\omega)$, $D_{T{\rm vp}}=-\bar\omega\,D_T$, and $V_{\rm vp}$ is the Uehling potential. The correction is divided into three parts. At the pole $\omega=0$ the two photons of Eq.~(\ref{eq:2}) are instantaneous and give the kinetic energy of the nucleus and the Breit interaction. For small $\omega$ the propagator of the massive photon in the temporal gauge is
\begin{align}
&\frac1{\omega^2-k^2-\lambda^2}\Big(\delta^{ij}-\frac{k^ik^j}{\omega^2}\Big)\nonumber\\
&=\frac1{\omega^2-k^2-\lambda^2}\Big(\delta^{ij}-\frac{k^ik^j}{k^2+\lambda^2}\Big)
+\frac{k^ik^j}{(k^2+\lambda^2)\,\omega^2}.
\label{eq:242}
\end{align}
The second term corresponds to the potential $4\pi Z\alpha/(k^2+\lambda^2)$, and the first one at $\omega=0$ is the Breit interaction with the massive photon. The part M is this pole contribution with the atomic momenta of the exchanged photons, $k\sim mZ\alpha$. The part P is the hard part of the nonrecoil limit with the reduced-mass scaling of the wave function at the origin, as in Sec.~\ref{sec:5D}. The part H is the hard three-photon exchange, with $k\sim m$. Therefore
\begin{align}
E_\lambda&=E_M+E_P+E_H,\nonumber\\
E^{(7)}_{\rm vprec}&=\frac\alpha\pi\,\big([E_M]_{\rm vp}+[E_P]_{\rm vp}+[E_H]_{\rm vp}\big),
\label{eq:243}
\end{align}
where $E_M$, $E_P$, and $E_H$ are these parts for a single massive photon.

\emph{Part M.} For $k\ll\lambda$ the massive photon gives the local potential
\begin{equation}
\delta V=\frac{4\pi Z\alpha}{\lambda^2}\,\dd+\frac{4\pi Z\alpha}{\lambda^4}\,\nabla^2\dd,
\label{eq:244}
\end{equation}
whose first term is $\frac23\,r_\lambda^2\,\pi Z\alpha\,\dd$ with $r_\lambda^2=6/\lambda^2$ the mean square radius of the monopole. The correction is obtained from the Breit--Pauli Hamiltonian of the two-body system with the potential $V+\delta V$, and it consists of three contributions. The first one comes from the terms of the nonrecoil limit, namely $\delta V$ in second order with $H^{(4)}$ of Eq.~(\ref{eq:37}) and the Darwin and spin--orbit terms with $\delta V$, in which the nonrelativistic Hamiltonian has the reduced mass. Under the dilatation of Sec.~\ref{sec:5A} the term with $H_k$ scales as $\mu^{6/(1+2\eps)}$, and the remaining ones as $\mu^{(5-2\eps)/(1+2\eps)}$. The second contribution is the Breit interaction with the massless photon in second order with $\delta V$. The third one is due to the massive photon. For $k\ll\lambda$ the term with $k^ik^j/(k^2+\lambda^2)$ of Eq.~(\ref{eq:242}) is negligible, and the Breit interaction with the massive photon is
\begin{equation}
H_{B\lambda}=\frac{\pi Z\alpha}{M\lambda^2}\,\big(p^2\,\dd+\dd\,p^2+2\,p^i\,\dd\,p^i\big),
\label{eq:245}
\end{equation}
which is accompanied by the spin--orbit interaction of $\delta V$ due to the motion of the nucleus, equal to $2/M$ times that of the nonrecoil limit. For an arbitrary state
\begin{align}
E_M&=\frac{m^2}M(Z\alpha)^6\Big\{\frac{4\pi}{\lambda^2}\Big[-3\cdot2\ev{\psi|\dd|\delta\phi}\nonumber\\
&\quad+\Big(4-3E-\frac92\lnz\Big)\ev{\dd}\nonumber\\
&\quad-\frac34\ev{\vp\,\dd\,\vp}-\frac34\,i\ev{\sigma^{ij}\,p^i\,\dd\,p^j}\Big]\nonumber\\
&\quad+\frac{40\pi}{\lambda^4}\Big[2E\ev{\dd}-\ev{\vp\,\dd\,\vp}\Big]\Big\},
\label{eq:246}
\end{align}
where the expectation values are in atomic units in $d$ dimensions, as in Eq.~(\ref{eq:79}), with the pole of $2\ev{\psi|\dd|\delta\phi}$ of Eq.~(\ref{eq:A14}), and the logarithm follows from this pole with $\tau=6$ in Eq.~(\ref{eq:31}). After the integration with the dispersive weight
\begin{align}
\frac{\alpha}{\pi}\,[E_M]_\mathrm{vp}&=\alpha(Z\alpha)^6\frac{m^2}M\Big\{\frac45\,2\ev{\psi|\dd|\delta\phi}\nonumber\\
&\quad+\Big(\frac65\lnz-\frac{16}{15}\Big)\ev{\dd}+\frac8{35}E\ev{\dd}\nonumber\\
&\quad+\frac{17}{35}\ev{\vp\,\dd\,\vp}+\frac15\,i\ev{\sigma^{ij}\,p^i\,\dd\,p^j}\Big\}.
\label{eq:247}
\end{align}
In the nonrecoil limit the Breit interaction is absent. The potential of Eq.~(\ref{eq:244}) enters in the first order together with the Breit--Pauli Hamiltonian $H^{(4)}$ of Eq.~(\ref{eq:153}) at $M=\infty$, so that
\begin{align}
E_{M\rm nrec}&=m\,(Z\alpha)^6\Big\{\frac{4\pi}{\lambda^2}\Big[2\ev{\psi|\dd|\delta\phi}\nonumber\\
&\quad+\frac32\lnz\ev{\dd}+\frac14\ev{\vp\,\dd\,\vp}\nonumber\\
&\quad+\frac14\,i\ev{\sigma^{ij}\,p^i\,\dd\,p^j}\Big]\nonumber\\
&\quad+\frac{40\pi}{\lambda^4}\Big[-\frac25E\ev{\dd}+\frac15\ev{\vp\,\dd\,\vp}\Big]\Big\}.
\label{eq:248}
\end{align}

\emph{Part P.} Here the momenta of all three exchanged photons are of the order of $\lambda\sim m$, and the wave function is replaced by its value at the origin. 
In the nonrecoil limit
\begin{align}
E_{P\rm nrec}&=m\,(Z\alpha)^6\,\pi\ev{\dd}\Bigl(\frac{p_A}{\Za}\Bigr)^{\!4}\nonumber\\
&\quad\times\Big[\frac1{\lambda^2}\Bigl(-\frac1\eps-3+4\ln\lambda\Bigr)+\frac{40}{\lambda^4}\Big].
\label{eq:249}
\end{align}
Expanding in $\eps$
\begin{align}
E_{P\rm nrec}&=m\,(Z\alpha)^6\,\pi\ev{\dd}\Big[-\frac1{\lambda^2}\Bigl(\frac1\eps+4\lnz\Bigr)\nonumber\\
&\quad-\frac3{\lambda^2}+\frac4{\lambda^2}\ln\lambda+\frac{40}{\lambda^4}\Big].
\label{eq:250}
\end{align}
The part $E_P$ comes from the reduced-mass scaling of $\ev{\dd}$, Eq.~(\ref{eq:193}),
\begin{align}
E_{P}&=-\frac{m^2}{M}\,(Z\alpha)^6\,\pi\ev{\dd}\Bigl(\frac{p_A}{\Za}\Bigr)^{\!4}\,\frac{3-2\,\eps}{1+2\,\eps}\nonumber\\
&\quad\times\Big[\frac1{\lambda^2}\Bigl(-\frac1\eps-3+4\ln\lambda\Bigr)+\frac{40}{\lambda^4}\Big].
\label{eq:251}
\end{align}
Expanding in $\eps$
\begin{align}
E_{P}&=\frac{m^2}M(Z\alpha)^6\,\pi\ev{\dd}\Big[\frac3{\lambda^2}\Bigl(\frac1\eps+4\lnz\Bigr)\nonumber\\
&\quad+\frac1{\lambda^2}-\frac{12}{\lambda^2}\ln\lambda-\frac{120}{\lambda^4}\Big],
\label{eq:252}
\end{align}
and after the integration with the dispersive weight
\begin{align}
\frac{\alpha}{\pi}\,[E_P]_\mathrm{vp}&=\alpha(Z\alpha)^6\frac{m^2}M\ev{\dd}\Big[-\frac1{5\,\eps}-\frac45\lnz\nonumber\\
&\quad+\frac{318}{175}\Big].
\label{eq:253}
\end{align}

\emph{Part H.} Here all momenta and the photon energy are of the order of the electron mass, $k\sim\omega\sim m$. The wave function is replaced by its value at the origin, and Eq.~(\ref{eq:241}) becomes the forward three-photon exchange amplitude of the electron at rest, with the two photons of Eq.~(\ref{eq:2}) and one Coulomb photon, and with the vacuum polarization in one of the three photons. According to Eq.~(\ref{eq:272}), it is the sum of the pole contribution and of the integral with $\omega+i0$. 
Correspondingly,
\begin{equation}
E_H=E_{\rm HP}+E_{\rm HN}.
\label{eq:254}
\end{equation}
The pole contribution $E_{\rm HP}$ therefore requires the integrand only at small $\omega$. It is expanded in $\omega$ at fixed momenta $k\sim m$ up to $\omega^3$, since the poles are of order up to four, and all propagators become static: the electron propagators between the vertices are massless, and the photon propagators are $-1/k^2$ and $-1/(k^2+\lambda^2)$. The momentum integrals are then two-loop single-scale integrals with one massive line, given by $\Gamma$ functions with the powers $\lambda^{2d-8}$ and $\lambda^{2d-10}$. The pole contribution is finite,
\begin{equation}
E_{\rm HP}=\frac{m^2}M(Z\alpha)^6\,\pi\ev{\dd}\Big[\frac4{\lambda^2}-\frac{80}{\lambda^4}\Big],
\label{eq:255}
\end{equation}
and 
\begin{equation}
\frac{\alpha}{\pi}\,[E_{\rm HP}]_{\rm vp}=\alpha(Z\alpha)^6\frac{m^2}M\ev{\dd}\,\frac{32}{105}.
\label{eq:256}
\end{equation}
The first term is due to the Breit interaction with the massive photon, and the second one to the kinetic energy of the nucleus in the two propagators of the nonrelativistic electron. The non-pole part 
\begin{equation}
E_{\rm HN}=-\frac{m^2}M(Z\alpha)^6\,\pi\ev{\dd}\,f_H(\lambda),
\label{eq:257}
\end{equation}
where $f_H(\lambda)$ is the amplitude of this region for the photon of mass $\lambda$, and
\begin{align}
c_{\rm vp}&=\int_4^\infty\!d(\lambda^2)\,\frac{u(\lambda^2)}{\lambda^2}\,f_H(\lambda)\nonumber\\
&=\frac{41749}{15120}+\frac{1573}{630}\ln2+\frac{\pi^2}9-\frac83\ln^2\varphi+\frac{8\sqrt5}9\ln\varphi\nonumber\\
&\quad-\frac{45239}{14700}\,e_0-\frac{53213}{11340\,e_0}+\frac{16}3\,e_1\nonumber\\
&=2.019\,046\,921\,386\ldots,
\label{eq:258}
\end{align}
where $\varphi=(1+\sqrt5)/2$ is the golden ratio, and
\begin{align}
e_0&=\frac{\Gamma(\frac38)\,\Gamma(\frac98)}{\Gamma(\frac58)\,\Gamma(\frac78)}=1.428\,125\,286\ldots,\nonumber\\
e_1&=\frac2\pi\int_0^1\!dq\,\frac{K(q^2)}{1+q}\,\arctan\sqrt{\frac{2q}{1-q}}\nonumber\\
&=0.707\,330\,975\ldots,
\label{eq:259}
\end{align}
are the constants introduced in Ref.~\cite{krachkov23}, with the complete elliptic integral of the first kind
$K(q^2)=\int_0^{\pi/2}d\theta\,(1-q^2\sin^2\theta)^{-1/2}$. Therefore
\begin{equation}
\frac{\alpha}{\pi}\,[E_{\rm HN}]_\mathrm{vp}=\alpha(Z\alpha)^6\frac{m^2}M\ev{\dd}\,c_{\rm vp}.
\label{eq:260}
\end{equation}

As for the self-energy, Eq.~(\ref{eq:227}), the sum of Eq.~(\ref{eq:243}) for an arbitrary state is written with the regularized matrix elements of Sec.~\ref{sec:4E}, in atomic units,
\begin{align}
E^{(7)}_{\rm vprec}={}&\alpha(Z\alpha)^6\frac{m^2}M\Bigl\{\frac25\ev{\delta^3(r)}\lnz\nonumber\\
&+\Bigl(\frac{554}{525}+c_{\rm vp}\Bigr)\ev{\delta^3(r)}+\frac8{35}E\ev{\delta^3(r)}\nonumber\\
&+\frac45\,2\ev{\psi|\delta^3(r)|\delta\phi'}\nonumber\\
&+\frac{17}{35}\ev{\vp\,\delta^3(r)\,\vp}+\frac15\,i\ev{\sigma^{ij}\,p^i\,\delta^3(r)\,p^j}\Bigr\}.
\label{eq:261}
\end{align}
Unlike the self-energy, no nonlocal operator appears: the dependence on $n$ comes only from the local potential (\ref{eq:244}) in second order, i.e.\ from $\delta\phi'$.

\emph{Nonrecoil limit.} For an infinitely heavy nucleus there is no part H, and the vacuum-polarization correction of order $\alpha(Z\alpha)^6$ is the sum of $E_{M\rm nrec}$ of Eq.~(\ref{eq:248}) and $E_{P\rm nrec}$ of Eq.~(\ref{eq:249}). For an arbitrary state, in atomic units,
\begin{align}
E_{\rm vpnrec}={}&\frac\alpha\pi\,\big([E_{M\rm nrec}]_{\rm vp}+[E_{P\rm nrec}]_{\rm vp}\big)\nonumber\\
={}&\alpha(Z\alpha)^6\,m\,\Bigl\{-\frac2{15}\ev{\delta^3(r)}\lnz\nonumber\\
&-\frac{674}{1575}\ev{\delta^3(r)}+\frac4{35}E\ev{\delta^3(r)}\nonumber\\
&-\frac4{15}\,2\ev{\psi|\delta^3(r)|\delta\phi'}\nonumber\\
&-\frac{13}{105}\ev{\vp\,\delta^3(r)\,\vp}-\frac1{15}\,i\ev{\sigma^{ij}\,p^i\,\delta^3(r)\,p^j}\Bigr\}.
\label{eq:262}
\end{align}
With the matrix elements of Eqs.~(\ref{eq:B10}) and (\ref{eq:B11}), as a function of $n$ and $l$,
\begin{align}
E_{\rm vpnrec}={}&\frac\alpha\pi\,\frac{(Z\alpha)^6}{n^3}\,m\,\Bigl\{\delta_{l0}\Bigl[-\frac2{15}\lnz-\frac{1724}{1575}\nonumber\\
&\quad+\frac4{15}\,x_n-\frac8{15n}+\frac{19}{35n^2}\Bigr]\nonumber\\
&+\delta_{l1}\Bigl(1-\frac1{n^2}\Bigr)\Bigl(\frac{s_L}{45}-\frac{13}{315}\Bigr)\Bigr\},
\label{eq:263}
\end{align}
with $x_n$ of Eq.~(\ref{eq:145}) and $s_L$ of Eq.~(\ref{eq:69}); it vanishes for $l\ge2$. For $1S$ the constant is $\frac4{15}\ln2-\frac{1289}{1575}$, which coincides with the term of order $(Z\alpha)^6$ of the expectation value of the Uehling potential with the Dirac wave function, and for $2S$, $2P_{1/2}$, and $2P_{3/2}$ it is $-\frac{743}{900}$, $-\frac9{140}$, and $-\frac1{70}$, respectively.

\emph{Explicit results.} In the notation of Eq.~(\ref{eq:13}) the vacuum-polarization contribution to the recoil coefficients is, as in Eq.~(\ref{eq:232}),
\begin{align}
E^{(7)}_{\rm vprec}+3\,\frac mM\,E_{\rm vpnrec}&=\frac{\alpha\,(Z\alpha)^6}{\pi\,n^3}\,\frac{m^2}{M}\,A_{60\mathrm{vp}}^\mathrm{rec}.
\label{eq:264}
\end{align}
From Eqs.~(\ref{eq:261}) and (\ref{eq:262}), for an arbitrary state,
\begin{align}
E^{(7)}_{\rm vprec}+3\,\frac mM\,E_{\rm vpnrec}={}&\alpha(Z\alpha)^6\frac{m^2}M\Bigl\{\Bigl(c_{\rm vp}-\frac8{35}\Bigr)\ev{\delta^3(r)}\nonumber\\
&+\frac47\,E\ev{\delta^3(r)}+\frac4{35}\ev{\vp\,\delta^3(r)\,\vp}\Bigr\}.
\label{eq:265}
\end{align}
The logarithm of $E^{(7)}_{\rm vprec}$ is entirely due to the reduced mass, $\frac25=-3\times(-\frac2{15})$, and the terms with $\delta\phi'$ and with the spin cancel, so that the vacuum polarization does not contribute to $A_{61}^\mathrm{rec}$ for any state. With the matrix elements of Eq.~(\ref{eq:B10}), for an arbitrary $nS$ state
\begin{equation}
A_{60\mathrm{vp}}^\mathrm{rec}=c_{\rm vp}-\frac8{35}-\frac2{7n^2},
\label{eq:266}
\end{equation}
and for $1S$
\begin{equation}
A_{60\mathrm{vp}}^\mathrm{rec}=c_{\rm vp}-\frac{18}{35}=1.504\,761\,207\ldots.
\label{eq:267}
\end{equation}
For $nP_j$ states, with the matrix elements of Eq.~(\ref{eq:B11}),
\begin{equation}
A_{60\mathrm{vp}}^\mathrm{rec}=\frac4{105}\Big(1-\frac1{n^2}\Big),
\label{eq:268}
\end{equation}
independently of $j$. For $l\ge2$ all the matrix elements in Eqs.~(\ref{eq:261}) and (\ref{eq:262}) vanish, and so does $A_{60\mathrm{vp}}^\mathrm{rec}$.

A numerical evaluation of Eq.~(\ref{eq:241}) to all orders in $Z\alpha$ for $Z=0.5$--$40$, after the subtraction of the orders $(Z\alpha)^4$ and $(Z\alpha)^5$ and of the logarithm $\frac25\lnz$, and with the nonrecoil term added according to Eq.~(\ref{eq:264}), gives $A_{60\mathrm{vp}}^\mathrm{rec}(1S)=1.54(5)$, in agreement with the analytic result. The same code reproduces the known vacuum-polarization recoil of order $(Z\alpha)^5$,
\begin{equation}
A^{\rm vp}_{50}=-\frac{5\pi}{16}+\frac{2\pi}9-\frac{70}{27\pi},
\label{eq:269}
\end{equation}
in units of $\frac\alpha\pi(Z\alpha)^5\frac{m^2}M$.

\section{Two-loop radiative recoil}\label{sec:7}
In this section we calculate all the two-loop recoil corrections of order $\alpha^2(Z\alpha)^5m^2/M$
beyond the reduced-mass scaling of the nonrelativistic wave function at the origin, i.e.\ the coefficient $B_{50}^\mathrm{rec}$ of Eq.~(\ref{eq:16}).
It comes from the region in which all momenta are of order $m$, and can therefore be calculated in the scattering approximation,
\begin{align}
&\frac{\alpha^2(Z\alpha)^5}{\pi^3n^3}\,\frac{m^2}M\,B_{50}^\mathrm{rec}=\frac iM\,(4\pi Z\alpha)^2\,\psi(0)^2\nonumber\\
&\quad\times\int_s\!\frac{d^Dk}{(2\pi)^D}\,G_T^{ij}(k)\,G_T^{lj}(k)\,\mathrm{Tr}\bigg[T^{il}(k)\,\frac{\gamma^0+1}{4}\bigg],
\label{eq:270}
\end{align}
where $G_T^{ij}$ is the photon propagator of Eq.~(\ref{eq:4}), and $T^{il}$ is the electron line $\gamma^i\,(\sla t+\sla k-m)^{-1}\,\gamma^l$,
with $t=(m,\vec 0)$ the momentum of the electron at rest, into which two radiative loops are inserted in all possible ways, including the vacuum polarization in the radiative and in the
exchanged photons and the light-by-light scattering, together with the counterterms. The radiative photons are in the Feynman gauge.
The correction is proportional to $\psi(0)^2$, so it is present only for $S$ states.

\subsection{Symmetric integration}\label{sec:7A}
The propagator $G_T^{ij}$ contains $k^ik^j/\omega^2$, so that the integrand of Eq.~(\ref{eq:2}) has poles at $\omega=0$ of order up to four.
The subscript $s$ denotes the integration which goes around these poles symmetrically~\cite{hpqed}, namely the average of the two possible prescriptions.
For a pole of order $n$ the symmetric integral can be written in three equivalent forms,
\begin{align}
&\int_s\!d\omega\,\frac{f(\omega)}{\omega^n}=\frac12\int\!d\omega\,\Big[\frac{f(\omega)}{(\omega+i0)^n}+\frac{f(\omega)}{(\omega-i0)^n}\Big]\label{eq:271}\\*
&\quad=\int\!d\omega\,\frac{f(\omega)}{(\omega+i0)^n}+\frac{i\pi}{(n-1)!}\,f^{(n-1)}(0)\label{eq:272}\\*
&\quad=\frac12\int\!d\omega\,\frac{f(\omega)+(-1)^nf(-\omega)}{(\omega+i0)^n},\label{eq:273}
\end{align}
where $f$ is regular at $\omega=0$, and all its singularities away from $\omega=0$ are passed according to the Feynman prescription.
The symmetric integration is applied to the integrand before the integration over the photon momenta. The first form is the definition; for a simple pole it is the principal value.
The second form is the sum of the integral with $\omega+i0$ and of the pole contribution, which is $i\pi$ times the residue of the integrand at $\omega=0$,
because the integrals with $\omega-i0$ and with $\omega+i0$ differ by $2\pi i$ times this residue.
The third form follows from the change of the variable $\omega\to-\omega$ in the term with $\omega-i0$; the terms of the integrand odd in $\omega$ therefore do not contribute.
The poles at $\omega=0$ are not regularized dimensionally, so the prescription is a part of the definition in Eq.~(\ref{eq:2}); with $\omega+i0$ alone the result would differ by the pole contribution.
The same prescription holds in all the corrections considered in this work, where the energy of the exchanged photons is denoted by $\omega$, $\omega'$, or by $t\cdot k$ in the covariant notation.

In Eq.~(\ref{eq:270}) we use the third form, Eq.~(\ref{eq:273}), because the integration-by-parts reduction and the parametric representations require a definite $i0$,
and we change there the sign of the whole four-momentum, $k\to-k$. Since the nucleus transfers no momentum, this leaves the radiative loops intact and changes only the electron propagators,
$(t+k)^2-m^2\to(t-k)^2-m^2$. The two terms are evaluated as a single sum, and the integrals for which they cancel vanish identically.

\subsection{Sets of diagrams and renormalization}\label{sec:7B}
\begin{figure}[t]
\centering\includegraphics[width=\columnwidth]{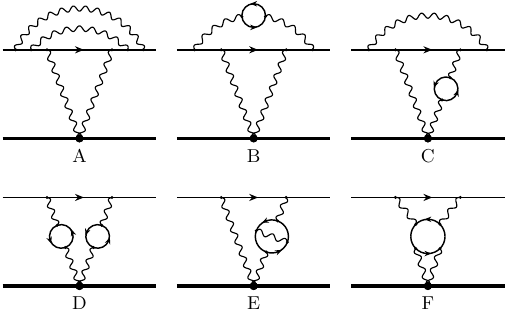}
\caption{Representative diagrams of the six gauge-invariant sets A--F of the two-loop radiative recoil correction. The thin line is the electron, the thick line is the nucleus, the wavy lines are photons, and the circles are closed electron loops.}\label{fig:2}
\end{figure}

The diagrams form six gauge-invariant sets:
A, the two-loop radiative insertions in the electron line (19 topologies after the identification of mirror-symmetric diagrams, 30 orderings of the vertices) with the mass and
wave-function counterterms; B, the vacuum polarization in the radiative photon; C, the one-loop electron-line factor times the vacuum polarization in an exchanged photon;
D, two one-loop vacuum polarizations in the exchanged photons; E, the two-loop (K\"all\'en--Sabry) vacuum polarization; and F, the light-by-light set, in which both exchanged photons
attach to a fermion loop. A representative diagram of each set is shown in Fig.~\ref{fig:2}.

We use the on-shell renormalization with the mass counterterm in every internal electron line and the wave-function renormalization of the amplitude.
The one-loop constants are those of Eqs.~(\ref{eq:205}) and (\ref{eq:206}). The two-loop constants without a fermion loop are reduced to three master integrals (the square of the one-loop tadpole, the sunset, and the sunrise),
and those with a fermion loop are obtained from the dispersion relation. The one- and two-loop vacuum polarization at zero momentum, which is subtracted, is known analytically.

\subsection{Reduction and master integrals}\label{sec:7C}
The traces are evaluated in $D$ dimensions with FORM~\cite{form}. The electron propagators on shell are partial-fractioned with $(t+k)^2-m^2=k^2+2t\cdot k$, so that the
denominators are mapped onto 40 integral families with the linear propagators $t\cdot k$. The numbers of different integrals before the reduction are 12\,861 (A), 603 (B),
790 (C), 163 (D), 359 (E), and 2\,554 (F). The reduction is performed with Kira~\cite{kira,kira2}, and set A is expressed by 63 master integrals. The symmetries of the families are used only where the
reduced expressions with and without the symmetry mapping agree.

The master integrals are calculated from their Feynman-parameter representation, in which the parameters of the linear propagators run over $(0,\infty)$.
Since the electron is on shell and the exchanged photons carry no external momentum, the second Symanzik polynomial is nonnegative in the whole parameter space,
and the sector decomposition can be done without contour deformation. A first group of 36 masters is computed exactly in $D$ as one- or two-dimensional integrals of Gamma and
hypergeometric functions, with about 20 digits; a second group with pySecDec~\cite{psd}; and the remaining ones with a separate numerical code at finite $\eps$, in which the
domain is split at the interior zeros of this polynomial.

\subsection{Assembly and checks}\label{sec:7D}
The reduction coefficients are rational functions of $\eps$ with high-order poles. Their Laurent expansions are obtained by Cauchy integration on the circle $|\eps|=0.05$ with
80-digit arithmetic and multiplied with those of the masters and counterterms, without any fit in $\eps$. The poles $\eps^{-7},\dots,\eps^{-1}$ cancel in each set within the numerical precision of the calculation.
Two independent assembly programs give the same result for set A. Five masters computed both exactly and with pySecDec agree within $2.3$ standard deviations in all orders up to $\eps^4$, and the
masters that vanish by the symmetry of Eq.~(\ref{eq:273}) vanish numerically to $10^{-7}$. The $\eps^1$ coefficients of nine masters from the finite-$\eps$ numerics are refitted
with the lower orders fixed, and the spread is included in the uncertainty. In this way we obtain $91.67(8)$ for set A, where the uncertainty comes from the numerical evaluation of the master integrals.

Set A was then recomputed with differential equations in the mass of the internal electron lines, at a fixed momentum of the external electron. The 19 families were reduced with Kira both on shell and with this mass as a variable, and the 787 master integrals were obtained from these equations: the boundary values at an infinite mass follow from the asymptotic expansion, in which the integrals reduce to two- and three-loop vacuum integrals, and the solution is continued in high-precision arithmetic to the physical mass, where the class analytic at this point is selected. The $\eps$ expansions follow from 24 values of $\eps$ on the circle $|\eps|=0.015$. The on-shell counterterms are evaluated with the same masters and reproduce the known renormalization constants of QED. The poles $\eps^{-4},\dots,\eps^{-1}$ cancel to $10^{-14}$, the one-loop analogue reproduces $6\zeta(3)-2\pi^2\ln2+\frac34\pi^2-14$, and the result, given in Table~\ref{tab:4}, agrees with the value from the master integrals above.

\begin{table}[t]
\caption{Contributions of the sets of diagrams to $B_{50}^\mathrm{rec}$ and comparison with the literature. The last column indicates whether the literature value is known in closed form (anal.) or numerically (num.); the value for set A is obtained from the numerical results of Ref.~\cite{adkins} for an arbitrary mass ratio by the fit described below Eq.~(\ref{eq:274}).}
\label{tab:4}
\begin{ruledtabular}
\setlength{\tabcolsep}{0pt}
\begin{tabular}{l@{\ }D{.}{.}{2.16}D{.}{.}{2.10}@{\ }l@{\ }l}
set & \multicolumn{1}{c}{this work} & \multicolumn{1}{c}{literature} & Ref. & \\ \hline
A & 91.645\,046\,933\,18(1) & 91.645\,045(5) & \cite{adkins} & num.\\
B & 0.103\,409\,78(1) & 0.103\,32(3) & \cite{es23} & num.\\
C & -9.257\,246\,051\,4(1) & -9.2569(2) & \cite{es22a} & num.\\
D & 0.969\,248\,542 & 0.969\,248\,542 & \cite{es22a} & anal.\\
E & -3.112\,131\,210 & -3.112\,131\,210 & \cite{es22a} & anal.\\
F & 1.235\,190\,082\,74(1) & & & \\ \hline
sum & 81.583\,518\,08(1) & & & \\
\end{tabular}
\end{ruledtabular}
\end{table}

\subsection{Results}\label{sec:7E}
The contributions of the six sets are given in Table~\ref{tab:4}. Sets D and E agree with the analytic results of Ref.~\cite{es22a} to $10^{-11}$. Set C, $-9.2573(3)$ from the master integrals, was also evaluated separately: the one-loop electron-line factor was reduced in $D$ dimensions to the tadpole, two bubbles and the triangle, which are known in closed form or as one-dimensional integrals, and the remaining integral over $k$ was done with the finite part in $\omega$ at fixed $|\vk|$ in 25--40-digit arithmetic. The result in Table~\ref{tab:4} differs from the numerical value of Ref.~\cite{es22a} by $1.7$ of its standard deviations, and set B differs from Ref.~\cite{es23} by three of its standard deviations. Set F, $1.235(3)$ from the master integrals, was recomputed with differential equations in the mass of the closed fermion loop: the integrals were mapped onto a single family and reduced with Kira, and the 31 master integrals were obtained by solving these equations from the boundary values at an infinite mass, given by the expansion by regions, to the physical mass. The poles $\eps^{-8},\dots,\eps^{-1}$ cancel to $5\cdot10^{-18}$, and the result in Table~\ref{tab:4} has about 13 digits. Set F has not been calculated before.

Set A was calculated very recently by Adkins \emph{et al.}~\cite{adkins}, numerically and without expansion in the mass ratio $x=m/M$. Their result is the function $R_{\rm avg}(x)$, which multiplies $\alpha^2(Z\alpha)^5\mu^3/(\pi\,n^3m^2)$ in the energy, and no part of which is known analytically. According to Eq.~(\ref{eq:16}), its expansion in $x$ is
\begin{equation}
\pi^2R_{\rm avg}(x)=B_{50}+x\,B_{50}^\mathrm{rec}+\dots,
\label{eq:274}
\end{equation}
where both coefficients include only set A. The Ancillary Material of Ref.~\cite{adkins} gives $R_{\rm avg}(x)$ at 29 values of $x$ between $1/4000$ and $1$, with 18 to 33 significant digits, but not at $x=0$. We fit these data, weighted by the stated precision, with a polynomial in $x$ of degree 5 to 7, in which the coefficients of $x^2$ and of the higher powers are polynomials in $\ln x$ of degree 2 or 3, and with the upper limit of $x$ between $0.2$ and $0.6$. The fits with $\chi^2$ per degree of freedom below about 10 give $91.645\,045(5)$ for the contribution of set A to $B_{50}^\mathrm{rec}$ and $R_{\rm avg}(0)=-7.723\,826\,574\,787(2)$, where the uncertainties are the spread between these fits; $R_{\rm avg}(0)$ agrees with $-7.723\,827$ of Ref.~\cite{adkins} and $-7.723\,81(4)$ of Dowling \emph{et al.}~\cite{dowling}. Our result for set A, obtained directly in the first order in $m/M$ from Eq.~(\ref{eq:2}), agrees with the value from the fit within $0.4$ of its uncertainty and is more precise by five orders of magnitude. The sum of the six sets is $B_{50}^\mathrm{rec}$ of Eq.~(\ref{eq:17}).

\begin{acknowledgments}
A.M. wishes to thank Aldo Antognini and Fr\'ed\'eric Merkt for their hospitality during his visit at ETH Zurich and PSI.
\end{acknowledgments}

\emph{Use of AI tools.} Claude Opus 5.5 and Claude Fable 5.2 (Anthropic) were used for the numerical computation of the Bethe-type logarithms and for the verification of analytic formulas. The authors have carefully verified all results obtained with the help of these tools and take full responsibility for the results of this work.

\appendix
\section{Behavior at the origin of the relativistic correction to the wave function}\label{sec:A}
For $S$ states the functions $\delta\psi$ and $\delta\phi$ of Eq.~(\ref{eq:38}) are singular at the origin. Here we derive their behavior at small $r$. With $p^2\psi=2(E-V)\psi$,
\begin{align}
H^{(4)}\psi&=-\frac12(E-V)^2\psi-\frac12\nabla V\cdot\nabla\psi
%\nonumber\\ &\quad
-\frac18(\nabla^2V)\psi.
\label{eq:A1}
\end{align}
We use atomic units, in which $V=-g\,r^{2-d}$ and
\begin{align}
\nabla^2V&=\frac{4\pi}{C_\eps}\,\delta^d(r)=g\,(d-2)\,\Omega_d\,\delta^d(r),
\label{eq:A2}
\end{align}
which follows from Eq.~(\ref{eq:28}).
For an arbitrary  function $q(r)$
\begin{equation}
(E-H_0)(q\,\psi)=\frac12(\nabla^2q)\,\psi+\nabla q\cdot\nabla\psi,
\label{eq:A3}
\end{equation}
so that the term with $\nabla V\cdot\nabla\psi$ is removed by $q=-\frac12V$, and
\begin{align}
\delta\psi&=-\frac12V\psi+\frac12\ev{V}\psi
+G'\Bigl[-\frac12(E-V)^2+\frac18\nabla^2V\Bigr]\psi.
\label{eq:A4}
\end{align}
Near the origin
\begin{align}
\psi&=\psi(0)\Bigl[1-\frac{g\,r^{1+2\eps}}{1+2\eps}+\dots\Bigr],
\label{eq:A5}
\end{align}
and
\begin{align}
E-H_0&\simeq\frac12\nabla^2\,.
\label{eq:A6}
\end{align}
The three terms of Eq.~(\ref{eq:A4}) contain $r^{2-d}$ and $r^{4\eps}$,
\begin{align}
-\frac12V\psi&\simeq\psi(0)\Bigl[\frac g2\,r^{2-d}-\frac{g^2\,r^{4\eps}}{2(1+2\eps)}\Bigr],\nonumber\\
-\frac12G'V^2\psi&\simeq-\psi(0)\,\frac{g^2\,r^{4\eps}}{4\eps(1+2\eps)},\nonumber\\
\frac18G'(\nabla^2V)\psi&\simeq\psi(0)\Bigl[-\frac g4\,r^{2-d}+\frac{g^2\,r^{4\eps}}{8\eps(1+2\eps)}\Bigr].
\label{eq:A7}
\end{align}
Hence
\begin{align}
\delta\psi&=\psi(0)\Bigl[\frac g4\,r^{2-d}-\frac{g^2(1+4\eps)}{8\eps(1+2\eps)}\,r^{4\eps}+c+\frac E4\Bigr]
\nonumber\\ &\quad
+O(r^{1+2\eps}).
\label{eq:A8}
\end{align}
For $\delta\phi$ we obtain
\begin{align}
\delta\phi&=\delta\psi-\frac14(E-V)\psi\nonumber\\
&=\psi(0)\Bigl[-\frac{g^2}{8\eps}\,r^{4\eps}+c\Bigr]+O(r^{1+2\eps}),
\label{eq:A9}
\end{align}
where the constant $c$ close $d=3$ is determined below.
The value at the origin is understood in dimensional regularization sense, $\delta\phi(0)\equiv\int_p\delta\phi(\vp)$, and similarly for $\delta\psi(0)$. A power $r^\alpha$ has the Fourier transform $\propto p^{-d-\alpha}$, whose integral is scaleless, so that every power with $\alpha\neq0$ gives zero at the origin, whatever the sign of $\alpha$; only the constant survives, and $\delta\phi(0)=\psi(0)\,c$. In particular the term $r^{4\eps}$ does not contribute, although its exponent vanishes at $d=3$. For this reason $r^{4\eps}$ must not be expanded in $\eps$ before $r$ is set to zero, and its coefficient $-\frac{g^2}{8\eps}$ has to be known exactly in $d$ dimensions. The same definition is used in all regions, in which $\delta\phi(0)$ and $\delta\psi(0)$ enter only through $d$-dimensional momentum integrals; in the middle-energy part the full form of $\delta\phi$ near the origin, including the term $r^{4\eps}$, enters the radial integral of $E_{M2}$ (Sec.~\ref{sec:4C}).

Since $g^2=1+4\gamma_E\eps+O(\eps^2)$, at $d=3$ the term $r^{4\eps}$ of $\delta\phi$ becomes $-\frac{g^2}{8\eps}-\frac12\ln r+O(\eps)$. 
Therefore
\begin{align}
c&=\frac{g^2}{8\eps}+\kappa_n+O(\eps),
\label{eq:A10}
\end{align}
where $\kappa_n$ is the constant term of $\delta\phi$ at small $r$ for $d=3$,
\begin{equation}
\delta\phi=\psi(0)\Bigl[-\frac12\ln r+\kappa_n\Bigr]+O(r\ln r).
\label{eq:A11}
\end{equation}
The coefficient of $\ln r$ is the same for all $nS$ states. In the function $\delta\phi'$ of Eq.~(\ref{eq:81}) the singular term $r^{4\eps}/\eps$ cancels by Eq.~(\ref{eq:A9}), so that $\delta\phi'(r)$ has a finite value at $r=0$ for any $d$,
\begin{equation}
\delta\phi'(0)=\psi(0)\,\Bigl[c-\frac1{8\,\eps}\Bigr],
\label{eq:A12}
\end{equation}
which is finite at $\eps\to0$,
\begin{align}
2\,\frac{\delta\phi'(0)}{\psi(0)}&=\gamma_E+2\kappa_n+O(\eps),
\label{eq:A13}
\end{align}
and coincides with the value at the origin of the function in the second line of Eq.~(\ref{eq:81}). Since $r^{4\eps}$ vanishes at the origin, the values of $\delta\phi$ and $\delta\phi'$ there are related exactly in $d$ dimensions,
\begin{equation}
2\psi(0)\,\delta\phi(0)=\frac{\ev{\dd}}{4\eps}+2\psi(0)\,\delta\phi'(0),
\label{eq:A14}
\end{equation}
where the pole is the same for all $nS$ states. For $l\ge1$, $\delta\phi'$ and $\delta\phi$ are both regular at the origin. With $(p^2\psi)(0)=2E\psi(0)$, which holds because $(V\psi)(0)=\psi(0)\int_qV(q)$ is a scaleless integral, one has
\begin{equation}
2\psi(0)\,\delta\psi(0)=2\psi(0)\,\delta\phi(0)+\frac E2\ev{\dd}.
\label{eq:A15}
\end{equation}

The constant $\kappa_n$ is obtained at $d=3$, where Eq.~(\ref{eq:A4}) reads
\begin{align}
\delta\psi&=\frac\psi{2r}-\frac12\Bigl\langle \frac1r\Bigr\rangle\psi+E\,G'\Bigl(-\frac1r\Bigr)\psi\nonumber\\
&\quad+G'\Bigl(-\frac1{2r^2}\Bigr)\psi+\frac\pi2\,\psi(0)\,G'(\vr,0),
\label{eq:A16}
\end{align}
where the constant $-\frac12E^2$ has dropped out, $G'\psi=0$. Each of the three remaining terms follows from an exactly solvable problem. The first one follows from the eigenfunction $\psi_Z(r)=Z^{3/2}\psi(Zr)$ of $\frac{p^2}2-\frac Zr$,
\begin{equation}
G'\Bigl(-\frac1r\Bigr)\psi=\partial_Z\psi_Z\big|_{Z=1}=\Bigl(\frac32+r\,\partial_r\Bigr)\psi,
\label{eq:A17}
\end{equation}
which at the origin is $\frac32\psi(0)$. The second one follows from the normalized eigenfunction $\psi_\lambda$ of $\frac{p^2}2-\frac1r-\frac\lambda{2r^2}$ with $n_r=n-1$ radial nodes,
\begin{equation}
G'\Bigl(-\frac1{2r^2}\Bigr)\psi=\partial_\lambda\psi_\lambda\big|_{\lambda=0}.
\label{eq:A18}
\end{equation}
This is the Coulomb problem with the angular momentum $L$, $L(L+1)=-\lambda$, and the principal number $\nu=n+L$, so that $\partial_\lambda=-\partial_L$ at $L=0$, and
\begin{align}
\psi_L&=\frac1{\sqrt{4\pi}}\Bigl(\frac2\nu\Bigr)^{3/2}\sqrt{\frac{n_r!}{2\nu\,\Gamma(n_r+2L+2)}}\nonumber\\
&\quad\times\Bigl(\frac{2r}\nu\Bigr)^Le^{-r/\nu}L_{n_r}^{(2L+1)}\Bigl(\frac{2r}\nu\Bigr).
\label{eq:A19}
\end{align}
With the value of the Laguerre polynomial at zero and $x_n$ of Eq.~(\ref{eq:145}), near the origin
\begin{align}
L_{n_r}^{(2L+1)}(0)&=\frac{\Gamma(n+2L+1)}{\Gamma(n)\,\Gamma(2L+2)},\nonumber\\
\partial_\lambda\psi_\lambda&=-\psi(0)\Bigl[\ln r+x_n-\frac2n+\gamma_E-2\Bigr].
\label{eq:A20}
\end{align}
For the third term, the Coulomb Green function at $E=-\frac1{2\nu^2}$ and its expansion at small $r$ are
\begin{align}
G(\vr,0;E)&=-\frac{\Gamma(1-\nu)}{2\pi r}\,W_{\nu,\frac12}\Bigl(\frac{2r}\nu\Bigr)\nonumber\\
&=-\frac1{2\pi r}+\frac1\pi\Bigl[\ln\frac{2r}\nu+\Psi(1-\nu)\nonumber\\
&\quad+2\gamma_E-1\Bigr]+\frac1{2\pi\nu}+O(r),
\label{eq:A21}
\end{align}
with the digamma function $\Psi$. Removing the pole $\psi(\vr)\psi(0)/(E-\mathcal E_0)$, with $\psi(0)^2=1/(\pi n^3)$, at $\nu\to n$ gives
\begin{align}
G'(\vr,0)&=-\frac1{2\pi r}+\frac1\pi\Bigl[\ln r+x_n+\gamma_E-1-\frac2n\Bigr]\nonumber\\
&\quad+O(r).
\label{eq:A22}
\end{align}
With $\psi=\psi(0)(1-r+\dots)$ and $\ev{1/r}=1/n^2$, the sum is
\begin{align}
\delta\psi&=\psi(0)\Bigl[\frac1{4r}-\frac12\ln r+1+\frac1n-\frac5{4n^2}-\frac{x_n}2-\frac{\gamma_E}2\Bigr]\nonumber\\
&\quad+O(r\ln r),
\label{eq:A23}
\end{align}
and $\delta\phi$ of Eq.~(\ref{eq:38}), with $p^2\psi=2(E+\frac1r)\psi$, gives
\begin{equation}
\kappa_n=\frac54+\frac1n-\frac9{8n^2}-\frac{x_n}2-\frac{\gamma_E}2,
\label{eq:A24}
\end{equation}
so that $2\psi(0)\,\delta\phi'(0)=(\gamma_E+2\kappa_n)\ev{\delta^3(r)}$ is the matrix element $2\ev{\psi|\delta^3(r)|\delta\phi'}$ given in the second line of Eq.~(\ref{eq:B10}).

\section{Angular momentum and first-order matrix elements}\label{sec:B}

The angular momentum in $d$ dimensions is the antisymmetric tensor $L^{ij}$ of Eq.~(\ref{eq:101}). It is Hermitian and commutes with every function of $r$; at $d=3$, $L^{ij}L^{ij}=2\,\vec L^{\,2}$. For an arbitrary function $f(r)$
\begin{equation}
p^a\,r^ar^b\,f\,p^b=p^a\,r^2f\,p^a-\frac12\,L^{ij}f\,L^{ij},
\label{eq:B1}
\end{equation}
which follows directly from the definition, and is used in Eq.~(\ref{eq:102}). With $[r^i,p^j]=i\,\delta^{ij}$,
\begin{equation}
\frac12\,L^{ij}L^{ij}=r^2p^2-(\vr\cdot\vp)^2+i\,(d-2)\,\vr\cdot\vp,
\label{eq:B2}
\end{equation}
and since $\vr\cdot\vp=-i\,r\,\partial_r$,
\begin{equation}
p^2=-\partial_r^2-\frac{d-1}r\,\partial_r+\frac{L^{ij}L^{ij}}{2\,r^2}.
\label{eq:B3}
\end{equation}
A state with the angular momentum $l$ is the product of a function of $r$ and of a harmonic polynomial $P_l(\vr)$, homogeneous of degree $l$, for example $x^c\,\chi_c$ for $l=1$. From $\nabla^2P_l=0$ and $r\,\partial_rP_l=l\,P_l$, Eq.~(\ref{eq:B3}) gives
\begin{equation}
\frac12\,L^{ij}L^{ij}\,\psi=l\,(l+d-2)\,\psi=l\,(l+1-2\,\eps)\,\psi.
\label{eq:B4}
\end{equation}
The spin--orbit operators are expressed by the same tensor, because $\sigma^{ij}$ is antisymmetric,
\begin{align}
\sigma^{ij}\,r^ip^j&=\frac12\,\sigma^{ij}L^{ij},\nonumber\\
i\,p^a\,\sigma^{ab}\,f\,p^b&=\frac{f'}{2\,r}\,\sigma^{ab}L^{ab},
\label{eq:B5}
\end{align}
where the second line follows from $\sigma^{ab}p^ap^b=0$.

For such a state we write the wave function as
\begin{equation}
\psi=r^{-(d-1)/2}\,u(r)\,\frac{P_l(\vr)}{r^l},
\label{eq:B6}
\end{equation}
and with Eqs.~(\ref{eq:B3}) and (\ref{eq:B4}) the radial function $u$ satisfies
\begin{equation}
u''=\Bigl[\frac{(l-\eps)(l+1-\eps)}{r^2}+2\,V-2\,E\Bigr]u.
\label{eq:B7}
\end{equation}
Multiplying this equation by $r^k\,u'$ and by $r^{k-1}u$, and integrating by parts, one obtains for $V=-\Za\,g\,r^{2-d}$ the hypervirial relation
\begin{align}
&2\,k\,\bigl\langle E\,r^{k-1}\bigr\rangle-(2\,k-1+2\,\eps)\bigl\langle V\,r^{k-1}\bigr\rangle\nonumber\\
&=(k-1)\Bigl[(l-\eps)(l+1-\eps)-\frac{k\,(k-2)}4\Bigr]\bigl\langle r^{k-3}\bigr\rangle,
\label{eq:B8}
\end{align}
which at $d=3$ is the Kramers relation. For non-integer and singular powers of $r$ it holds by the analytic continuation in $k$.

\emph{Matrix elements.} Here we give the matrix elements of the operators in Eqs.~(\ref{eq:142}) and (\ref{eq:227}) for an arbitrary state at $d=3$, in atomic units, with the regularization of Sec.~\ref{sec:4E}. The second-order matrix elements with $H_{\rm so}$ are given in Appendix~\ref{sec:C}. We use $H_n$, $H_n^{(2)}$ and $x_n$ of Eq.~(\ref{eq:145}), and
\begin{equation}
x_{n,l}\equiv H_{n+l}-\ln n+\ln2,
\label{eq:B9}
\end{equation}
so that $x_{n,0}=x_n$.
For all states $\frac12\sigma^{ij}L^{ij}\psi=s_L\,\psi$ with $s_L$ of Eq.~(\ref{eq:69}), so that $\ev{\sigma^{ij}L^{ij}/r^5}=2\,s_L\ev{r^{-5}}$.

\emph{States with $l=0$}:
\begin{align}
\ev{\delta^3(r)}&=\frac1{\pi n^3},\nonumber\\
2\ev{\psi|\delta^3(r)|\delta\phi'}&=\frac1{\pi n^3}\Bigl(\frac52-x_n+\frac2n-\frac9{4n^2}\Bigr),\nonumber\\
\Bigl\langle \frac1{r^3}\Bigr\rangle&=\frac{2-4x_n}{n^3}+\frac2{n^4},\nonumber\\
\Bigl\langle \frac1{r^4}\Bigr\rangle&=\frac{8x_n-\frac{40}3}{n^3}-\frac4{n^4}+\frac4{3n^5},\nonumber\\
\Bigl\langle \frac1{r^5}\Bigr\rangle&=\frac{\frac{47}3-\frac{20}3x_n}{n^3}+\frac{10}{3n^4}+\frac{\frac13-\frac43x_n}{n^5}+\frac2{3n^6},\nonumber\\
\Bigl\langle \frac{\ln r+\gamma_E}{r^4}\Bigr\rangle&=-\frac{4x_n^2-\frac{40}3x_n+4H^{(2)}_n+\frac{70}9+\frac{2\pi^2}3}{n^3}\nonumber\\
&\quad+\frac{4x_n-\frac{32}3}{n^4}+\frac{\frac{22}9-\frac43x_n}{n^5},\nonumber\\
\Bigl\langle \delta\phi\Bigl|\frac1{r^3}\Bigr|\psi\Bigr\rangle&=\frac{x_n^2-5x_n-H^{(2)}_n+\frac{19}6-\frac{\pi^2}6}{n^3}\nonumber\\
&\quad+\frac{3-4x_n}{n^4}+\frac{\frac7{12}+\frac92x_n}{n^5}-\frac9{4n^6},
\label{eq:B10}
\end{align}
and $\ev{\vp\,\delta^3(r)\,\vp}=\ev{\sigma^{ij}p^i\delta^3(r)p^j}=\ev{\sigma^{ij}L^{ij}/r^5}=0$. The second line follows from Appendix~\ref{sec:A}, and the last one from $D_{70}$ of Eq.~(\ref{eq:144}).

\emph{States with $l\ge1$}, with $s_L$ of Eq.~(\ref{eq:69}):
\begin{align}
\Bigl\langle \frac1{r^3}\Bigr\rangle&=\frac2{n^3\,l(l+1)(2l+1)},\nonumber\\
\Bigl\langle \frac1{r^4}\Bigr\rangle&=\frac{4\,[3n^2-l(l+1)]}{n^5\,l(l+1)(2l-1)(2l+1)(2l+3)},\nonumber\\
\ev{\vp\,\delta^3(r)\,\vp}&=\delta_{l1}\,\frac{n^2-1}{3\pi n^5},\nonumber\\
i\ev{\sigma^{ij}\,p^i\,\delta^3(r)\,p^j}&=-s_L\,\delta_{l1}\,\frac{n^2-1}{3\pi n^5},
\label{eq:B11}
\end{align}
and $\ev{\delta^3(r)}=\ev{\psi|\delta^3(r)|\delta\phi'}=0$. The remaining matrix elements are
\begin{widetext}
\begin{align}
\Bigl\langle \frac{\ln r+\gamma_E}{r^4}\Bigr\rangle&=\frac4{n^5\,l(l+1)(2l-1)(2l+1)(2l+3)}\Bigl\{[3n^2-l(l+1)]\,(H_{2l+3}+H_{2l-2}-x_{n,l})\nonumber\\
&\qquad-\frac72\,n^2+\frac32\,(2l+1)\,n+\frac{l(l+1)-1}2\Bigr\},\nonumber\\
\Bigl\langle \delta\phi\Bigl|\frac1{r^3}\Bigr|\psi\Bigr\rangle&=-\frac1{4\,n^5\,l^2(l+1)^2(2l-1)(2l+1)^3(2l+3)}\Bigl\{l(l+1)(2l+1)^2\,[40\,l(l+1)-27]\nonumber\\
&\qquad-12\,l(l+1)(2l-1)(2l+1)(2l+3)\,n-4\,[36\,l^2(l+1)^2-11\,l(l+1)-3]\,n^2\Bigr\}\nonumber\\
&\quad+\frac {s_L}{2\,n^5\,l^3(l+1)^3(2l-1)(2l+1)^3(2l+3)}\Bigl\{3\,l^2(l+1)^2(2l+1)^2\nonumber\\
&\qquad-3\,l(l+1)(2l-1)(2l+1)(2l+3)\,n-[60\,l^2(l+1)^2-5\,l(l+1)-3]\,n^2\Bigr\},
\label{eq:B12}
\end{align}
with $H_0=0$, and
\begin{align}
\Bigl\langle \frac1{r^5}\Bigr\rangle&=\frac{4\,[5n^2+1-3l(l+1)]}{n^5\,(l-1)\,l\,(l+1)(l+2)(2l-1)(2l+1)(2l+3)},&l&\ge2,\nonumber\\
\Bigl\langle \frac1{r^5}\Bigr\rangle&=\frac{\frac{73}{135}-\frac49x_{n,l}}{n^3}+\frac2{3n^4}+\frac{\frac49x_{n,l}-\frac{127}{135}}{n^5}-\frac2{9n^6},&l&=1,
\label{eq:B13}
\end{align}
\end{widetext}
where for $l=1$ it is defined with the regularization of Sec.~\ref{sec:4E}.

\section{Second-order matrix elements}\label{sec:C}

Here we derive Eqs.~(\ref{eq:225}) and (\ref{eq:226}), and the second-order matrix elements with $H_{\rm so}$ of Eq.~(\ref{eq:227}), in atomic units. The potential $V$ of Eq.~(\ref{eq:28}) is homogeneous of degree $2-d$, and $\nabla^2V=4\pi\,\dd/C_\eps$.

\emph{First relation of Eq.~(\ref{eq:225}).} The transverse delta function is
\begin{equation}
4\pi\delta_\perp^{ij}(r)=C_\eps\bigl(\delta^{ij}\,\nabla^2V-\partial_i\partial_jV\bigr).
\label{eq:C1}
\end{equation}
For a real wave function, integration by parts and $\nabla^2\psi=-2(E-V)\psi$ give
\begin{align}
\la p^i(\partial_i\partial_jV)p^j\ra&=\frac12\la p^i(\nabla^2V)p^i\ra-E\ev{\nabla^2V}\nonumber\\
&\quad+\ev{(\nabla V)^2}+\ev{V\,\nabla^2V},
\label{eq:C2}
\end{align}
where the last term vanishes: for $l>0$ because $\psi(0)=0$, and for $S$ states because it is a scaleless integral. With Eq.~(\ref{eq:73}) this gives the first relation.

\emph{Second relation.} For an $S$ state $p^j\psi$ is directed along $\vr$, and
\begin{equation}
\Bigl(\frac{\delta^{ij}}r+\frac{r^ir^j}{r^3}\Bigr)_\eps p^j\psi=-(d-1)\,V\,p^i\psi,
\label{eq:C3}
\end{equation}
so that $H_B\psi=\frac{d-1}2\,p^iVp^i\psi$, without the factor $1/M$. From $p^iVp^i=\frac12\{p^2,V\}+\frac12\nabla^2V$ and the Schr\"odinger equation,
\begin{align}
p^iVp^i\,\psi&=\Bigl[(H-E)V+2EV-2V^2+\frac12\nabla^2V\Bigr]\psi,\nonumber\\
H_k\,\psi&=\Bigl[-\frac{E^2}2+EV-\frac{V^2}2+\frac12(H-E)V\Bigr]\psi.
\label{eq:C4}
\end{align}
The elimination of $V^2\psi$ gives
\begin{align}
p^iVp^i\,\psi&=\Bigl[4H_k+2E^2-2EV-(H-E)V\nonumber\\
&\quad+\frac12\nabla^2V\Bigr]\psi.
\label{eq:C5}
\end{align}
The matrix elements of $V$ follow from the commutator with the generator of dilations,
\begin{equation}
i\Bigl[H,\frac{\vr\cdot\vp+\vp\cdot\vr}2\Bigr]=2H-(1+2\eps)\,V,
\label{eq:C6}
\end{equation}
which is the virial theorem in $d$ dimensions. Its expectation value and its action on $\psi$ give
\begin{align}
\ev{V}&=\frac{2E}{1+2\eps},\nonumber\\
\frac1{(E-H)'}\,V\psi&=\frac1{1+2\eps}\Bigl(\vr\cdot\vec\nabla+\frac d2\Bigr)\psi,
\label{eq:C7}
\end{align}
and, because $\vr\cdot\vec\nabla\psi$ vanishes at the origin,
\begin{equation}
\Big\la\dd\,\frac1{(E-H)'}\,V\Big\ra=\frac{3-2\eps}{2\,(1+2\eps)}\,\ev{\dd}.
\label{eq:C8}
\end{equation}
Further, $\frac1{(E-H)'}(H-E)V\psi=-(V-\ev{V})\psi$, and $\ev{\dd\,V}$ is scaleless. With these results and with Eq.~(\ref{eq:70}) for $H_k$, in which the symmetric matrix element cancels against that of $\frac12\nabla^2V$, Eq.~(\ref{eq:C5}) gives
\begin{align}
\Big\la p^iVp^i\,\frac1{(E-H)'}\,\dd\Big\ra&=4\ev{\psi|\dd|\delta\phi}\nonumber\\
&\quad-\frac{4\,(1-\eps)}{1+2\eps}\,E\ev{\dd},
\label{eq:C9}
\end{align}
which is the second relation after multiplication by $\frac{d-1}2=1-\eps$.

\emph{Symmetric matrix element, Eq.~(\ref{eq:226}).} It is the reduced Green function at the origin,
\begin{equation}
\Big\la\dd\,\frac1{(E-H)'}\,\dd\Big\ra=-\ev{\dd}\lim_{\mathcal E\to E}\Bigl[\mathcal G(\mathcal E)-\frac{\psi(0)^2}{E-\mathcal E}\Bigr],
\label{eq:C10}
\end{equation}
where $\mathcal G(\mathcal E)$ is the Green function of $H-\mathcal E$ with both arguments at the origin. We expand it in the number of Coulomb exchanges. With
\begin{equation}
\nu=\frac1{\sqrt{-2\mathcal E}},
\label{eq:C11}
\end{equation}
the term without exchange is $-1/(2\pi\nu)$. The term with one exchange is divergent at $d=3$, and in $d$ dimensions
\begin{align}
&\frac{16\pi}{C_\eps}\int_p\int_{p'}\frac1{(p^2+\nu^{-2})\,(\vp-\vp')^2\,(p'^2+\nu^{-2})}\nonumber\\
&\quad=\frac{C_\eps}\pi\Bigl[\frac1{4\eps}+\ln\nu-\ln2+\frac12+O(\eps)\Bigr],
\label{eq:C12}
\end{align}
which follows from the product of two Yukawa functions and the Coulomb potential in coordinate space. The sum of the terms with two and more exchanges is finite and is taken at $d=3$, where it is $-\frac1\pi[\Psi(1-\nu)+\gamma_E]$ with the logarithmic derivative $\Psi$ of the $\Gamma$ function. At $\nu\to n$ its pole cancels against the subtracted term, which leaves $-\frac1\pi H_{n-1}+\frac3{2\pi n}$. Together,
\begin{align}
\frac\pi{C_\eps}\Big\la\dd\,\frac1{(E-H)'}\,\dd\Big\ra&=\ev{\dd}\Bigl[-\frac1{4\eps}+H_n-\ln n\nonumber\\
&\quad+\ln2-\frac2n-\frac12\Bigr],
\label{eq:C13}
\end{align}
which with $2\ev{\psi|\delta^3(r)|\delta\phi'}$ of Eq.~(\ref{eq:B10}) is Eq.~(\ref{eq:226}).

\emph{Matrix elements with $H_{\rm so}$.} They are needed for $l\ge1$ at $d=3$, where $H_{\rm so}\psi=\frac {s_L}4\,r^{-3}\psi$ and $V=-1/r$. A perturbation $\lambda\,r^{-2}$ changes $l(l+1)$ by $2\lambda$ at a fixed number of radial nodes, $n-l-1$, so that
\begin{align}
\mathcal Q&\equiv\Big\la\frac1{r^3}\,\frac1{(E-H)'}\,\frac1{r^2}\Big\ra\nonumber\\
&=\frac1{2l+1}\,\frac{\partial}{\partial l}\Bigl\langle \frac1{r^3}\Bigr\rangle\bigg|_{n-l}\nonumber\\
&=-\frac1{2l+1}\Bigl(\frac3n+\frac1l+\frac1{l+1}+\frac2{2l+1}\Bigr)\Bigl\langle \frac1{r^3}\Bigr\rangle,
\label{eq:C14}
\end{align}
with $\ev{r^{-3}}$ of Eq.~(\ref{eq:B11}). The remaining operators are reduced to $r^{-2}$ and $V$. For $H_k$ this is the second line of Eq.~(\ref{eq:C4}). For $H_B$ without the factor $1/M$, and for $r^{-3}$,
\begin{align}
H_B\,\psi&=\Bigl[(H-E)V+2EV-\frac2{r^2}+\frac{l(l+1)}{2\,r^3}\Bigr]\psi,\nonumber\\
\frac{l(l+1)}{r^3}\,\psi&=\Bigl(\frac1{r^2}+\Bigl[H,\frac{\partial}{\partial r}\Bigr]\Bigr)\psi,
\label{eq:C15}
\end{align}
where in the second line $H$ and $\partial/\partial r$ act on the radial function multiplied by $r$. The terms with $H-E$ are removed by the reduced Green function, $\frac1{(E-H)'}(H-E)f\psi=-(f-\ev f)\psi$ for a function $f$, and $\frac1{(E-H)'}(H-E)\frac{\partial}{\partial r}$ gives $-\frac{\partial}{\partial r}$ on the radial function multiplied by $r$. Together with Eq.~(\ref{eq:C6}) at $d=3$ this gives
\begin{align}
\Big\la\frac1{r^3}\,\frac1{(E-H)'}\,V\Big\ra&=\frac32\Bigl\langle \frac1{r^3}\Bigr\rangle,\nonumber\\
\Big\la\frac1{r^3}\,\frac1{(E-H)'}\,\frac1{r^3}\Big\ra&=\frac1{l(l+1)}\Bigl[\mathcal Q-\frac32\Bigl\langle \frac1{r^4}\Bigr\rangle\Bigr],
\label{eq:C16}
\end{align}
and, with $\ev V=2E$,
\begin{align}
\Big\la H_{\rm so}\,\frac1{(E-H)'}\,H_k\Big\ra&=\frac {s_L}8\Bigl[5E\Bigl\langle \frac1{r^3}\Bigr\rangle+\Bigl\langle \frac1{r^4}\Bigr\rangle-\mathcal Q\Bigr],\nonumber\\
\Big\la H_{\rm so}\,\frac1{(E-H)'}\,H_{\rm so}\Big\ra&=\frac{s_L^2}{16\,l(l+1)}\Bigl[\mathcal Q-\frac32\Bigl\langle \frac1{r^4}\Bigr\rangle\Bigr],\nonumber\\
\Big\la H_{\rm so}\,\frac1{(E-H)'}\,H_B\Big\ra&=\frac {s_L}{16}\Bigl[20E\Bigl\langle \frac1{r^3}\Bigr\rangle+\Bigl\langle \frac1{r^4}\Bigr\rangle-6\mathcal Q\Bigr],
\label{eq:C17}
\end{align}
with $H_B$ without the factor $1/M$.

\section{Numerical calculation of Bethe logarithms}\label{sec:D}

\begin{table}[t]
\caption{Fine structure of the elementary Bethe logarithms: $\beta_{\rm so}$ and $\beta_\sigma$ divided by $s_L$ of Eq.~(\ref{eq:69}). These ratios do not depend on $j$. All digits shown are significant.}
\label{tab:5}
\begin{ruledtabular}
\begin{tabular}{lD{.}{.}{2.12}D{.}{.}{2.12}}
state & \multicolumn{1}{c}{$\beta_{\rm so}/s_L$} & \multicolumn{1}{c}{$\beta_\sigma/s_L$}\\ \hline
$2P$ & 0.1570501112 & -0.0866724341\\
$3P$ & 0.1812193486 & -0.0976453418\\
$4P$ & 0.1904915339 & -0.1014145098\\
$5P$ & 0.1952715343 & -0.1031459853\\
$6P$ & 0.1981438605 & -0.1040829731\\ \hline
$3D$ & 0.000786873165 & -0.001199264497\\
$4D$ & 0.000961089066 & -0.001395451656\\
$5D$ & 0.001033777370 & -0.001483322457\\
$6D$ & 0.001066441704 & -0.001530291947\\
\end{tabular}
\end{ruledtabular}
\end{table}

\begin{table*}[t]
\caption{Elementary Bethe logarithms of Eqs.~(\ref{eq:68}) and (\ref{eq:167}) for the centroids of the levels, i.e.\ averaged over $j$ with the weights $2j+1$. The centroids of $\beta_{\rm so}$ and $\beta_\sigma$ vanish, and the remaining Bethe logarithms do not depend on $j$. The uncertainties are below $2\times10^{-9}$ for $nS$ states and below $5\times10^{-10}$ for $nP$ and $nD$ states.}
\label{tab:6}
\begin{ruledtabular}
\footnotesize\setlength{\tabcolsep}{1pt}
\begin{tabular}{lD{.}{.}{3.10}D{.}{.}{2.10}D{.}{.}{2.10}D{.}{.}{3.10}D{.}{.}{2.10}D{.}{.}{3.10}D{.}{.}{3.10}D{.}{.}{3.10}}
state & \multicolumn{1}{c}{$\beta_k$} & \multicolumn{1}{c}{$\beta_d$} & \multicolumn{1}{c}{$\beta_q$} & \multicolumn{1}{c}{$\beta_{qq}$} & \multicolumn{1}{c}{$\beta_j$} & \multicolumn{1}{c}{$\beta_T$} & \multicolumn{1}{c}{$\beta_r$} & \multicolumn{1}{c}{$\beta_B$}\\ \hline
$1S$ & -12.19604923 & 8.92783602 & -7.51847697 & -33.12854972 & 16.65533043 & -23.99169626 & -34.21550678 & -13.75729455\\
$2S$ & -12.07347784 & 6.01607079 & -7.97440989 & -31.85524838 & 17.53609997 & -23.04215705 & -32.22087802 & -16.23554898\\
$3S$ & -11.43885242 & 5.22490495 & -8.04657045 & -31.62286005 & 17.65699456 & -22.88319347 & -31.86131485 & -15.42370371\\
$4S$ & -11.02829966 & 4.86120670 & -8.07044894 & -31.54145379 & 17.69534621 & -22.82828721 & -31.73595926 & -14.75356330\\
$5S$ & -10.75239771 & 4.65205716 & -8.08120991 & -31.50373405 & 17.71233367 & -22.80292528 & -31.67799445 & -14.26849043\\
$6S$ & -10.55576685 & 4.51591574 & -8.08696933 & -31.48323011 & 17.72134926 & -22.78914617 & -31.64651730 & -13.91008960\\ \hline
$2P$ & -0.0735442856 & 0.0016503177 & -0.1229862994 & -1.0781622803 & 0.6181480812 & -0.3334675828 & -0.5573013797 & 0.0215099300\\
$3P$ & -0.0732821035 & 0.0017860420 & -0.1512293110 & -1.2817779493 & 0.7273628879 & -0.4137072224 & -0.6820799885 & 0.0605852571\\
$4P$ & -0.0708054108 & -0.0001971680 & -0.1606351948 & -1.3515876653 & 0.7635692801 & -0.4417684910 & -0.7249153955 & 0.0755806990\\
$5P$ & -0.0690327335 & -0.0021519947 & -0.1648855874 & -1.3836137170 & 0.7799425965 & -0.4547207637 & -0.7445759593 & 0.0819757459\\
$6P$ & -0.0678763633 & -0.0037496549 & -0.1671630939 & -1.4009303316 & 0.7887280833 & -0.4617410031 & -0.7552083896 & 0.0848564287\\ \hline
$3D$ & 0.0013165382 & 0 & 0.0070481221 & 0.0155872316 & -0.0039387118 & 0.0176858579 & 0.0226548859 & 0.0001432863\\
$4D$ & 0.0023095805 & 0 & 0.0070721161 & 0.0138320252 & -0.0016342751 & 0.0175426313 & 0.0218074984 & 0.0035064932\\
$5D$ & 0.0029174894 & 0 & 0.0071223175 & 0.0131450057 & -0.0007740744 & 0.0174430172 & 0.0214754743 & 0.0053280261\\
$6D$ & 0.0032966944 & 0 & 0.0071616903 & 0.0128084448 & -0.0003628010 & 0.0173839487 & 0.0213125654 & 0.0064142108\\
\end{tabular}
\end{ruledtabular}
\end{table*}

The Bethe logarithms $\beta_i$ of Eq.~(\ref{eq:66}) and the elementary Bethe logarithms of Eq.~(\ref{eq:68}) are calculated with the Coulomb Green function in the Coulomb--Sturmian basis. For the angular momentum $L$ of the intermediate states, in atomic units,
\begin{align}
G&=-\sum_{m\ge0}\frac{\ket{S_m}\bra{S_m}}{(m+L+1)\,\kappa-1},\nonumber\\
S_m&=N_m\,r^L\,e^{-\kappa r}L_m^{(2L+1)}(2\kappa r),\nonumber\\
\kappa&=\sqrt{2k-2E},
\label{eq:D1}
\end{align}
where $N_m$ is fixed by $\int_0^\infty dr\,r\,S_m^2=1$. The radial function of the state is a polynomial times $e^{-r/n}$. The first-order corrections to the wave function due to $H_k$, $H_d$, $H_{\rm so}$ and $H_B$ are obtained in closed form, as polynomials in $r$, $1/r$ and $\ln r$ times $e^{-r/n}$, from the relations of Appendix~\ref{sec:C} and, for $H_d$, from the radial equation for the reduced Green function at the origin. The operator $p^i$ acting on the state gives the angular momenta $l-1$ and $l+1$ with the weights $l/(2l+1)$ and $(l+1)/(2l+1)$, and $\beta_{qq}$ involves in addition $l$ and $l\pm2$. All matrix elements in the integrands $f(k)$ are then sums over $m$ of closed-form overlaps, which converge geometrically with the ratio $(n\kappa-1)/(n\kappa+1)$. The matrix elements of $H_k$, $H_d$, $H_{\rm so}$ and $H_B$ between the functions $G\,p^i\psi$ are reduced with the Schr\"odinger equation to those of $1$, $r^{-1}$, $r^{-2}$ and $r^{-3}$ and to the value at the origin, which are single sums over $m$. The sums are evaluated with 50 digits.

The integral over $k$ is transformed with
\begin{equation}
t=\frac1{\sqrt{1+2\,n^2k}},
\label{eq:D2}
\end{equation}
because at large $k$ the integrands are series in integer powers of $t$ and of $\ln t$,
\begin{equation}
f=\sum_{p\ge-2}t^p\,\big(a_p+b_p\ln t+c_p\ln^2t\big).
\label{eq:D3}
\end{equation}
The first logarithm is at $p=4+2l$, and $\ln^2t$ is present only for $\beta_k$, $\beta_d$, $\beta_{\rm so}$ and $\beta_B$, from $p=6+2l$. For $k<k_0$, with $k_0=\frac14$ for $S$ states and $k_0=\frac35$ for $l>0$, the integration path is a half circle in the complex plane, which avoids the poles due to the lower-lying states, with the Gauss--Legendre quadrature. For $k>k_0$ the integral over $t$ is done with the 20-point Gauss--Legendre quadrature on intervals which are halved towards $t_0$, which is between $5\times10^{-4}$ and $3.5\times10^{-3}$, depending on the state. For $t<t_0$ the expansion of Eq.~(\ref{eq:D3}), with the powers up to $p=14+2l$, is fitted to the integrand on the three lowest intervals and integrated analytically, where the terms $\Lambda^n$, $\Lambda^{1/2}$, $\ln\Lambda$ and $\ln^2\Lambda$ of the upper limit are dropped. The fit reproduces the integrand to more than 40 digits.

The fitted coefficients of the leading $\ln^2t$ terms are rational numbers within the numerical accuracy. With the integrand of $\beta$ normalized as $n^3f$, they are
\begin{align}
\frac{\ln^2k}{k^3}&\Big(\frac43,\,-\frac23,\,\frac83\Big),\nonumber\\
\Big(1-\frac1{n^2}\Big)\frac{\ln^2k}{k^4}&\Big(-\frac2{27},\,-\frac29,\,\frac {s_L}{54}\Big),\nonumber\\
\Big(1-\frac1{n^2}\Big)\Big(1-\frac4{n^2}\Big)\frac{\ln^2k}{k^5}&\Big(\frac2{675},\,\frac2{225},\,-\frac {s_L}{4050}\Big),
\label{eq:D4}
\end{align}
for $(\beta_k,\beta_d,\beta_B)$ of $nS$ states and for $(\beta_k,\beta_B,\beta_{\rm so})$ of $nP_j$ and $nD_j$ states, respectively, with $s_L$ of Eq.~(\ref{eq:69}).

The results are presented in Tables~\ref{tab:5} and \ref{tab:6}. Their uncertainty is estimated from the change of the result when $t_0$ is doubled and when the number of fitted terms is changed; each halving of $t_0$ reduces this change by at least three orders of magnitude. The largest uncertainties are those of $\beta_q$ and $\beta_{qq}$, whose integrands contain a term linear in $k$, which cancels in their sum. For $\mathcal L_{\rm rec}$ and $\mathcal L_{\rm se}^{\rm rec}$ the uncertainty is below $10^{-8}$ for the $nS$ states and below $10^{-9}$ for the $nP_j$ and $nD_j$ states with $n\le6$. As a check, the sum of the integrands which enters $\mathcal L_{\rm rec}(1S)$ was integrated also with the extended Gaussian quadrature for functions with a logarithmic end-point singularity~\cite{gausext} on the whole range of $t$, after the subtraction of the leading $\ln^2t$ term, which agrees to $2\times10^{-11}$.

\end{document}